\documentclass[12pt,a4paper]{article}
\usepackage[a4paper,left=30mm,right=30mm,top=30mm,textheight=235mm]{geometry}
\usepackage{amsmath,amssymb,amsthm,mathtools,bm}
\usepackage{setspace,natbib,enumitem,booktabs,graphicx}
\usepackage[hidelinks]{hyperref}
\allowdisplaybreaks[1]
\setlist[enumerate,1]{label=(\alph*),ref=\alph*,leftmargin=*}
\newtheorem{theorem}{Theorem}

\theoremstyle{definition}
\newtheorem{example}{Example}

\newcommand{\E}{E}
\newcommand{\pr}{\operatorname{pr}}

\newcommand{\tr}{\operatorname{tr}}
\newcommand{\op}{o_{\mathrm p}}

\newcommand{\cB}{\mathcal B}
\newcommand{\cC}{\mathcal C}
\newcommand{\cR}{\mathcal R}
\newcommand{\Nor}{\mathcal N}
\title{\Large Optimal subsampling beyond first order:\\
pooling with a self-sizing pilot}
\author{Lin Wang$^{1,*}$ and Nan Miles Xi$^{2}$\\[6pt]
{\normalsize $^{1}$Department of Statistics, Purdue University, West
Lafayette, IN 47907, USA}\\
{\normalsize $^{2}$Independent researcher, West Lafayette, IN 47906, USA}}
\date{}
\begin{document}
\maketitle
{\renewcommand\thefootnote{*}\footnotetext{\textit{Address for
correspondence}: Lin Wang, Department of Statistics, Purdue University,
West Lafayette, IN 47907, USA. E-mail: linwang@purdue.edu}}

\begin{abstract}
Optimal subsampling selects the units to measure when responses are
costly, a problem we call label acquisition. It is also used when the
full data are too large to analyse. The optimal sampling rule depends on
unknown parameters and is learned from a uniform pilot, which consumes
part of the budget $n$. How the pilot is used therefore affects how much
of the gain from optimal subsampling is retained. Existing first-order
theory does not show the loss from learning the rule. We propose a
pooled estimator, which weights every sampled unit, including
those in the pilot, by the inverse of its overall inclusion probability.
A second-order analysis shows that pooling makes the cost of uniform
sampling quadratic rather than linear in the pilot fraction, so that a
larger pilot can be used and the rule learned more accurately. We also
propose a self-sizing pilot, which starts small and is extended to the
size that minimizes the second-order risk. With the self-sizing pilot,
the risk of the pooled estimator exceeds the variance of the oracle
design by a fraction of order $n^{-2/3}$, instead of $n^{-1/2}$ for
existing estimators. Simulations and two real-data applications
illustrate the gains in finite samples.
\end{abstract}

{\raggedright
\par}

\section{Introduction}\label{sec:intro}

In many studies the covariates are available for every unit of a large
data set, whereas the response is costly to measure and can be acquired
for only some of the units. Examples are chart review of electronic
health records, assays on stored biospecimens and expert annotation of
images. The investigator then chooses which units to measure. Uniform
sampling is simple but can be inefficient, because units differ greatly
in how much they contribute to the estimator. This problem, which we
call label acquisition, has a long history in two-phase and multiwave
designs \citep{neyman1938,chen2020}, and has recently been studied as
optimal sampling under measurement constraints \citep{zhang2021jcgs}.

The same problem arises for computational reasons when all responses
are available but the full data are too large to analyse
\citep{wangl2021,zhu2024,wangl2026}. Much of the
theory of optimal subsampling has been developed for this case.
A sampling rule specifies the probability with which each unit is
sampled. Rules that minimize the asymptotic variance of a weighted
estimator have been derived for logistic regression \citep{wang2018}, generalized linear models \citep{ai2021},
quantile regression \citep{wangma2021}, quasi-likelihood estimation
\citep{yu2022} and general estimators through their influence functions
\citep{ting2018}, and \citet{yaowang2021} review this literature.

In both cases the optimal rule depends on unknown parameters, and in
label acquisition also on unmeasured responses. Existing methods
therefore learn the rule from a uniform pilot sample and then draw a
targeted sample with the learned rule. The pilot also consumes part of
the budget $n$. Some procedures compute the final
estimator from the targeted sample
alone \citep{ting2018,wangma2021,zhang2021jcgs}, others fit the two
samples together, each unit being weighted by the inverse of its
probability in its own step \citep{wang2018,ai2021,yu2022},
and others aggregate the fits to the two samples
\citep{wang2019,wangzou2021}. The learned rule may be mixed with uniform
sampling in a prespecified proportion to bound the weights
\citep{ma2015,wangzou2021,yu2022}, a device known in importance
sampling as a defensive mixture \citep{hesterberg1995,owen2000}.

These practices have two limitations. First, existing theory is of first
order. It assumes a pilot of smaller order than the targeted sample, so
that the limit is that of the optimal rule, and does not show what is
lost because the rule is learned from a pilot. Second, the existing
estimators weight the pilot inefficiently. As we show, each of them pays
for the pilot in proportion to its size, even for an exactly optimal
rule, so that the pilot must be small, although a small pilot learns the
rule poorly.

A natural alternative is to treat the two samples as one and to weight
every unit by the inverse of its overall inclusion probability, as in
multiple-frame surveys \citep{kalton1986,bankier1986}
and in the balance heuristic of multiple importance sampling
\citep{veach1995,owen2000}. With a fixed rule, this is Horvitz--Thompson
weighting for the two samples combined, and \citet{chen2025} weight in
this way in a multiwave labelling procedure, with theory for a known
rule. When the rule is learned from the pilot, however, the weight of a
pilot unit depends on a rule that this unit helped to learn, and the
argument for Horvitz--Thompson weighting does not apply. Such dependence
complicates even consistency arguments for draws recycled in adaptive
importance sampling \citep{cornuet2012,marin2019}.

We propose this alternative for optimal subsampling and call it the
pooled estimator. It does not depend on how the sampling rule is
derived, and applies to any procedure that learns it from a uniform
pilot. The pilot serves both to learn the rule and as the uniform
component of the final design, and its inclusion probability keeps the
weights bounded, so that the learned rule need not be mixed with uniform
sampling.
The pooled estimator is asymptotically normal for any pilot fraction.
When the pilot is a positive fraction of the budget, its asymptotic
variance is smaller than those of the existing estimators, and when this
fraction vanishes, it is the variance of the oracle design.

Our main results go beyond first order. The risk exceeds the variance
of the oracle design by two second-order costs: the learning cost,
inversely proportional to the pilot size $m$ and common to all
procedures, and
the cost of uniform sampling, quadratic in the pilot fraction $m/n$
under pooling and linear for the existing estimators. The pilot size
thus decides the second-order risk. Its optimal value is of order
$n^{2/3}$ under pooling, instead of $n^{1/2}$ for the existing
estimators. With this size, the risk of the pooled estimator exceeds the
variance of the oracle design by a fraction of order $n^{-2/3}$,
instead of $n^{-1/2}$ for the existing estimators.
The expansion yields a self-sizing pilot, which
starts small and is extended to the size that minimizes the second-order
risk, so that the pooled estimator attains this minimum.

Section~\ref{sec:setting} describes the setting, the framework of optimal
subsampling and the existing estimators. Section~\ref{sec:pooled}
introduces the pooled estimator and its first-order theory.
Section~\ref{sec:second-order} contains the second-order theory and
Section~\ref{sec:pilot} the self-sizing pilot.
Sections~\ref{sec:simulation}--\ref{sec:discussion} contain numerical
results and a discussion. Proofs are in the Supplementary Material.

\section{Optimal subsampling with a pilot}\label{sec:setting}

\subsection{Target parameter and observation schemes}\label{sec:observation}

Let the full data consist of $N$ units, indexed by
$\mathcal U_N=\{1,\ldots,N\}$, with observations $(x_i,y_i)$, where
$x_i$ is a vector of covariates, which are available for every unit, and
$y_i$ is a response. For a
loss $\ell_i(\theta)=\ell(x_i,y_i;\theta)$,
$\theta\in\Theta\subseteq\mathbb R^d$, the target is the full-data
estimator
\begin{equation*}
 \theta_N=\arg\min_{\theta\in\Theta}\frac1N\sum_{i=1}^N\ell_i(\theta) .
\end{equation*}
As in the optimal subsampling literature, we regard the full data as
fixed, so that all randomness arises from subsampling. We may also view
the full data as a
finite population, and the analysis is then design-based.

The problem of approximating $\theta_N$ from a subsample arises in two
settings, \emph{label acquisition} and the \emph{full-response} setting
of computational subsampling, which differ in whether the responses are
observed before the sample is chosen. In label acquisition no response
has been observed before sampling begins. Only $x_i$ is known for each
unit, and
the response $y_i$ is measured, at a cost, only after unit $i$ has been
selected. The target $\theta_N$ is then the estimator that would be
obtained if the responses of all units were measured. In the
full-response setting $y_i$ is already available for every unit, and a
subsample is analysed in place of the full data to save computing time.

The budget $n$ is the expected number of distinct sampled units, and
$\beta=n/N$ is the sampling fraction. In many existing procedures the
sampled units include the
pilot. Some of
these procedures sample with replacement. In this paper all designs are
Poisson designs: given the inclusion probabilities, units are selected
independently, and the sample size is random with expectation $n$. A
unit is then selected at most once. This is natural in label
acquisition, where selecting a unit twice gives no new response, and in
computational subsampling a duplicated unit adds no information either.

\subsection{Two-step sampling procedure}\label{sec:rules}

Optimal sampling probabilities depend on unknown parameters, and
existing procedures therefore sample in two steps.
\begin{enumerate}[label=Step \arabic*.,leftmargin=*]
\item A \emph{pilot} is drawn by uniform sampling, which is the usual
choice, to learn the unknown parameters. Each unit is included in the
pilot independently with probability $u=m/N$, where $m$ is the expected
size of the pilot, and $A_i=1$ if unit $i$ is included and $A_i=0$
otherwise. The responses of the pilot units are measured if they are
not already available, and the pilot estimate
\begin{equation}
 \widetilde\theta_m=\arg\min_{\theta\in\Theta}
 \sum_{i=1}^NA_i\ell_i(\theta)
 \label{eq:learner}
\end{equation}
is computed.
\item Given the pilot, the \emph{targeted} sample is drawn following a
\emph{sampling rule}: each unit outside the pilot is included
independently with probability
$\widetilde\pi_i=\pi_i(\alpha;\widetilde\theta_m)$, and $B_i=1$ if unit
$i$ is included and $B_i=0$ otherwise.
\end{enumerate}
The sampling rule $\pi_i(\alpha;\theta)$ is derived for a working
model and depends on its parameter $\theta$
(Section~\ref{sec:sampling-rules}). We call the pilot
estimate $\widetilde\theta_m$ the \emph{learner}, because the rule that
is used in practice, $\pi_i(\alpha;\widetilde\theta_m)$, is learned from
the pilot. The rule also depends on the \emph{pilot fraction}
$\alpha=m/n$. The pilot fraction determines
how much of the budget remains for the targeted sample: for every
$\theta$ the rule is calibrated to the budget,
$m+(1-u)\sum_{i=1}^N\pi_i(\alpha;\theta)=n$,
so that the expected number of distinct units in the pilot and the
targeted sample is $n$. At $\alpha=1$ nothing remains, and the whole
sample is drawn by uniform sampling. The final
estimator is computed from the targeted sample, with or without the
pilot, as described in Section~\ref{sec:existing}.

The second step differs from that of many existing procedures. In those
procedures it is drawn from the full data, so that a pilot unit can be
selected again
\citep{wang2018,ai2021,zhang2021jcgs,wangzou2021,yu2022}, whereas
Step~2 draws the targeted sample from the units outside the pilot, as
in \citet{ting2018}. A pilot unit that is selected again brings no new
observation, and we therefore do not select it again. Drawing the
second step from the full data is
convenient for the theory, because the second-step sample is then
independent of the pilot sample given the pilot estimate, and results
can be derived conditionally on this estimate, as in \citet{wang2018}.
The theory of this paper does not rely on this independence and holds
for the two steps as written.

\subsection{Optimal sampling rules}\label{sec:sampling-rules}

The sampling rule of Step~2 is usually based on the optimal sampling
probabilities for the working model. These probabilities are derived
for the \emph{oracle design}, in which unit $i$ is selected with
oracle probability $\pi_i$ and the expected sample size is
$\sum_{i=1}^N\pi_i=n$. Each selected unit is weighted by $1/\pi_i$, and
$\widehat\theta$ denotes the minimizer of the weighted loss of the set
$\mathcal S$ of selected units. To consider
the variance of $\widehat\theta$, write
$\psi_i(\theta)=-\nabla\ell_i(\theta)$, $K_i(\theta)=\nabla^2\ell_i(\theta)$,
$H_N(\theta)=N^{-1}\sum_iK_i(\theta)$ and $H_N=H_N(\theta_N)$. Here and
throughout, a sum over $i$ or $j$ without limits is taken over the $N$
units of the full data. The influence vector of unit $i$ and its norm
are
\begin{equation}
 z_i=H_N^{-1}\psi_i(\theta_N),\qquad a_i=\|z_i\| .
 \label{eq:influence}
\end{equation}

Under regularity conditions and for large $n$, the error
$\widehat\theta-\theta_N$ equals the weighted sum
$N^{-1}\sum_{i\in\mathcal S}z_i/\pi_i$ of the influence vectors of the
selected units up to a \mbox{remainder} $\op(n^{-1/2})$.
Estimators with such an expansion are called
\emph{asymptotically linear}. Most estimators in common use are of this
kind, among them maximum likelihood estimators, M-estimators and
Z-estimators \citep{vandervaart1998}. The sum is the
\emph{linear term} of the error, and results that concern the linear
term alone are called \emph{first order}.

Because units are selected independently, the covariance matrix
of the linear term is $N^{-2}\sum_i(1/\pi_i-1)z_iz_i^\top$, and optimal
probabilities minimize a scalar summary of this matrix. Under A-optimality the summary is the
trace, $N^{-2}\sum_ia_i^2(1/\pi_i-1)$, and the optimal probabilities are
proportional to the influence norms, $\pi_i\propto a_i$, with
probabilities that would exceed one set to one. Under L-optimality it is
the trace of the covariance matrix of a linear transformation of
$\widehat\theta$, and $a_i$ is replaced by the norm of the transformed
influence vector. In each
case a unit is sampled more often when it has more influence on the
estimator. Probabilities of this form have been derived for many
models. For sampling with replacement they were
obtained for logistic regression \citep{wang2018} and for generalized
linear models \citep{ai2021}. For Poisson sampling they were obtained
for quasi-likelihood estimation \citep{yu2022} and for general
estimators through their influence functions \citep{ting2018}.
In the full-response setting these probabilities can be computed for
every unit once $\theta_N$ is replaced by an estimate. In logistic
regression, for example, $a_i=|y_i-p_i|\,\|H_N^{-1}x_i\|$, where $p_i$
is the fitted probability that $y_i=1$, and for the transformation
$H_N\widehat\theta$ the norm is $|y_i-p_i|\,\|x_i\|$.
In label acquisition the units are selected before their responses are
measured, so that the probabilities can depend on the covariates only,
whereas $a_i$ involves the response of unit $i$. The probabilities are
therefore derived under the working model. They have the
same form as before, except that $a_i$ is replaced by the square root
of the conditional
mean of its square given $x_i$. Under A-optimality, for example,
\mbox{$\pi_i\propto\{\E(a_i^2\mid x_i)\}^{1/2}$}.
\citet{zhang2021jcgs} obtain these probabilities for generalized linear
models under sampling with replacement. \citet{imberg2020} obtain
probabilities of the same form for criteria based on prediction error,
in active learning with sequential sampling. The same principle is used
with machine learning predictions of the response:
\citet{zrnic2024} measure a response with a probability proportional to
the predicted size of the prediction error, and \citet{imberg2025}
compute the probabilities from predicted moments of the response, for
functions of totals of the full data.

In summary, the sampling rule usually has the form
\begin{equation}
 \pi_i(\alpha;\theta)=\min\{1,\lambda b_i(\theta)\},
 \label{eq:rule}
\end{equation}
where $b_i(\theta)\ge0$ is the quantity to which the probabilities are
proportional, evaluated at $\theta$ in place of the unknown parameter,
and the multiplier $\lambda$ scales the probabilities so that the
expected sample size is $n$.

\begin{example}[Generalized linear models]\label{ex:glm}
Consider a canonical generalized linear model with cumulant function
$\cB$ and linear predictor $\eta_i=x_i^\top\theta$: given $x_i$, the
response $y_i$ has mean $\mu_i(\theta)=\cB'(\eta_i)$ and variance
$\cB''(\eta_i)$, and the loss is
$\ell_i(\theta)=\cB(\eta_i)-y_i\eta_i$. With $\theta$ in place of
$\theta_N$, the influence norm of unit $i$ is
\begin{equation*}
 a_i(\theta)=|y_i-\mu_i(\theta)|\,\|H_N(\theta)^{-1}x_i\|,\qquad
 H_N(\theta)=\frac1N\sum_{j=1}^N\cB''(x_j^\top\theta)x_jx_j^\top .
\end{equation*}
Under A-optimality, the sampling rule~\eqref{eq:rule} is as follows.
\begin{enumerate}
\item\label{ex:full} In the full-response setting,
$b_i(\theta)=a_i(\theta)$.
\item\label{ex:label} In label acquisition,
\begin{equation*}
 b_i(\theta)=\{\E(a_i(\theta)^2\mid x_i)\}^{1/2}
 =\cB''(\eta_i)^{1/2}\,\|H_N(\theta)^{-1}x_i\| .
\end{equation*}
\end{enumerate}
\end{example}

\subsection{Existing estimators and their limitations}\label{sec:existing}

For the two steps of Section~\ref{sec:rules}, many existing estimators
can be written in one form, in which they differ only in how they
weight the pilot and the targeted sample. Each unit is weighted by the inverse of
the probability with which its own step selected it, and the two
samples are combined with a coefficient $\omega$ between zero and one,
\begin{equation}
 \widehat\theta_\omega=\arg\min_{\theta\in\Theta}
 \sum_{i=1}^N\left\{\omega\,\frac{A_i}{u}
 +(1-\omega)\,\frac{(1-A_i)B_i}{(1-u)\widetilde\pi_i}\right\}\ell_i(\theta).
 \label{eq:family}
\end{equation}
Each of the two weighted sums estimates the full-data loss
$\sum_{i=1}^N\ell_i(\theta)$, so that every $\omega$ gives an estimator of
$\theta_N$.

Three values of $\omega$ correspond to existing estimators, and we
call them the \emph{targeted-only estimator} ($\omega=0$),
\emph{proportional weighting} ($\omega=m/n$) and \emph{stagewise
weighting} ($\omega=u$). The targeted-only estimator is computed from
the targeted sample alone
\citep{ting2018,wangma2021,zhang2021jcgs}. Proportional weighting
combines the two samples in proportion to their sizes, as do the
procedures of \citet{wang2018} and \citet{ai2021}, which fit the two
samples together. \citet{yu2022} fit the
two samples together under Poisson sampling, each unit being weighted
by the inverse of the inclusion probability of its own step. Stagewise
weighting gives each unit the inverse of its inclusion probability
given the pilot as its weight. A pilot unit is in the sample with
certainty and has weight one, and a unit outside the pilot is included
with probability $\widetilde\pi_i$ and has weight $1/\widetilde\pi_i$.
Sequential procedures weight in this way, each response by the inverse
of the probability with which it was collected given the data collected
before \citep{zrnic2024}. For multiwave sampling, \citet{kluger2026}
study weights of the form~\eqref{eq:family} with one coefficient for
each wave.

\citet{wang2019} and \citet{wangzou2021} fit the two samples separately
and aggregate the two fits with weights given by their Hessian matrices
and sizes. The resulting \emph{Hessian aggregate} is
\begin{equation}
 \widehat\theta_H=\{m\widehat H_U+(n-m)\widehat H_T\}^{-1}
 \{m\widehat H_U\widetilde\theta_m+(n-m)\widehat H_T\widehat\theta_T\},
 \label{eq:hessian}
\end{equation}
where $\widehat\theta_T$ is the targeted-only estimator, and
$\widehat H_U$ and $\widehat H_T$ are the Hessian matrices of the loss
of the pilot at $\widetilde\theta_m$ and of the weighted loss of the
targeted sample at $\widehat\theta_T$, each divided by the sum of its
weights. Both matrices estimate the same matrix, so that to first order
the Hessian aggregate combines the two fits in proportion to their
sizes and is equivalent to proportional weighting
(Proposition~D.2 in the Supplementary Material).

Many of the cited procedures were derived for other versions of the two
steps, in which the second step is drawn from the full data
(Section~\ref{sec:rules}), in several cases with replacement. The
estimators above are their counterparts for the two steps of
Section~\ref{sec:rules}.

Asymptotic normality of the targeted-only estimator, the procedures
that fit the two samples together and the Hessian aggregate has been
established when the pilot is a vanishing fraction of the budget, with
$m=o(n^{1/2})$ or $m=o(n)$. Here we give a more general
result (Proposition~D.1 in the Supplementary Material). For a pilot of
prespecified size $m$ with $m/n\to\alpha_0\in[0,1)$, which may be a
positive fraction of the budget,
\begin{equation*}
 n^{1/2}(\widehat\theta_\omega-\theta_N)\ \Longrightarrow\
 \Nor\{0,\Sigma^\omega(\alpha_0)\}
\end{equation*}
if $\omega^2\le Cm/n$ and $\pi_i(\alpha;\theta)\ge c\beta$ near
$\theta_N$, for constants $c$ and $C$ that do not depend on $N$. The
matrix $\Sigma^\omega(\alpha_0)$ is the limit of the covariance matrix of
the linear term of $\widehat\theta_\omega$ for the rule
$\pi_i(\alpha;\theta_N)$, normalized by $n$ (Section~B of the Supplementary Material).
The result also holds for the Hessian aggregate $\widehat\theta_H$
(Proposition~D.2 in the Supplementary Material).
The first-order theory of the literature corresponds to the special case
$\alpha_0=0$ of this result, in which the targeted-only estimator,
proportional weighting, stagewise weighting and the Hessian aggregate
have the asymptotic covariance matrix
\begin{equation*}
 \Sigma(0)=\lim_{N\to\infty}\frac n{N^2}\sum_{i=1}^N
 \left\{\frac1{\pi_i(0;\theta_N)}-1\right\}z_iz_i^\top ,
\end{equation*}
the covariance matrix of the linear term of the oracle design of
Section~\ref{sec:sampling-rules} with the probabilities
$\pi_i(0;\theta_N)$, normalized by $n$. This is the design that would be
used if $\theta_N$ were known, with no part of the budget spent on a
pilot. With optimal probabilities, $\Sigma(0)$ is therefore the best
that can be attained.

In practice, with a pilot of a given size, these estimators do not
attain $\Sigma(0)$. The limit $\Sigma(0)$ requires the pilot to be a
vanishing fraction of the budget. A smaller pilot, however, estimates
$\theta_N$ less accurately. We therefore need an estimator that makes
better use of the pilot.
\section{Pooling pilot and targeted samples}\label{sec:pooled}

\subsection{The pooled estimator}\label{sec:procedure}

We propose an estimator that treats the pilot and the targeted sample
as one sample. For any sampling rule $\pi_i(\alpha;\theta)$, the pilot
and the targeted
sample are drawn as in the two steps of Section~\ref{sec:rules}. Unit
$i$ is retained if $D_i=1$, where $D_i=A_i+(1-A_i)B_i$. We call
\begin{equation}
 q_i(\alpha;\theta)=u+(1-u)\pi_i(\alpha;\theta)
 \label{eq:union}
\end{equation}
the \emph{union probability}, since it is the probability
that unit $i$ belongs to the union of the pilot and the targeted sample,
and we abbreviate $\pi_i(\alpha;\theta)$ and $q_i(\alpha;\theta)$ to $\pi_i$
and $q_i$. The \emph{pooled estimator} is
\begin{equation}
 \widehat\theta_P=\arg\min_{\theta\in\Theta}
 \sum_{i=1}^N\frac{D_i}{\widetilde q_i}\,\ell_i(\theta),
 \qquad \widetilde q_i=q_i(\alpha;\widetilde\theta_m).
 \label{eq:pooled}
\end{equation}
Every retained unit, whichever sample it belongs to, receives the
weight $1/\widetilde q_i$ of \citet{horvitz1952}.

The pooled estimator uses the pilot twice, to learn the rule
and in the final fit. A unit in the pilot therefore contributes to
$\widetilde\theta_m$, and hence to its own weight $1/\widetilde q_i$.
As a result,
$\E(D_i/\widetilde q_i)\ne1$ in general, so that the usual justification
of Horvitz--Thompson weighting does not apply. However, a single unit
changes $\widetilde\theta_m$ only by an amount of order $1/m$, and
hence its own weight only slightly when the sampling rule varies
smoothly with $\theta$. We show in Theorem~\ref{thm:clt} below that the pooled
estimator is then asymptotically normal and that the sandwich estimator
of its covariance is consistent. This dependence therefore does
not affect the validity of inference.

For a rule $\pi_i(\alpha;\theta)$, let
\begin{equation}
 \Sigma_N(\alpha;\theta)=\frac n{N^2}\sum_{i=1}^N
 \left\{\frac1{q_i(\alpha;\theta)}-1\right\}z_iz_i^\top,
 \qquad
 J_N(\alpha;\theta)=\tr\Sigma_N(\alpha;\theta),
 \label{eq:design-variance}
\end{equation}
denote the covariance matrix of the linear term of the pooled
estimator, normalized by $n$, and its trace.

\begin{theorem}[Asymptotic normality]\label{thm:clt}
Suppose Conditions~A1--A5 in the
Supplementary Material hold, with the pilot fraction
$\alpha\to\alpha_0\in[0,1]$. Then
\begin{equation*}
 n^{1/2}(\widehat\theta_P-\theta_N)\ \Longrightarrow\
 \Nor\{0,\Sigma(\alpha_0)\},\qquad
 \Sigma(\alpha_0)=\lim_{N\to\infty}\Sigma_N(\alpha_0;\theta_N).
\end{equation*}
Moreover, the sandwich estimator
$\widehat\Sigma=\widehat H^{-1}\widehat\Omega\widehat H^{-1}$ converges in
probability to $\Sigma(\alpha_0)$, where
\begin{equation}
 \widehat H=\frac1N\sum_{i=1}^N\frac{D_i}{\widetilde q_i}K_i(\widehat\theta_P),\qquad
 \widehat\Omega=\frac n{N^2}\sum_{i=1}^N
 \frac{D_i(1-\widetilde q_i)}{\widetilde q_i^2}\,
 \psi_i(\widehat\theta_P)\psi_i(\widehat\theta_P)^\top .
 \label{eq:sandwich}
\end{equation}
\end{theorem}

Theorem~\ref{thm:clt} is a first-order result, because it concerns only
the linear term: $\Sigma(\alpha_0)$ is the limit of the covariance matrix
$\Sigma_N(\alpha_0;\theta_N)$ of the linear term
in~\eqref{eq:design-variance}. Since $q_i(0;\theta)=\pi_i(0;\theta)$, the
limit for $\alpha_0=0$ is the matrix $\Sigma(0)$ of
Section~\ref{sec:existing}, the covariance matrix of the oracle design.

Conditions~A1--A5 are commonly used assumptions:
the loss is convex and smooth near $\theta_N$, the pilot size grows
faster than $\log n$, and the rule varies smoothly with $\theta$ and
gives union probabilities of the same order as the sampling fraction.
They do
not concern how the sampling rule is derived, so that
Theorem~\ref{thm:clt} holds for any rule $\pi_i(\alpha;\theta)$ that
satisfies them, whether or not the rule is optimal and whether or not
the working model is correct.

Theorem~\ref{thm:clt} has two parts. The first shows that the pooled
estimator is asymptotically normal although its weights depend on the
pilot. Its asymptotic covariance matrix $\Sigma(\alpha_0)$ depends on
the full data and is
unknown, and the second part shows how to estimate it. The sandwich
estimator~\eqref{eq:sandwich} uses only the retained units and their
weights $1/\widetilde q_i$, with no correction for the learned rule or
for the reuse of the pilot, and it is consistent. The covariance of
$\widehat\theta_P$ is therefore estimated by $\widehat\Sigma/n$, and
confidence intervals based on it are asymptotically valid.

In addition to valid inference, the pooled estimator has a second
property: the pilot guards against a poorly learned rule. Such a rule
may result from an inaccurate pilot estimate or a misspecified working
model, and it can give some units very small probabilities. In the
pooled estimator $\widetilde q_i\ge u$ for every unit, because every unit
can enter the sample through the pilot, so that every weight is at most
$1/u=N/m$. The variance of the pooled estimator therefore cannot be
inflated by a few very large weights. Existing procedures obtain this
guard by mixing the targeted probabilities with uniform probabilities,
as defensive mixtures do in importance sampling. With pooling, no
separate mixture is needed.

\subsection{Comparison with the existing estimators}\label{sec:first-order}

We now show that pooling uses the pilot more efficiently than every
estimator of the form~\eqref{eq:family}. The comparison is made at a
common pilot size $m$ and with
the same learner and sampling rule, so that the estimators are computed
from the same sample and differ only in their weights.
The following
theorem compares the matrices $\Sigma^\omega(\alpha_0)$ of
Section~\ref{sec:existing} with the covariance matrix $\Sigma(\alpha_0)$
of the pooled estimator in Theorem~\ref{thm:clt}.

\begin{theorem}[First-order comparison]\label{thm:first-order}
Suppose Conditions~A1--A5 hold with
$\alpha_0\in[0,1)$. Then
\begin{equation*}
 \Sigma(\alpha_0)\preceq\Sigma^\omega(\alpha_0)
\end{equation*}
whenever $\widehat\theta_\omega$ is asymptotically normal with the
covariance matrix $\Sigma^\omega(\alpha_0)$ of
Section~\ref{sec:existing}. If $\alpha_0=0$, then
$\Sigma^\omega(0)=\Sigma(0)$ for the targeted-only estimator,
proportional weighting and stagewise weighting.
\end{theorem}

The comparison also holds for the Hessian aggregate.
The pooled estimator therefore has a smaller asymptotic covariance matrix
than the existing estimators when $0<\alpha_0<1$, for any sampling rule
that satisfies the lower bound of Section~\ref{sec:existing}.
When $\alpha_0=0$, the effect of the pilot vanishes at first order, and
the pooled estimator and the existing estimators have the same
asymptotic covariance matrix $\Sigma(0)$. The sampling rule, however, is
learned from the pilot, and learning it well requires a pilot that is
not negligible. The question is then how to balance learning the
sampling rule, which favours a large pilot, against getting close to
$\Sigma(0)$, which favours a small one. We therefore need a theory
beyond first order.
\section{Beyond first order}\label{sec:second-order}

For a given budget $n$, let $R(m)=\E\|\widehat\theta_P-\theta_N\|^2$
denote the risk of the pooled estimator with a pilot of prespecified
size $m$, let
$\alpha=m/n$, and write $J_N(\alpha)=J_N(\alpha;\theta_N)$ for the trace
in~\eqref{eq:design-variance}. The first-order risks of the pooled
estimator and of the oracle design are $J_N(\alpha)/n$ and $J_N(0)/n$.
The rule is learned from the pilot estimate
$\widetilde\theta_m$, which to leading order has bias
$(1-m/N)\tau_N/m$ and covariance matrix $(1-m/N)V_N/m$, where
$V_N=N^{-1}\sum_iz_iz_i^\top$ and the vector $\tau_N$ is given
in~\textup{(E.11)} in the Supplementary Material.

\begin{theorem}[Second-order risk]\label{thm:risk}
Suppose Conditions~A1, A2
and~B1--B4 in the Supplementary Material
hold. Then, uniformly in $m$ with $m_{\min}\le m\le(1-\epsilon)n$,
\begin{equation}
 nR(m)=J_N(0)+\{J_N(\alpha)-J_N(0)\}+\frac{\Lambda_N}{m}
 +O\!\left(\frac1{m^2}+\frac1n\right),
 \label{eq:common-expansion}
\end{equation}
where
\begin{equation}
 \Lambda_N=\nabla_\theta J_N(0;\theta_N)^\top\tau_N
 +\tfrac12\tr\{\nabla_\theta^2J_N(0;\theta_N)V_N\}
 \label{eq:Lambda-main}
\end{equation}
and $\nabla_\theta$ and $\nabla_\theta^2$ denote the gradient and the
Hessian matrix with respect to $\theta$.
\end{theorem}

The two terms after $J_N(0)$ in~\eqref{eq:common-expansion} are the two
effects of the pilot. The \emph{cost of uniform sampling}
$J_N(\alpha)-J_N(0)$ is the increase of the first-order risk when a
fraction $\alpha$ of the budget is drawn by uniform sampling, and it
does not involve the learner. The \emph{learning cost} $\Lambda_N/m$ is,
to leading order, the expected increase of $J_N(0;\theta)$ when
$\theta_N$ is replaced by $\widetilde\theta_m$, and
in~\eqref{eq:Lambda-main} its first part is due to the bias of
$\widetilde\theta_m$ and its second part to its variance. We call
$nR(m)-J_N(0)$ the \emph{excess risk}. The reuse of the pilot in the
final fit affects $nR(m)$ only through the remainder $O(n^{-1})$
(Proposition~E.1 in the Supplementary Material).
Conditions~B1--B4 are conditions of the kind used
for second-order expansions: the sampling rule has the
form~\eqref{eq:rule}, the loss and $b_i(\theta)$ are four times
differentiable, the fourth derivatives of the loss are Lipschitz, and
$b_i(\theta)$ is bounded away from zero and infinity. The smallest pilot
size $m_{\min}$ grows faster than $\log n$, and $\epsilon>0$ is fixed.

With the average $\bar b=N^{-1}\sum_ib_i(\theta_N)$ and the
\emph{normalized values} $r_i=b_i(\theta_N)/\bar b$, the union
probabilities are $q_i(\alpha;\theta_N)=\beta\{\alpha+(1-\alpha)r_i\}$,
and by Proposition~E.2 in the Supplementary Material
\begin{equation*}
 J_N(\alpha)-J_N(0)=J_N'(0)\,\alpha+\cC_N(\alpha)\,\alpha^2,
\end{equation*}
where the derivative $J_N'(0)$ of $J_N(\alpha)$ at $\alpha=0$ and the
bounded function $\cC_N(\alpha)\ge0$ are
\begin{equation*}
 J_N'(0)=\frac1N\sum_{i=1}^N\frac{a_i^2(r_i-1)}{r_i^2},\qquad
 \cC_N(\alpha)=\frac1N\sum_{i=1}^N
 \frac{a_i^2(1-r_i)^2}{r_i^2\{\alpha+(1-\alpha)r_i\}} .
\end{equation*}
We call the rule \emph{efficient} if $J_N'(0)=0$, so that the cost of
uniform sampling is quadratic in $\alpha$. In the full-response setting
the A-optimal rule of Section~\ref{sec:sampling-rules} is efficient for
every full data set: it has $b_i(\theta_N)=a_i$, so that $r_i=a_i/\bar a$ with
$\bar a=N^{-1}\sum_ia_i$, and $J_N'(0)=0$ because $a_i^2/r_i^2=\bar a^2$
and the $r_i$ average to one.
This reflects the optimality of probabilities proportional to $a_i$:
moving probability towards uniform sampling changes $J_N$ only by a term
of order $\alpha^2$.

For an efficient rule and small $\alpha$, \eqref{eq:common-expansion}
gives the excess risk $\cC_N(0)m^2/n^2+\Lambda_N/m$ to leading order.
The first term increases with $m$ and the second decreases, and their
sum is smallest at $m=\{\Lambda_N/2\cC_N(0)\}^{1/3}n^{2/3}$. The
following theorem gives the precise statement.

\begin{theorem}[Optimal pilot size for efficient rules]\label{thm:rates}
Suppose the conditions of Theorem~\ref{thm:risk} hold,
$m_{\min}=o(n^{2/3})$, $n^{1/3}J_N'(0)\to0$, $\Lambda_N\to\Lambda$ and
$\cC_N(0)\to\cC$ with $\Lambda>0$ and $\cC>0$. Then the risk $R(m)$ of
the pooled estimator
satisfies
\begin{equation*}
 \min_mnR(m)-J_N(0)=\tfrac32(2\cC)^{1/3}\Lambda^{2/3}n^{-2/3}\{1+o(1)\},
\end{equation*}
where the minimum is over $m_{\min}\le m\le(1-\epsilon)n$, and it is
attained at $m=(\Lambda/2\cC)^{1/3}n^{2/3}\{1+o(1)\}$.
\end{theorem}

The estimators of the form~\eqref{eq:family} differ from the pooled
estimator only in the cost of uniform sampling. Let $R_\omega(m)$ denote
the risk of
$\widehat\theta_\omega$ with $\omega=\kappa\alpha$, where $\kappa\ge0$ is
bounded and $\kappa\alpha\le1$. Then~\eqref{eq:common-expansion} holds
for $R_\omega(m)$ with
$J_N(\alpha)$ replaced by
$J_N^\omega(\alpha)=\tr\Sigma_N^\omega(\alpha;\theta_N)$
(Section~B of the Supplementary Material) and with the
same $\Lambda_N$, and
\begin{equation*}
 J_N^\omega(\alpha)-J_N(0)=\{J_N'(0)+\delta_\kappa\}\,\alpha+O(\alpha^2),
 \qquad
 \delta_\kappa=\frac1N\sum_{i=1}^Na_i^2\left(\frac1{r_i}-\kappa\right)^2
\end{equation*}
(Propositions~E.1--E.3 in the
Supplementary Material). The targeted-only estimator, stagewise weighting and
proportional weighting have $\kappa=0$, $\kappa=\beta$ and $\kappa=1$.
The constant $\delta_\kappa$ is positive unless all units with
$a_i\ne0$ have the same probability. For an efficient rule the excess
risk of these estimators is therefore
$\delta_\kappa m/n+\Lambda_N/m$ to leading order. It is smallest at
$m=(\Lambda_N/\delta_\kappa)^{1/2}n^{1/2}$, where it equals
$2(\delta_\kappa\Lambda_N)^{1/2}n^{-1/2}$
(Proposition~E.3). The best pilot is thus of order
$n^{1/2}$ for these estimators and of order $n^{2/3}$ for the pooled
estimator, and the smallest excess risks are of orders $n^{-1/2}$ and
$n^{-2/3}$. Even with its own best pilot size, each of these estimators
has an excess risk larger than that of the pooled estimator by a factor
of order $n^{-1/2}/n^{-2/3}=n^{1/6}$. The gain comes entirely from the cost of uniform
sampling: under pooling it increases so slowly with $\alpha$ that the
best pilot is larger, and a larger pilot learns the rule more
accurately. At a common pilot size,
$n\{R_\omega(m)-R(m)\}=\delta_\kappa\alpha+O(\alpha^2+m^{-2}+n^{-1})$ for
any rule (Proposition~E.3).

In the numerical studies of the existing literature the pilot size is
typically fixed in advance, for example at 200 units in
\citet{wang2018}, \citet{wang2019} and \citet{yu2022}.
\citet{wang2018} find in their simulations that a pilot of about one
fifth of the total subsample works well, and state that a systematic
way of determining the allocation between the two steps needs further
study. By the orders above, the best pilot fraction is not constant.
It decreases as the budget grows, at the rate
$n^{-1/3}$ under pooling and $n^{-1/2}$ for the estimators of the
form~\eqref{eq:family}.

Theorem~\ref{thm:rates} requires a rule that is efficient up to a small
error, $n^{1/3}J_N'(0)\to0$. In computational subsampling the A-optimal
rule satisfies this, whether or not the working
model is correct. In label acquisition, if the working model is
correctly specified, $b_i(\theta_N)^2$ is approximately proportional to
the conditional mean of $a_i^2$ given $x_i$, so that the A-optimal rule
can be expected to satisfy $n^{1/3}J_N'(0)\to0$ in probability.
Lemma~E.5 in the Supplementary Material proves this for the rule of
Example~\ref{ex:glm}(\ref{ex:label}).

\section{The self-sizing pilot}\label{sec:pilot}

In this section we provide a practical method for selecting the pilot
size for the pooled estimator based on Theorem~\ref{thm:rates}. The
theorem depends on
unknown quantities, which have to be estimated from
the data. Estimating
them requires a fit of the working model, so we first draw a pilot
$\mathcal U_0$ of prespecified expected size $m_0$ by uniform sampling
and estimate the second-order risk from it. A size $\widehat m\ge m_0$
is then selected by minimizing this estimate, and the pilot is extended
to size $\widehat m$ by further uniform sampling. We
call the result a \emph{self-sizing pilot}.
It takes the place of the pilot, and the sampling
rule is learned from it. The budget $n$ is fixed, and the selected size
decides only how it is divided between the pilot and the targeted
sample.

\subsection{The algorithm}\label{sec:criterion}

By Theorem~\ref{thm:risk} and its detailed form in
Proposition~E.1, the normalized risk $nR(m)$ of the pooled
estimator is approximated by the second-order risk function
\begin{equation}
 \cR_N(m)=J_N(m/n)+\frac{\Lambda_N(m/n)}{m},
 \label{eq:risk-function}
\end{equation}
where $\Lambda_N(\alpha)$ is given by~\eqref{eq:Lambda-main} with
$J_N(\alpha;\theta)$ in place of $J_N(0;\theta)$. Unlike the
leading-order approximation in Section~\ref{sec:second-order}, $\cR_N$
approximates $nR(m)$ uniformly in $m_{\min}\le m\le(1-\epsilon)n$, not
only for small $\alpha$.
Therefore we select the pilot size by minimizing an estimate of $\cR_N$
computed from the pilot $\mathcal U_0$.
The estimate replaces $\theta_N$ by the fit $\widetilde\theta_0$ of the
working model to $\mathcal U_0$ and every average over the full data by
the average over $\mathcal U_0$, which is a uniform sample. Let
$\widehat b_i(\theta)$ denote $b_i(\theta)$ computed in this way, and
let
$\widehat q_i(\alpha;\theta)=u+(1-u)\min\{1,\lambda\widehat b_i(\theta)\}$
denote the corresponding union probabilities~\eqref{eq:union}, where
the multiplier $\lambda$ is such that their average over
$\mathcal U_0$ is $\beta$. The unknown influence norms $a_i$ are
replaced by working values $\widetilde a_i$ for the units of
$\mathcal U_0$,
\begin{equation}
 \widetilde a_i^2=\widehat c\,\widehat b_i(\widetilde\theta_0)^2 .
 \label{eq:working-norms}
\end{equation}
For example, for the A-optimal rule in the full-response setting,
$\widehat c=1$ and
$\widetilde a_i=\|\widetilde H_0(\widetilde\theta_0)^{-1}\psi_i(\widetilde\theta_0)\|$
is the estimated influence norm, where $\widetilde H_0(\theta)$ is the
average of $K_i(\theta)$ over $\mathcal U_0$. In label acquisition,
$\widetilde a_i^2$ is the estimated conditional mean of $a_i^2$ given
$x_i$ under the working model.

The first term of~\eqref{eq:risk-function} is estimated by
$\widehat J(m/n;\widetilde\theta_0)$, where
\begin{equation}
 \widehat J(\alpha;\theta)=\frac1{|\mathcal U_0|}\sum_{i\in\mathcal U_0}
 \widetilde a_i^2\left\{\frac\beta{\widehat q_i(\alpha;\theta)}-\beta\right\}
 \label{eq:J-hat}
\end{equation}
and $|\mathcal U_0|$ is the number of units in $\mathcal U_0$. For the
second term, let $\widehat V$ be an estimate of $V_N$ computed from
$\mathcal U_0$: the sandwich estimator at $\widetilde\theta_0$ in the
full-response setting, and the covariance implied by the working model
in label acquisition.
With the eigenvalues
$\widehat\sigma_j^2$ and eigenvectors $\widehat e_j$ of $\widehat V$, let
\begin{equation}
 \begin{split}
 \widehat\Lambda(\alpha)=m_0\sum_{j=1}^d\Bigl[&\tfrac12\bigl\{
 \widehat J\bigl(\alpha;\widetilde\theta_0+\widehat\sigma_j\widehat e_jm_0^{-1/2}\bigr)
 +\widehat J\bigl(\alpha;\widetilde\theta_0-\widehat\sigma_j\widehat e_jm_0^{-1/2}\bigr)\bigr\}\\
 &-\widehat J(\alpha;\widetilde\theta_0)\Bigr].
 \end{split}
 \label{eq:Lambda-hat}
\end{equation}
Each term of the sum is the average increase of $\widehat J$ when
$\widetilde\theta_0$ is moved by its estimated standard deviation
$\widehat\sigma_jm_0^{-1/2}$ along $\widehat e_j$, in either direction.
The linear part of $\widehat J$ cancels, and the term is approximately
half the second derivative of $\widehat J$ along $\widehat e_j$ times
$\widehat\sigma_j^2/m_0$. Hence $\widehat\Lambda(\alpha)$ estimates
$\frac12\tr\{\nabla_\theta^2J_N(\alpha;\theta_N)V_N\}$, the second part
of $\Lambda_N(\alpha)$, which is due to the variance of the learner.
The first part, due to the bias of the learner, is not estimated. It is
negligible when $J_N(0;\theta)$ is smallest at or near $\theta_N$, as
for the A-optimal rule, and in label acquisition when the working model
is correct.

The estimated risk function and the selected size are
\begin{equation}
 \widehat{\cR}(m)=\widehat J(m/n;\widetilde\theta_0)+\frac{\widehat\Lambda(m/n)}{m},
 \qquad
 \widehat m=\arg\min_{m\in\mathcal M_n}\widehat{\cR}(m),
 \label{eq:selector}
\end{equation}
where $\mathcal M_n\subseteq[m_0,n]$ is a grid of candidate sizes. The
grid contains $n$, so that uniform sampling is among the candidates. At
$m=n$ the whole budget goes to the pilot, and $\widehat{\cR}(n)$ is the
estimated normalized risk of uniform sampling. The complete procedure is summarized in Algorithm~1.

The computational cost of Algorithm~1 is of the same order as that of
the two-step procedures of Section~\ref{sec:existing}, because its
additional computation uses the pilot $\mathcal U_0$ only. Algorithm~1
adds only Step~3, which requires the fit of the working model to
$\mathcal U_0$ and $O(m_0d^3)$ further operations for a generalized
linear model. Therefore the computational complexity of Algorithm~1 is
still $O(Nd^2)$, the same as that of the existing two-step procedures
\citep{wang2018,wang2019,ai2021,zhang2021jcgs,yu2022}.
Section~F.3 of the Supplementary Material reports the
computing times in the settings of the numerical studies below.

\begin{figure}[t]
\centering
\begin{minipage}{\textwidth}
\singlespacing
\hrule height 0.8pt
\vspace{4pt}
\noindent\textbf{Algorithm 1.} The pooled estimator with a self-sizing pilot\par
\vspace{4pt}
\hrule height 0.4pt
\vspace{3pt}
\noindent\textit{Input:} the budget $n$ and the pilot size $m_0$.\par
\vspace{2pt}
\begin{enumerate}[label=\arabic*.,leftmargin=*]
\item Draw the pilot $\mathcal U_0$ by uniform sampling with
probability $m_0/N$.
\item Specify a grid $\mathcal M_n\subseteq[m_0,n]$ of candidate sizes
that contains $n$.
\item From the units of $\mathcal U_0$, compute $\widetilde\theta_0$,
the working influence norms $\widetilde a_i$
in~\eqref{eq:working-norms} and $\widehat V$. Evaluate
$\widehat{\cR}(m)$ in~\eqref{eq:selector} on $\mathcal M_n$ and set
$\widehat m$ to its minimizer.
\item Extend the pilot to $\mathcal U$ by adding each unit outside
$\mathcal U_0$ independently with probability
$(\widehat m-m_0)/(N-m_0)$. If $\widehat m=n$, compute the unweighted
M-estimator from $\mathcal U$ and stop. Otherwise fit the learner
$\widetilde\theta$ to $\mathcal U$.
\item With $\widehat\alpha=\widehat m/n$, compute
$\widetilde q_i=q_i(\widehat\alpha;\widetilde\theta)$ for all units and
select each unit $i\notin\mathcal U$ independently with probability
$\pi_i(\widehat\alpha;\widetilde\theta)$.
\item Compute $\widehat\theta_P$ from~\eqref{eq:pooled} with weights
$1/\widetilde q_i$, and estimate its covariance by $\widehat\Sigma/n$
from~\eqref{eq:sandwich}.
\end{enumerate}
\vspace{4pt}
\hrule height 0.8pt
\end{minipage}
\end{figure}

\subsection{Theoretical properties}\label{sec:selection}

We now show that Algorithm~1 selects the best pilot size
asymptotically and that its estimator attains the smallest
second-order risk. Let $\widehat\theta_P(\widehat m)$ denote the
estimator computed by Algorithm~1, and let $m_N^*$ minimize
$\cR_N(m)$ over real $m$ in $[m_0,n]$.

\begin{theorem}[Properties of Algorithm~1]\label{thm:selection}
Suppose Conditions~A1, A2, A5,
B1--B5 and~C hold,
$\cC_N(0)\ge c$,
$\Lambda_N\ge c$, $m_0=O(n^{2/3-\iota})$ for some
$\iota>0$, and the grid $\mathcal M_n$ contains points $m_N$ with
$m_N/m_N^*\to1$. Then, as $N\to\infty$ and
$n\to\infty$, Algorithm~1 has the
following properties.
\begin{enumerate}
\item\label{thm:selection-a} The ratio $m_N^*/n^{2/3}$ is bounded away
from zero and infinity, and the size selected in Step~3 satisfies
$\widehat m/m_N^*\to1$ in probability.
\item\label{thm:selection-clt} The estimator
$\widehat\theta_P(\widehat m)$ is first-order optimal, with the
asymptotic covariance matrix $\Sigma(0)$ of the oracle design,
\begin{equation*}
 n^{1/2}\{\widehat\theta_P(\widehat m)-\theta_N\}\ \Longrightarrow\
 \Nor\{0,\Sigma(0)\},
\end{equation*}
and the sandwich estimator $\widehat\Sigma$ computed in Step~6 converges
in probability to $\Sigma(0)$.
\item\label{thm:selection-risk} The estimator
$\widehat\theta_P(\widehat m)$ attains the optimal second-order risk,
\begin{equation}
 n\,\E\|\widehat\theta_P(\widehat m)-\theta_N\|^2
 =\cR_N(m_N^*)+o(n^{-2/3}).
 \label{eq:selected-risk}
\end{equation}
\end{enumerate}
\end{theorem}

Condition~C implies the efficiency $n^{1/3}J_N'(0)\to0$
required by Theorem~\ref{thm:rates}, and under it the estimated risk
function is, to leading order, a positive multiple of $\cR_N$ plus a
constant. It holds in the cases
discussed at the end of Section~\ref{sec:second-order}, in which
Condition~B5 also holds. The condition
$m_0=O(n^{2/3-\iota})$ requires the pilot $\mathcal U_0$ to be smaller
than the optimal size.

Part~(\ref{thm:selection-a}) shows that the size selected by Algorithm~1
is asymptotically the optimal size, which is of order $n^{2/3}$.
Part~(\ref{thm:selection-clt}) shows that the estimator is first-order
optimal and that the confidence intervals based on the covariance
estimate of Step~6 are asymptotically valid.
Part~(\ref{thm:selection-risk}) shows that it also attains the smallest
second-order risk, as if the optimal size had been known in advance. Its
excess risk is therefore smaller than that of each estimator of the
form~\eqref{eq:family} with any prespecified pilot size by a factor of
order $n^{1/6}$.
Part~(\ref{thm:selection-risk}) does not follow directly from
part~(\ref{thm:selection-a}) and Theorem~\ref{thm:risk}, because
Theorem~\ref{thm:risk} gives the risk for a prespecified size, whereas
the selected size $\widehat m$ depends on the pilot, which is also used
to learn the rule and in the final fit. The proof of
part~(\ref{thm:selection-risk}) therefore requires a separate argument,
which shows that this dependence changes the normalized risk only by
$o(n^{-2/3})$.

\section{Simulation}\label{sec:simulation}

We compare the pooled estimator with uniform sampling and with four
benchmarks from Section~\ref{sec:existing}: the targeted-only
estimator, proportional weighting, stagewise weighting and the Hessian
aggregate~\eqref{eq:hessian}. The
benchmarks use a pilot of prespecified size. We report two versions of
the pooled estimator: one uses the same pilot as the benchmarks, so
that all five estimators are computed from the same sample, and the
other uses a self-sizing
pilot that starts from this pilot (Algorithm~1), with a candidate grid
of 25 geometrically spaced sizes between the pilot size and $n$. As
a reference we also report the oracle design of
Section~\ref{sec:sampling-rules}, in which every unit is selected with
probability $\pi_i(0;\theta_N)$.

We follow \citet{wang2018} to generate the full data for computational
subsampling and \citet{zhang2021jcgs} for label acquisition. In both
cases the full data have $N=100{,}000$ units and are generated once
from a logistic regression model without intercept. All procedures
have the same budget $n$. A larger self-sizing pilot therefore leaves a
smaller targeted sample.
We measure
performance by the mean squared error (MSE), the average of
$\|\widehat\theta-\theta_N\|^2$ over the replications. The figures show
the relative MSE, that is, the MSE of a procedure divided by the MSE of
uniform sampling with the same budget. A replication in
which the working model cannot be fitted to the pilot, because the
responses in the pilot are separated or nearly separated by the
covariates, is excluded for all procedures, and we report the share of
these replications.

The benchmarks may mix the targeted probabilities with uniform
probabilities (Section~\ref{sec:procedure}). The figures of this
section show all procedures without mixing, and the results with
mixing are given in Section~F of the Supplementary
Material, which also reports simulations for Poisson regression.

\subsection{Computational subsampling}\label{sec:sim-full}

All responses are available. The pooled estimator and the benchmarks
use the two-step procedure of Section~\ref{sec:rules} with the sampling
rule of Example~\ref{ex:glm}(\ref{ex:full}). The
covariate vector $x_i$ has seven components, and the response is
generated from the logistic regression model
$\pr(y_i=1\mid x_i)=\exp(x_i^\top\theta^0)/\{1+\exp(x_i^\top\theta^0)\}$,
where all entries of $\theta^0$ are 0.5. The six data sets differ in
the distribution of $x_i$, and we keep their original names. Let
$\Sigma$ denote the matrix with diagonal entries one and all other
entries 0.5, and let $\Nor(c,\Sigma)$ for a number $c$ denote the normal
distribution with all means equal to $c$ and covariance matrix
$\Sigma$.
\begin{enumerate}
\item mzNormal: $x_i\sim\Nor(0,\Sigma)$.
\item nzNormal: $x_i\sim\Nor(1.5,\Sigma)$.
\item ueNormal: $x_i\sim\Nor(0,U\Sigma U)$ with
$U=\mathrm{diag}(1,1/2,\dots,1/7)$.
\item mixNormal: $x_i\sim0.5\,\Nor(1,\Sigma)+0.5\,\Nor(-1,\Sigma)$.
\item T$_3$: $x_i\sim t_3(0,\Sigma)/10$, a multivariate $t$ distribution
with three degrees of freedom and scale matrix $\Sigma$.
\item EXP: the components of $x_i$ are independent and exponential with
rate 2.
\end{enumerate}
About 95\% of the responses are one in nzNormal and about 83\% in EXP.
In the other four data sets the two values of the response are about
equally frequent.

\begin{figure}[t]
\centering
\includegraphics[width=\textwidth]{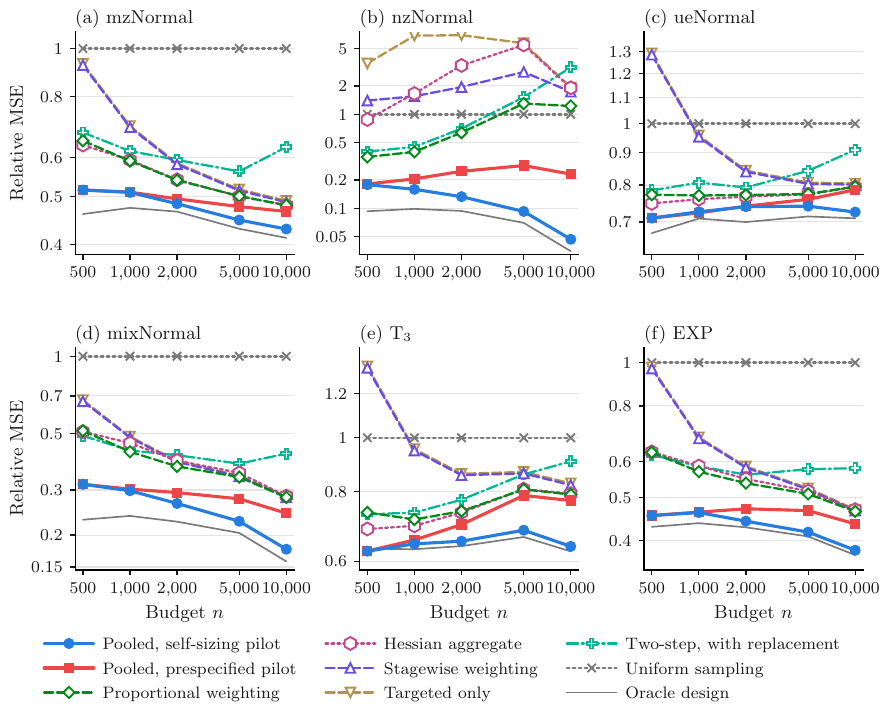}
\caption{Computational subsampling in the six data sets of
\citet{wang2018}: the relative MSE as a function of the
budget $n$, on logarithmic scales. The pilot
has 200 units. It is also the pilot from which the self-sizing pilot
starts.}
\label{fig:comp}
\end{figure}

Figure~\ref{fig:comp} shows the results for the budgets $n=500$,
$1000$, $2000$, $5000$ and $10{,}000$, based on 1000 replications. As
in \citet{wang2018}, the pilot has 200 units, and we also include their
two-step algorithm, which samples with replacement in both steps. In
nzNormal the model cannot be fitted to 1.6\% of these pilots, and six
replications in which the final fit failed are omitted for the
targeted-only estimator and for the Hessian aggregate.
With the same pilot and the
same rule, the pooled estimator has a smaller MSE than every
benchmark at each budget in all six data sets, in agreement with
Theorem~\ref{thm:first-order}. The reduction relative to the best
benchmark is up to 81\%.

With the pilot fixed at 200 units, however, the relative MSE of the
pooled estimator does not approach that of the oracle design as the
budget grows, because the learning cost $\Lambda_N/m$
in~\eqref{eq:common-expansion} does not decrease with $n$ when $m$ is
fixed. A larger budget therefore calls for a larger pilot, which the
self-sizing pilot selects from the data. Between $n=2000$ and
$n=10{,}000$ its mean size grows by a factor between 2.3 and 2.9, which
agrees with the order $n^{2/3}$ of Theorem~\ref{thm:selection}, for
which this factor is $5^{2/3}=2.9$. For $n\ge2000$ the self-sizing pilot
brings the relative MSE of the pooled estimator closer to that of the
oracle design in all six data sets, and the percentage reduction of
the MSE increases with the budget.

\begin{figure}[t]
\centering
\includegraphics[width=\textwidth]{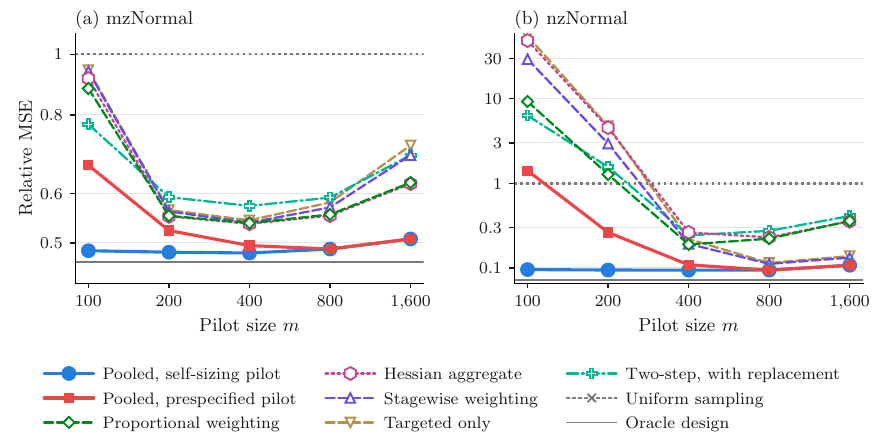}
\caption{Computational subsampling in mzNormal and nzNormal with budget
$n=5000$: the relative MSE as a function of the pilot
size $m$, on logarithmic scales. For the benchmarks and for the pooled
estimator with a prespecified pilot, $m$ is the size of this pilot, and
the first step of the two-step algorithm with replacement has $m$
units. The self-sizing pilot starts from the pilot of $m$ units. The
horizontal lines show uniform sampling and the oracle design.}
\label{fig:comp-size}
\end{figure}

Figure~\ref{fig:comp-size} shows the relative MSE as a function of the
pilot size $m$ for the budget $n=5000$ in mzNormal and nzNormal, which
represent balanced and highly unbalanced responses, respectively. With
a prespecified pilot, the MSE of every procedure depends strongly on
$m$, and the best size is not known in advance. The pooled estimator
has a smaller MSE than all four benchmarks at every pilot size, and its
MSE depends less on $m$. The self-sizing pilot does not require the
best size to be known. Whenever it starts from a pilot smaller than
this size, it extends the pilot, and the MSE of the pooled estimator is
nearly as small as with a pilot of the best size.

The data set nzNormal shows most clearly why the pilot size should be
selected from the data and not fixed in advance. Because of the
unbalanced responses, a pilot of 200 units contains only about ten
responses equal to zero, and the rule learned from it is inaccurate.
In Figure~\ref{fig:comp-size}(b) the benchmarks with this pilot are no
better than uniform sampling. With a pilot of 100 units, the model
cannot be fitted to 35\% of the pilots, and for the remaining pilots
every procedure that uses the prespecified pilot has a larger MSE than
uniform sampling. The final fit of the targeted-only estimator and of
the Hessian aggregate fails in two of these replications, which are
omitted for these two benchmarks. The self-sizing pilot starts from the
same pilots and selects a suitable size from the data, and the MSE of
the pooled estimator is then within a factor of two of that of the
oracle design.

Finally, the 95\% Wald intervals based on~\eqref{eq:sandwich} have
coverage close to the nominal level for both pooled estimators, in
agreement with Theorems~\ref{thm:clt} and~\ref{thm:selection}.
Over the data sets and budgets of
Figure~\ref{fig:comp}, the coverage, averaged over the coordinates of
$\theta_N$, is between 0.941 and 0.957 for the pooled estimator with
the pilot of 200 units and between 0.946 and 0.956 for Algorithm~1.

\subsection{Label acquisition}\label{sec:sim-label}

Only the covariates are available before sampling. The pooled estimator
and the benchmarks use the two-step procedure of Section~\ref{sec:rules}
with the sampling rule of Example~\ref{ex:glm}(\ref{ex:label}), and
Algorithm~1 uses the
working influence norms $\widetilde a_i=\widehat b_i(\widetilde\theta_0)$ and
$\widehat V=\widetilde H_0(\widetilde\theta_0)^{-1}$. The covariate vector
$x_i$ has twenty
components, and the response is generated from the logistic regression
model of Section~\ref{sec:sim-full} with all entries of $\theta^0$
equal to one. The four data sets mzNormal, nzNormal, unNormal and
mixNormal have the covariate distributions of mzNormal, nzNormal,
ueNormal and mixNormal in Section~\ref{sec:sim-full}, with $\Sigma$ and
$U$ of dimension 20 and with means $0.5$ in place of $1.5$ in nzNormal
and $\pm0.5$ in place of $\pm1$ in mixNormal. About 75\% of the
responses are one in nzNormal. In the other three data sets the two
values of the response are about equally frequent.

\citet{zhang2021jcgs} use a pilot of 500 units. With twenty covariates,
the responses in a pilot of this size can be separated or nearly
separated by the covariates, and the model then cannot be fitted. We
find that this occurs for about 15\% of such pilots in nzNormal and in
mixNormal. We
therefore use a pilot of 600 units. The model cannot be fitted to
0.5\% of these pilots in mzNormal, 3.8\% in nzNormal and 4.9\% in
mixNormal, and it can be fitted to all of them in unNormal. The budgets
are $n=2000$, $5000$, $10{,}000$ and $20{,}000$, and the results are
based on 1000 replications.

\begin{figure}[t]
\centering
\includegraphics[width=\textwidth]{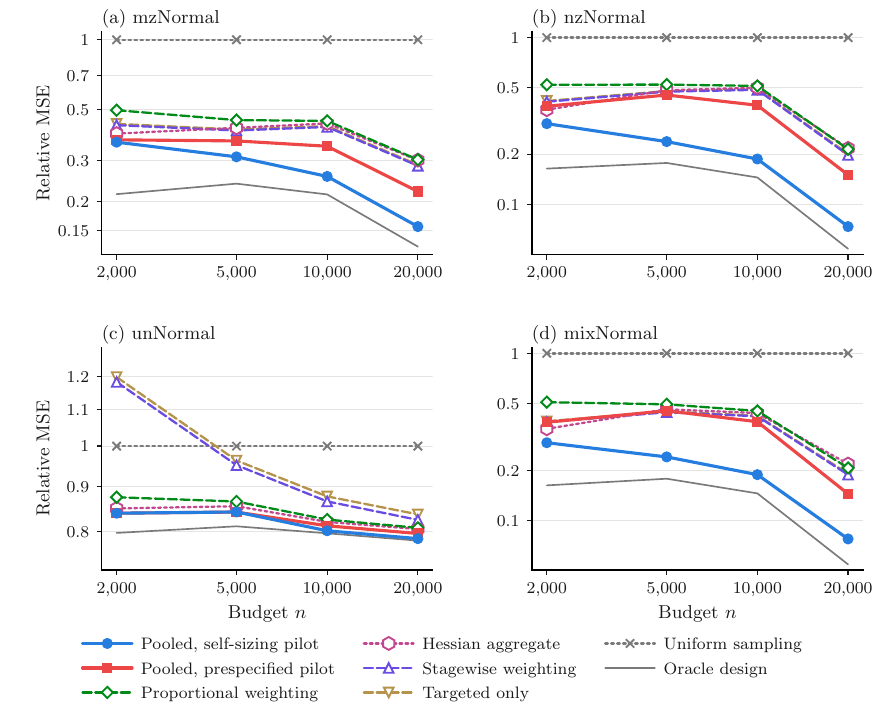}
\caption{Label acquisition in the four data sets of
\citet{zhang2021jcgs}: the relative MSE as a function of
the budget $n$, on logarithmic scales. The
pilot has 600 units, and the self-sizing pilot starts from this
pilot.}
\label{fig:label}
\end{figure}

Figure~\ref{fig:label} shows the results. The pooled estimator with the
self-sizing pilot has a smaller MSE than every benchmark at each budget
in all four data sets, by up to 63\%. A pilot of 600 units is small for
a rule with twenty covariates. The self-sizing pilot keeps the 600
units in 90\% to 100\% of the replications at $n=2000$ and extends them
at the larger budgets, to about 1500 to 1800 units on average at
$n=20{,}000$. The extension reduces the MSE of the pooled estimator by
up to 52\%, to at most 1.42 times that of the oracle design.

\begin{figure}[t]
\centering
\includegraphics[width=\textwidth]{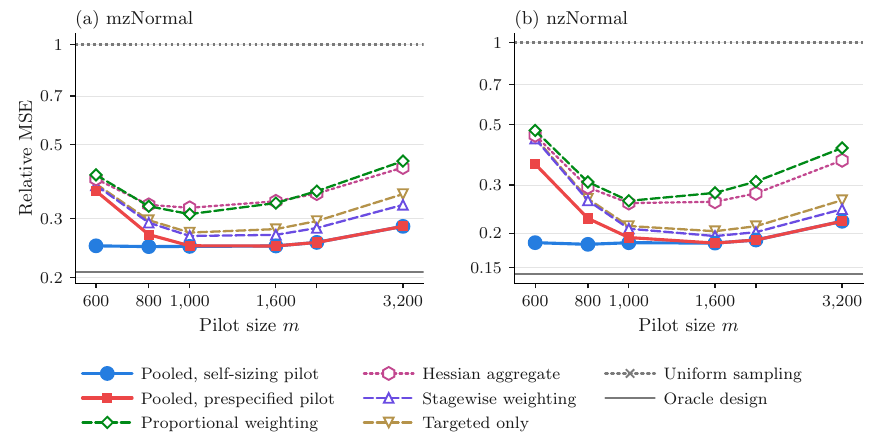}
\caption{Label acquisition in mzNormal and nzNormal with budget
$n=10{,}000$: the relative MSE as a function of the pilot
size $m$, on logarithmic scales. For the benchmarks and for the pooled
estimator with a prespecified pilot, $m$ is the size of this pilot. The
self-sizing pilot starts from the pilot of $m$ units. The horizontal
lines show uniform sampling and the oracle design.}
\label{fig:label-size}
\end{figure}

Figure~\ref{fig:label-size} shows the relative MSE as a function of the
pilot size $m$ for the budget $n=10{,}000$ in mzNormal and nzNormal.
The pattern is consistent with Figure~\ref{fig:comp-size}.
The pooled estimator
has a smaller MSE than every benchmark at each pilot size. Whenever the
self-sizing pilot starts from a pilot smaller than the best size, the
MSE of the pooled estimator is nearly as small as with a pilot of the
best size.

The 95\% Wald intervals are less accurate in this setting than in
Section~\ref{sec:sim-full}. For the pooled estimator with the
prespecified pilot of 600 units, the coverage is between 0.891 and
0.950 over the four data sets and is below the nominal level in three
of them.
The self-sizing
pilot reduces this undercoverage where it extends the pilot: for
$n\ge5000$ the coverage for Algorithm~1 is between 0.928 and 0.950,
compared with 0.944 to 0.954 for uniform sampling.

\section{Applications}\label{sec:application}

We apply the procedures of Section~\ref{sec:simulation} to two data
sets, one for computational subsampling and one for label acquisition.
The two-step algorithm with replacement is not included. In both
applications the full data are fixed, and the sampling is repeated 1000
times. The working model is a logistic regression model with an
intercept. The candidate grid of Algorithm~1, the relative MSE and the
exclusion of
replications in which the model cannot be fitted to the pilot are as in
Section~\ref{sec:simulation}. The figures show all procedures without
mixing, and Section~F of the Supplementary Material
gives the results with mixing.

\subsection{Computational subsampling: SUSY data}\label{sec:app-susy}

The SUSY data of \citet{baldi2014} come from high-energy physics. They
contain $N=5{,}000{,}000$ simulated collision events, and the response
indicates whether an event comes from a process that produces
supersymmetric particles ($y_i=1$) or from a background process
($y_i=0$). The response is one for 45.8\% of the events. The covariates
are the 18 kinematic features of the data set and an intercept, so that
$d=19$. The pooled estimator and the benchmarks use the two-step
procedure of Section~\ref{sec:rules} with the sampling rule of
Example~\ref{ex:glm}(\ref{ex:full}).
\citet{wang2018} analyse these data with a pilot of 200 units, and we
use the same pilot size. The budgets are $n=1000$, $2000$, $5000$,
$10{,}000$ and $20{,}000$, between 0.02\% and 0.4\% of the full data.
The model can be fitted to every pilot. One run of Algorithm~1 takes
about 1.3 seconds on one processor core, compared with 10 seconds for
the full-data estimator (Section~F.3 of the
Supplementary Material).

\begin{figure}[t]
\centering
\includegraphics{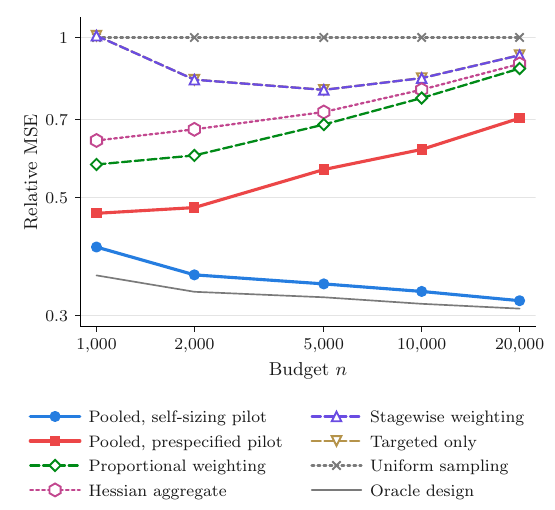}
\caption{Computational subsampling with the SUSY data: the relative MSE
as a function of the budget $n$, on logarithmic scales. The pilot has
200 units, and the self-sizing pilot starts from this pilot.}
\label{fig:susy}
\end{figure}

Figure~\ref{fig:susy} shows the results. In these data the gain from
the optimal sampling rule is large: the MSE of the oracle design is
64--69\% below that of uniform sampling. With the same pilot and the
same rule, the pooled estimator has a smaller MSE than every benchmark
at each budget, by 18--20\% relative to the best one. With the pilot
fixed at 200 units, however, it falls further behind the oracle design
as the budget grows, as in Section~\ref{sec:sim-full}. The mean size of
the self-sizing pilot grows by a factor of 4.2 between $n=2000$ and
$n=20{,}000$, which agrees with the order $n^{2/3}$ of
Theorem~\ref{thm:selection}, for which this factor is $10^{2/3}=4.6$.
With the self-sizing pilot the MSE of the pooled estimator is at most
13\% above that of the oracle design and 30--63\% below that of the best
benchmark.
The 95\% Wald intervals based on~\eqref{eq:sandwich} have coverage
close to the nominal level, between 0.944 and 0.956 for both pooled
estimators.

\subsection{Label acquisition: NHANES data}\label{sec:app-nhanes}

The data are those of the National Health and Nutrition Examination
Survey (NHANES) from 2017 to March 2020 \citep{stierman2021}. The
survey combines interviews, physical examinations and laboratory
analyses of blood samples. The response is obtained from the blood
sample: $y_i=1$ if the glycohemoglobin of participant $i$ is at least
5.7\%, the lower limit of the range that identifies prediabetes
\citep{ada2022}, and $y_i=0$ otherwise. The covariates require no blood
sample. They are age, sex, race and Hispanic origin in six categories,
body mass index, waist circumference, and the answers to two questions:
whether a doctor or other health professional has told the participant
that he or she has high blood pressure, and whether a close relative
has had diabetes. Age, body mass index and waist circumference are
standardized. With the intercept, $d=12$. The full data are the
$N=6363$ participants aged 20 or older who are not pregnant, have not
been told by a doctor or other health professional that they have
diabetes, and have complete records. The response is one for 36.1\% of
them. We do not use the survey weights.

All responses are recorded, so that $\theta_N$ and the MSE can be
computed. They serve only this evaluation, and the response of a unit
is not used before the unit is sampled.
The pooled estimator and the benchmarks use the two-step procedure of
Section~\ref{sec:rules} with the sampling rule of
Example~\ref{ex:glm}(\ref{ex:label}), and Algorithm~1 is applied as in
Section~\ref{sec:sim-label}. \citet{zhang2021jcgs} note that the pilot
can be of the same order of magnitude as the number of covariates, and
we consider pilots of 100 and of 200 units, with the budgets $n=1000$,
$2000$ and $3000$, which are between 16\% and 47\% of the full data.
The model cannot be fitted to 34.1\% of the pilots of 100 units and to
7.4\% of the pilots of 200 units, in most cases because the smallest
category of race and Hispanic origin, to which 4.5\% of the participants
belong, has no unit or only one value of the response in the pilot.
These replications are excluded for all procedures.

\begin{figure}[t]
\centering
\includegraphics[width=\textwidth]{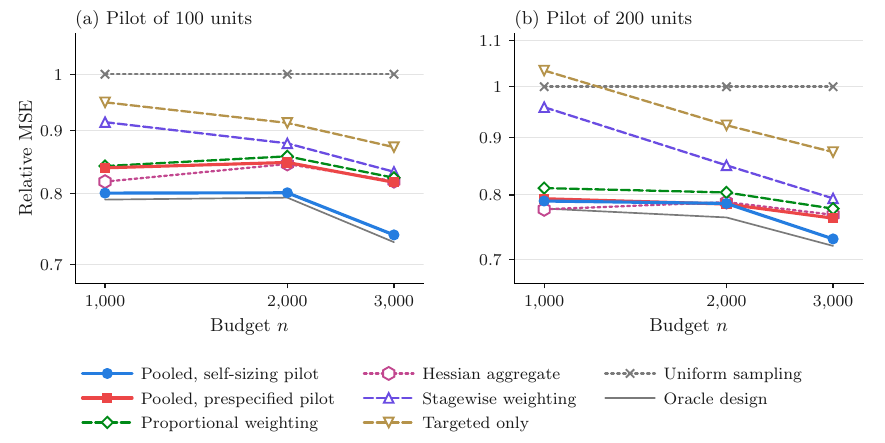}
\caption{Label acquisition with the NHANES data: the relative MSE as a
function of the budget $n$, on logarithmic scales, with a pilot of
(a)~100 units and (b)~200 units. The self-sizing pilot starts from the
pilot of the panel.}
\label{fig:nhanes}
\end{figure}

Figure~\ref{fig:nhanes} shows the results for the two pilots.
The pooled estimator with the self-sizing pilot has an
MSE within about 3\% of that of the oracle design at every budget and
for both pilots, and between 10\% below and 2\% above that of the best
benchmark. For both pilots and both pooled estimators, the 95\% Wald
intervals have coverage close to the nominal level, between 0.945 and
0.951.

\section{Discussion}\label{sec:discussion}

The pooled estimator treats the pilot as part of a single
Poisson design. With a fixed rule this is a Rao--Blackwellization
of the usual ways of combining the two samples. With a learned
rule it creates a dependence between the rule and the
final sample, but this dependence is negligible at first order and
contributes $O(n^{-1})$ to the normalized risk. The main benefit
appears at second order. For an
efficient rule the cost of uniform sampling is quadratic and not linear
in the pilot fraction, so that the best pilot is larger and learns the
rule more accurately. In computational subsampling the pooled estimator can
replace the combined estimators of existing procedures that use Poisson
sampling without any change in how the subsample is drawn.

The $O(n^{-1})$ bound for the reuse of the pilot rests on the
stability of the learner: a finite-dimensional M-estimator changes by
$O(m^{-1})$ when one unit is removed from the pilot. For learners
whose fitted value of $b_i$ for a unit depends strongly on the data of
that unit,
such as nearest-neighbour or
tree-based predictors of the influence magnitude, this stability can
fail and the reuse can introduce bias at first order.

In label acquisition the working model enters twice, in $b_i(\theta)$
and in the choice of the pilot size, whereas the
validity of inference does not depend on it
(Theorem~\ref{thm:clt}). When the working model is in doubt, a
natural alternative is to learn the conditional magnitude of the
influence function from the residuals in the pilot with a
flexible learner, which would give the A-optimal rule without a
parametric model.
The learning cost of such a learner
decreases more slowly than $m^{-1}$, so that the trade-off between the
cost of uniform sampling and the learning cost differs from the one
obtained here, and so do the resulting pilot sizes. We leave this
extension to future work.

The results in this paper are stated for the risk
$\E\|\widehat\theta_P-\theta_N\|^2$ and therefore for A-optimality, but
they generalize readily to other optimality criteria, such as
L-optimality, with $a_i$ replaced by the norm of the transformed
influence vector.
The second-order theory assumes that the
calibrated probabilities are not capped at one and that $b_i(\theta)$
is bounded away from zero, whereas the first-order theory allows
capping.
Finally, the results concern Poisson designs.
For fixed-size designs, such as conditional Poisson sampling or sampling
with replacement, the union probability in the pooled weight is
approximate.

\section*{Data availability}
The SUSY data are available from the UCI Machine Learning Repository at
\url{https://doi.org/10.24432/C54606}. The NHANES data are the
demographics, glycohemoglobin, body measures, blood pressure and
cholesterol, medical conditions and diabetes files of the 2017 to March
2020 pre-pandemic data, available from the National Center for Health
Statistics at
\url{https://wwwn.cdc.gov/nchs/nhanes/continuousnhanes/default.aspx?Cycle=2017-2020}.
Code that reproduces all numerical results is provided with the
submission.

\section*{Acknowledgements}
Lin Wang was supported by NSF grants DMS-2610567 and DMS-2413741 and by
the Central Indiana Corporate Partnership AnalytiXIN Initiative.

\begingroup
\raggedright
\singlespacing

\endgroup

\end{document}

\maketitle

Sections, equations, theorems, figures and examples numbered without a
letter are those of the main paper.

\appendix
\numberwithin{equation}{section}
\numberwithin{lemma}{section}
\numberwithin{proposition}{section}

\section{Regularity conditions}\label{app:conditions}

We consider a sequence of full data sets indexed by $N$, with
$n=n_N\to\infty$ and $\beta=n/N\le\bar\beta<1$. Throughout, $c$, $C$,
$\epsilon$ and $r_0$ denote positive
constants that do not depend on $N$, $i$, $m$ or the sampling variables,
and their values may change from line to line.

\paragraph{Sampling variables.} The designs are realized through
independent uniform random variables $T_1,\ldots,T_N$ and
$W_1,\ldots,W_N$ on $(0,1)$. A pilot of expected size $m$ consists of
the units with $A_i(m)=\ind(T_i\le m/N)=1$, and we write $A_i=A_i(m)$
when the size is clear from the context. The targeted selection is
$B_i=\ind(W_i\le\pi_i)$. Outside the pilot $B_i$ is the indicator of
Step~2, and the targeted sample consists of the units with
$(1-A_i)B_i=1$. Given the pilot, the indicators $B_i$ are independent
with the probabilities of the main text.

\paragraph{Notation.} The learner is the fit $\widetilde\theta_m$ of
the loss to the pilot in~\textup{(1)}, and
$V_N=N^{-1}\sum_iz_iz_i^\top$ as in Section~4. The
dimension $d$ is fixed. The fit to the targeted sample is the
targeted-only estimator, the estimator~\textup{(4)} with
$\omega=0$, and we denote it by $\widehat\theta_T$.

\paragraph{First-order conditions.} In these conditions
$\alpha_0\in[0,1]$ is the limit of the pilot fraction.
\begin{enumerate}[label=(A\arabic*),ref=A\arabic*]
\item\label{A:loss} \emph{Loss.} The set $\Theta$ is compact and convex,
and the closed $r_0$-neighbourhood $\Theta_N$ of $\theta_N$ lies in the
interior of $\Theta$. Each $\ell_i$ is convex on $\Theta$ and twice
continuously differentiable on $\Theta_N$, $\psi_i$ and $K_i$ are
bounded by $C$ on $\Theta_N$, $K_i$ is $C$-Lipschitz on $\Theta_N$,
and the smallest eigenvalue of $H_N$ is at least $c$.
\item\label{A:budget} \emph{Pilot sizes.} All pilot sizes considered,
prespecified or candidate, lie in a set
$\mathcal M_n\subseteq[m_{\min},n]$ with $m_{\min}/\log n\to\infty$. For
Algorithm~1, $m_{\min}$ is the size $m_0$ of the pilot.
\item\label{A:learner} \emph{Learner.}
$\sup_{m\in\mathcal M_n}\|\widetilde\theta_m-\theta_N\|\to0$ in
probability.
\item\label{A:prob} \emph{Probabilities.} On
$\mathcal V=\{(\alpha,\theta)\in[0,1]\times\Theta:|\alpha-\alpha_0|\le r_0,
\|\theta-\theta_N\|\le r_0\}$, $\sum_iq_i(\alpha;\theta)=n$,
$c\le q_i(\alpha;\theta)/\beta\le C$, and $q_i/\beta$ and $\pi_i/\beta$
are $C$-Lipschitz in $(\alpha,\theta)$.
\item\label{A:limit} \emph{Limit.} $\Sigma_N(\alpha_0;\theta_N)\to\Sigma(\alpha_0)$.
\item\label{A:select} \emph{Selected size (Theorem~5
only).} The size $\widehat m$ of the self-sizing pilot is a function of
the data of the pilot~$\mathcal U_0$ and of information available
before sampling, and
$\widehat m/n\to\alpha_0$ in probability.
\end{enumerate}

Condition~\ref{A:learner} holds under Conditions~\ref{A:loss}
and~\ref{A:budget} (Lemma~\ref{lem:pilot}). Lemmas~\ref{lem:calibration}
and~\ref{lem:calibration-zero} give primitive conditions for
Condition~\ref{A:prob}.

\paragraph{Second-order conditions.}
\begin{enumerate}[label=(B\arabic*),ref=B\arabic*]
\item\label{B:smooth} \emph{Smoothness.} Condition~\ref{A:loss} holds,
and each $\ell_i$ is four times continuously differentiable on
$\Theta_N$ with derivatives bounded by $C$ and fourth derivatives that
are $C$-Lipschitz.
\item\label{B:scores} \emph{Sampling rule.} The sampling rule has the
form~\textup{(3)}. For $\theta\in\Theta_N$,
$c\le b_i(\theta)\le C$, $b_i$ is four times continuously differentiable
with derivatives bounded by $C$, and $\beta C/c\le1-\epsilon$.
\item\label{B:sizes} \emph{Pilot sizes.}
$m_{\min}\le m\le(1-\epsilon)n$ and $m_{\min}/\log n\to\infty$.
\item\label{B:conv} \emph{Conventions.} Every M-estimator is a minimizer
over $\Theta$, chosen measurably when it is not unique. If $\widetilde\theta_m\notin\Theta_N$, the rule
uses $b_i\equiv1$.
\item\label{B:initial} \emph{Quantities computed from the pilot
(Theorem~5 only).} For every $\delta>0$ the
following holds with probability $1-O(n^{-3})$. First,
$\|\widehat V-V_N\|\le\delta$. Secondly, for every unit $i$ of
$\mathcal U_0$, the function $\widehat b_i$ of
Section~5.1 is four times continuously differentiable
on $\Theta_N$ with derivatives bounded by $C$, and $\widehat b_i$ and
its first two derivatives differ from those of $b_i$ by at most
$\delta$ on $\Theta_N$.
\end{enumerate}

Under Condition~\ref{B:scores} no probability in~\textup{(3)} is
capped. Indeed, with $r_i(\theta)=Nb_i(\theta)/\sum_jb_j(\theta)\in[c/C,C/c]$,
\begin{equation}
 q_i(\alpha;\theta)=\beta\{\alpha+(1-\alpha)r_i(\theta)\},\qquad
 \pi_i(\alpha;\theta)=\frac{\beta(1-\alpha)r_i(\theta)}{1-\alpha\beta},
 \label{eq:explicit}
\end{equation}
and both are at most $\beta C/c\le1-\epsilon$. In particular
$(1-u)\pi_i(\alpha;\theta)=\beta(1-\alpha)r_i(\theta)$, because
$u=\alpha\beta$. Hence Condition~\ref{A:prob} and the lower bound on
$\pi_i$ in Proposition~\ref{prop:existing} hold on $[0,1]\times\Theta_N$
(on $[0,1-\epsilon]\times\Theta_N$ for the lower bound), and
the function $J_N(\alpha;\theta)$ is four times continuously
differentiable in $\theta$, with derivatives bounded uniformly in
$\alpha$. The convention for $\widetilde\theta_m\notin\Theta_N$ in
Condition~\ref{B:conv} serves the proofs only: this event has
probability $O(n^{-4})$ by~\eqref{eq:learner-tail}.

\paragraph{Weights.} The second-order results of
Section~\ref{app:second-order} are proved for estimators of the
form~\textup{(4)} in which the coefficient may differ across units
and depend on the rule. We write such an estimator as
\begin{equation}
 \widehat\theta=\arg\min_{\theta\in\Theta}\sum_{i=1}^N
 \{A_i\,g_i+(1-A_i)B_i\,h_i\}\,\ell_i(\theta),
 \qquad
 g_i=\frac{\omega_i}u,\quad h_i=\frac{1-\omega_i}{(1-u)\pi_i},
 \label{eq:weighted}
\end{equation}
so that $g_i$ is the weight of unit $i$ if it is in the pilot and $h_i$
is its weight if it is in the targeted sample. The weights satisfy
$ug_i+(1-u)\pi_ih_i=1$, which gives the weight
$A_ig_i+(1-A_i)B_ih_i$ of every unit expectation one when
the rule is known. Conversely, nonnegative weights with this property
are of this form with $\omega_i=ug_i$ between zero and one. The weights
are functions $g_i(\alpha;\theta)$ and
$h_i(\alpha;\theta)$ of the pilot fraction and of the parameter of the
rule, and the estimator uses them at $\theta=\widetilde\theta_m$.
\begin{enumerate}[label=(G),ref=G]
\item\label{G:weights} \emph{Weights (Section~\ref{app:second-order} only).}
For $0<\alpha\le1-\epsilon$ and $\theta\in\Theta$,
$g_i(\alpha;\theta)\ge0$, $h_i(\alpha;\theta)\ge0$,
$ug_i(\alpha;\theta)+(1-u)\pi_i(\alpha;\theta)h_i(\alpha;\theta)=1$
and $\beta g_i(\alpha;\theta)\le C$, where $\pi_i(\alpha;\theta)$ is
the probability given by $b_i\equiv1$ (Condition~\ref{B:conv}) if
$\theta\notin\Theta_N$. On $\Theta_N$, $\beta g_i$ is
four times continuously differentiable in $\theta$ with derivatives
bounded by $C$.
\end{enumerate}
Under Conditions~\ref{B:scores} and~\ref{G:weights},
$h_i=(1-ug_i)/\{(1-u)\pi_i\}$ and
$(1-u)\pi_i=\beta(1-\alpha)r_i(\theta)$ by~\eqref{eq:explicit}, so
that $\beta h_i$ is bounded and, on $\Theta_N$, four times
continuously differentiable in $\theta$ with bounded derivatives. Since
$\beta g_i=\omega_i/\alpha$, Condition~\ref{G:weights} requires that
$\omega_i\le C\alpha$ and that $\omega_i/\alpha$ is smooth in $\theta$.
The pooled estimator satisfies it with
$\beta g_i=\beta h_i=1/\{\alpha+(1-\alpha)r_i(\theta)\}$. An estimator
with a common coefficient $\omega=\kappa\alpha$ satisfies it whenever
$0\le\kappa\le C$ and $\kappa\alpha\le1$, with $\beta g_i=\kappa$. The targeted-only estimator,
stagewise weighting and proportional weighting are the cases
$\kappa=0$, $\kappa=\beta$ and $\kappa=1$.

\paragraph{Rules proportional to the influence norms.} Let $r_i=r_i(\theta_N)$ and
$s_i(\alpha)=\alpha+(1-\alpha)r_i$, and let $\nabla r_i$ and
$\nabla^2r_i$ denote the first two derivatives of $r_i(\theta)$ at
$\theta_N$. For $0\le\alpha\le1$, let $\mathcal H_\alpha$ be the set of
the following sequences $t=(t_1,\ldots,t_N)$, each defined by one
expression for all units: $t_i=(r_i-1)/r_i^2$,
$t_i=(1-r_i)^2/\{r_i^2s_i(\alpha)\}$, and $t_i$ equal to a fixed
component of $\nabla r_i/s_i(\alpha)^2$, of
$\nabla r_i\nabla r_i^\top/s_i(\alpha)^3$ or of
$\nabla^2r_i/s_i(\alpha)^2$. The set has at most $2+d+2d^2$ elements.
\begin{enumerate}[label=(C),ref=C]
\item\label{C:calib} \emph{Rule proportional to the influence norms on
average (Theorem~5 only).} There are constants $c_N$ with
$c\le c_N\le C$ such that, for $e_i=a_i^2-c_Nb_i(\theta_N)^2$,
\begin{equation*}
 n^{1/3}\sup_{0\le\alpha\le1}\max_{t\in\mathcal H_\alpha}\left|\frac1N\sum_{i=1}^Ne_it_i\right|\to0 .
\end{equation*}
\end{enumerate}
In the full-response setting the A-optimal rule has
$b_i(\theta_N)=a_i$, so
Condition~\ref{C:calib} holds with $c_N=1$ and $e_i=0$.

The part of Condition~\ref{B:initial} on $\widehat b_i$ holds for the
rules of Example~1 when the covariates are bounded. For
these rules
$\widehat b_i(\theta)=b_i(\theta)\rho_i(\theta)$ with
\begin{equation*}
 \rho_i(\theta)=\frac{\|\widetilde H_0(\theta)^{-1}x_i\|}{\|H_N(\theta)^{-1}x_i\|},
\end{equation*}
and $\widetilde H_0(\theta)$ and its derivatives up to order four are
averages over $\mathcal U_0$ of bounded Lipschitz functions of $\theta$.
By the bound~\eqref{eq:pilot-average} for such averages, with
probability $1-O(n^{-4})$ they differ from $H_N(\theta)$ and its
derivatives by at most $\delta$ on $\Theta_N$. Then $\rho_i$ and its
derivatives up to order four differ from one and from zero by at most
$C\delta$ for every unit, because $\rho_i$ depends on $x_i$ only through
$x_i/\|x_i\|$, and the assertion follows from
Condition~\ref{B:scores}. In the full-response setting $\widehat V$ is
the sandwich estimator computed from $\mathcal U_0$ at
$\widetilde\theta_0$. It consists of averages over $\mathcal U_0$ of
bounded Lipschitz functions, evaluated at $\widetilde\theta_0$, so
that the part of
Condition~\ref{B:initial} on $\widehat V$ follows
from~\eqref{eq:pilot-average} and the exponential
bound~\eqref{eq:learner-tail} for the learner. In label acquisition
this part is treated in Lemma~\ref{lem:working}.

For label acquisition with the rule of Example~1(b) we use the
following condition on the generation of the full data.
\begin{enumerate}[label=(W),ref=W]
\item\label{W:model} \emph{Working model.} The pairs $(x_i,y_i)$,
$i=1,\ldots,N$, are independent, $\|x_i\|\le C$, and there are
$\theta^0$ and $\varphi\in[c,C]$ such that
$\E(y_i\mid x_i)=\cB'(x_i^\top\theta^0)$,
$\Var(y_i\mid x_i)=\varphi\cB''(x_i^\top\theta^0)$ and
$\E[\{y_i-\cB'(x_i^\top\theta^0)\}^4\mid x_i]\le C$. With probability
tending to one, the full data satisfy Conditions~\ref{A:loss},
\ref{B:smooth} and~\ref{B:scores}.
\end{enumerate}

\section{Proofs for Section~3.2}\label{app:fixed}

Throughout this section the rule $\pi_i(\alpha;\theta)$ is given, and
$\pi_i$ and $q_i$ are its probabilities. The pooled estimator, the
estimators of the form~\textup{(4)} and the fits to the pilot and
to the targeted sample minimize weighted losses
$\sum_iw_i\ell_i(\theta)$ with weights of expectation one, and the
linear term of such a fit is $N^{-1}\sum_iw_iz_i$, as for the
weighted estimator of Section~2.3. Since
$\theta_N$ minimizes the full-data
loss, $\sum_iz_i=0$, so that the linear term equals
$N^{-1}\sum_i(w_i-1)z_i$, a sum of independent terms with expectation
zero. We write $L_P$ for this sum with the weights $D_i/q_i$ of the pooled
estimator, and $L_U$ and $L_T$ for the sums with the weights $A_i/u$ and
$(1-A_i)B_i/\{(1-u)\pi_i\}$ of the fits to the
pilot and to the targeted sample. The estimator $\widehat\theta_\omega$ has
the linear term $L_\omega=\omega L_U+(1-\omega)L_T$. The weight of unit
$i$ in~\textup{(4)} has the variance factor
$v_i^\omega=\omega^2/u+(1-\omega)^2/\{(1-u)\pi_i\}-1$, so that the
covariance matrix of $L_\omega$, normalized by $n$, is
$\Sigma_N^\omega(\alpha;\theta)=nN^{-2}\sum_iv_i^\omega z_iz_i^\top$, and
the weight in~\textup{(4)} with $\omega=u/q_i$ is the pooled weight
$D_i/q_i$. More generally, a
combination $C\widetilde\theta_m+(I_d-C)\widehat\theta_T$ of the two fits
with a fixed $d\times d$ matrix $C$ has linear term
$L_C=CL_U+(I_d-C)L_T$, and $L_\omega$ is the case $C=\omega I_d$. To
first order the Hessian aggregate~\textup{(5)} is the combination
with $C=(m/n)I_d$ (Proposition~\ref{prop:aggregate}).

\begin{proposition}[Pooling as a conditional expectation]\label{prop:pooling}
Suppose $0<u<1$ and $\pi_i>0$ for every unit. For arbitrary vectors
$z_i$ in these sums and every fixed $d\times d$ matrix $C$,
\begin{equation*}
 \E(L_C\mid D_1,\ldots,D_N)=L_P .
\end{equation*}
Consequently $\Cov(L_C)-\Cov(L_P)$ is positive semidefinite. In
particular, for every coefficient $\omega$,
\begin{equation}
 \Cov(L_\omega)-\Cov(L_P)
 =\frac1{N^2}\sum_{i=1}^N
 \frac{q_i(\omega-u/q_i)^2}{u(1-u)\pi_i}\,z_iz_i^\top .
 \label{eq:diff-family}
\end{equation}
For $t\in\mathbb R^d$, the quadratic form of this matrix in $t$ is
strictly positive whenever $t^\top z_i\ne0$ for some unit with
$\omega\ne u/q_i$.
\end{proposition}

Given the retained units, the sample through which a unit entered
carries no information about $\theta_N$, and the pooled weight is the
average of the other weights over it. In this sense pooling is a
Rao--Blackwellization of the estimators of the
form~\textup{(4)} and of the combinations of the two fits. The
coefficient of $z_iz_i^\top$ in~\eqref{eq:diff-family} is
$v_i^\omega-(1-q_i)/q_i$, so that $v_i^\omega\ge(1-q_i)/q_i$ for every
unit, with equality only if $\omega=u/q_i$. The best coefficient for
unit $i$ is therefore $u/q_i$, the coefficient of the pooled estimator,
and $(1-q_i)/q_i$ is the factor of the pooled estimator
in~\textup{(8)}. For a matrix $C$ the proof
gives $\Cov(L_C)-\Cov(L_P)=N^{-2}\sum_iG_i$ with
\begin{equation}
 G_i=\frac1u\,Cz_iz_i^\top C^\top
   +\frac1{(1-u)\pi_i}\,(I_d-C)z_iz_i^\top(I_d-C)^\top
   -\frac1{q_i}\,z_iz_i^\top .
 \label{eq:diff-separate}
\end{equation}

\begin{proof}[Proof of Proposition~\ref{prop:pooling}]
Let $\Omega_i=CA_i/u+(I_d-C)(1-A_i)B_i/\{(1-u)\pi_i\}$, so that
$L_C=N^{-1}\sum_i(\Omega_i-I_d)z_i$. Both $A_i$ and $(1-A_i)B_i$ vanish
when $D_i=0$, and $\pr(A_i=1\mid D_i=1)=u/q_i$ and
$\pr\{(1-A_i)B_i=1\mid D_i=1\}=(1-u)\pi_i/q_i$. Hence
$\E(A_i/u\mid D_i)=\E[(1-A_i)B_i/\{(1-u)\pi_i\}\mid D_i]=D_i/q_i$ and
$\E(\Omega_i\mid D_i)=(D_i/q_i)I_d$. The pairs $(A_i,B_i)$ are
independent across units, so that
$\E(L_C\mid D_1,\ldots,D_N)=L_P$, and the law of total
covariance gives $\Cov(L_C)-\Cov(L_P)=\E\{\Cov(L_C\mid D_1,\ldots,D_N)\}$,
which is positive semidefinite. Since $A_i(1-A_i)=0$,
\begin{equation*}
 \E(\Omega_iz_iz_i^\top\Omega_i^\top)
 =\frac1u\,Cz_iz_i^\top C^\top
 +\frac1{(1-u)\pi_i}\,(I_d-C)z_iz_i^\top(I_d-C)^\top ,
\end{equation*}
and $\E\{(D_i/q_i)^2\}z_iz_i^\top=q_i^{-1}z_iz_i^\top$. Both
$\Omega_iz_i$ and $(D_i/q_i)z_i$ have expectation $z_i$, so that the
difference of their covariance matrices is $G_i$
in~\eqref{eq:diff-separate}. For $C=\omega I_d$ this is
$G_i=[\omega^2/u+(1-\omega)^2/\{(1-u)\pi_i\}-1/q_i]z_iz_i^\top$. The
function $\omega\mapsto\omega^2/u+(1-\omega)^2/\{(1-u)\pi_i\}$ is
quadratic with second derivative $2q_i/\{u(1-u)\pi_i\}$, because
$q_i=u+(1-u)\pi_i$, and it attains its minimum $1/q_i$ at
$\omega=u/q_i$. Therefore
\begin{equation*}
 \frac{\omega^2}u+\frac{(1-\omega)^2}{(1-u)\pi_i}-\frac1{q_i}
 =\frac{q_i(\omega-u/q_i)^2}{u(1-u)\pi_i},
\end{equation*}
which gives~\eqref{eq:diff-family}. The quadratic form in $t$ is a sum
of nonnegative multiples of the terms $(t^\top z_i)^2$, and a
coefficient is positive exactly when $\omega\ne u/q_i$.
\end{proof}

\section{Calibration}\label{app:calibration}

The following lemmas give sufficient conditions for
Condition~\ref{A:prob}, including capped probabilities.

\begin{lemma}[Calibration with $b_i$ bounded away from zero]\label{lem:calibration}
Suppose $c\le b_i(\theta)\le C$, the functions $b_i$ are uniformly
Lipschitz in $\theta$, and $\beta\le1-\epsilon$. For $u=\alpha\beta$, $0\le\alpha\le1$,
let $t=(\beta-u)/(1-u)$ and solve $N^{-1}\sum_i\min(1,\lambda b_i)=t$.
The solution is unique for $t>0$, and
\begin{equation*}
 \frac tC\le\lambda\le\frac tc,\qquad
 \frac cC\,\beta\le q_i\le\frac Cc\,\beta .
\end{equation*}
Moreover $q_i/\beta$ and $\pi_i/\beta$ are uniformly Lipschitz in
$(\alpha,\theta)$, including at caps.
\end{lemma}

\begin{proof}
The left-hand side $N^{-1}\sum_i\min(1,\lambda b_i)$ of the calibration
equation is continuous in $\lambda$
and strictly increasing until it reaches one. Evaluating it at $t/C$ and
$t/c$ brackets the root, and substitution gives the bounds on $q_i$. For
fixed $b_i$ and targets not exceeding $\beta$, its one-sided slopes
at the root are at least $c(1-\beta)$, because the proportion of
capped units is at most $t\le\beta$ and every uncapped unit
contributes at least $c$. Since $|\partial t/\partial\alpha|\le\beta/\epsilon$,
a change of $\alpha$ by $\delta$ changes $\lambda$ by at most
$C\beta\delta$. For two vectors $b$ and $b'$ with $\|b'-b\|_\infty\le\delta<c/2$,
$(1-\delta/c)b_i\le b_i'\le(1+\delta/c)b_i$, and monotonicity gives
$\lambda_b/(1+\delta/c)\le\lambda_{b'}\le\lambda_b/(1-\delta/c)$. Since
$\lambda_b\le\beta/c$, the roots differ by $O(\beta\delta)$. The map
$x\mapsto\min(1,x)$ is Lipschitz, which proves the last assertion.
\end{proof}

\begin{lemma}[Calibration with a positive pilot fraction]\label{lem:calibration-zero}
Suppose $0\le b_i(\theta)\le C$, the functions $b_i$ are uniformly
Lipschitz in $\theta$, $\alpha\in[\underline\alpha,1]$ for some $\underline\alpha>0$,
and $\beta\le1-\epsilon$. Suppose the calibration equation of
Lemma~\ref{lem:calibration} has a root and, at every relevant root,
$N^{-1}\sum_ib_i(\theta)\ind\{\lambda b_i(\theta)<1\}\ge\nu>0$. Then
$q_i/\beta$ is bounded above and away from zero, and $q_i/\beta$ and
$\pi_i/\beta$ are uniformly Lipschitz in $(\alpha,\theta)$.
\end{lemma}

\begin{proof}
The left-hand side of the calibration equation is concave in $\lambda$,
vanishes at zero and has right slope at
least $\nu$ at the root, so $\lambda\le t/\nu\le\beta/\nu$, $\pi_i\le
C\beta/\nu$ and $\underline\alpha\beta\le q_i\le\beta+C\beta/\nu$. For two
values of $(\alpha,\theta)$ with roots $\lambda'\ge\lambda$, concavity and the slope
condition give $\nu(\lambda'-\lambda)\le|t'-t|+\lambda\|b'-b\|_\infty$,
and the case $\lambda'<\lambda$ is symmetric. The Lipschitz properties
follow as in Lemma~\ref{lem:calibration}.
\end{proof}

Lemma~\ref{lem:calibration-zero} allows $b_i=0$, for example zero
influence norms, when the limiting pilot fraction is positive. If
$\beta\to0$ and the $b_i$ are bounded with an average that is bounded
away from zero, the calibration is eventually uncapped near
$(\alpha_0,\theta_N)$,
and the slope condition holds with $\nu$ equal to a lower bound of this
average.

\section{Proofs for Sections~2.4, 3.1 and~3.2}\label{app:first-order}

All probability statements are conditional on the full data.

\subsection{The learner and the nested construction}

\begin{lemma}[Uniform consistency of M-estimators on the pilot]\label{lem:pilot}
Suppose Condition~\ref{A:loss} holds and $m_{\min}/\log n\to\infty$.
Then $\sup_{m\in\mathcal M_n}\|\widetilde\theta_m-\theta_N\|\to0$ in
probability.
\end{lemma}

\begin{proof}
For bounded fixed vectors $t_i$, the Bernstein inequality and a union
bound over at most $n+1$ sizes give
\begin{equation*}
 \sup_{m\in\mathcal M_n}\left\|\frac1m\sum_{i=1}^NA_i(m)t_i-\frac1N\sum_{i=1}^Nt_i\right\|
 =\Op\left\{\left(\frac{\log n}{m_{\min}}\right)^{1/2}\right\}=\op(1).
\end{equation*}
Applying this to $t_i=1$, $\psi_i(\theta_N)$ and $K_i(\theta_N)$,
and using the Lipschitz condition, the normalized objectives of the
pilot are,
with probability tending to one, uniformly strictly convex on a small
fixed ball around $\theta_N$ and have gradients at $\theta_N$ that vanish
uniformly in $m$. A stationary point then lies in the ball, and
convexity makes it the unique minimizer over $\Theta$. Since the ball is
arbitrary, the assertion follows.
\end{proof}

Theorem~1 is stated for a pilot of prespecified size $m$.
It is proved here for the self-sizing pilot of Section~5,
whose size $\widehat m$ is selected from the data, under
Condition~\ref{A:select}, and this form is used in the proof of
Theorem~5. A pilot of prespecified size is the case
$\widehat m=m$, in which Condition~\ref{A:select} is the assumption
$m/n\to\alpha_0$ of the theorem.

The extension of the pilot in Section~5 has
the following representation. Draw membership of the pilot with
probability $u_0=m_0/N$. For a unit outside the pilot let
$T_i=u_0+(1-u_0)E_i$, where $E_i$ is an independent uniform variable on
$(0,1)$, and add the unit when
$E_i\le(\widehat m-m_0)/(N-m_0)$, that is, when $T_i\le\widehat m/N$.
For a unit of the pilot let $T_i$ be an independent uniform
variable on $(0,u_0)$. The $T_i$ are independent uniform variables on
$(0,1)$, and the self-sizing pilot is therefore
$\{i:A_i(\widehat m)=1\}$, although $\widehat m$ depends on the pilot.
For a fixed index $\vartheta=(\alpha,\theta)$ define
\begin{equation}
 D_i(\vartheta)=\ind(T_i\le\alpha\beta)
 +\ind(T_i>\alpha\beta)\,\ind\{W_i\le\pi_i(\alpha;\theta)\}.
 \label{eq:indexed-design}
\end{equation}
For every fixed $\vartheta$, the $D_i(\vartheta)$ are independent with
$\E D_i(\vartheta)=q_i(\alpha;\theta)$. The procedure evaluates this
construction at $\widehat\vartheta=(\widehat m/n,\widetilde\theta_{\widehat m})$,
which depends on the $T_i$. By Conditions~\ref{A:learner}
and~\ref{A:select}, $\widehat\vartheta\to\vartheta_0=(\alpha_0,\theta_N)$ in
probability. On the event that $\widehat\vartheta\in\mathcal V$, which has
probability tending to one, the rule is regular. Outside it, the
fallback conventions apply and do not affect limits in probability or
in distribution.

\subsection{Stochastic equicontinuity}

\begin{lemma}[Substitution of learned rules]\label{lem:process}
Suppose Condition~\ref{A:prob} holds. For bounded fixed vectors $v_i$, let
\begin{equation*}
 Z_N(\vartheta)=\frac1{n^{1/2}}\sum_{i=1}^N\beta v_i
 \left\{\frac{D_i(\vartheta)}{q_i(\alpha;\theta)}-1\right\},
 \qquad\vartheta=(\alpha,\theta)\in\mathcal V .
\end{equation*}
For every deterministic sequence $\vartheta_N\to\vartheta_0$ and every
random $\widehat\vartheta$ with $\widehat\vartheta-\vartheta_0\to0$ in
probability, which may depend on the sampling variables in any way,
$Z_N(\widehat\vartheta)-Z_N(\vartheta_N)\to0$ in probability. Moreover,
if the coefficients $c_i(\vartheta,t)$ are
uniformly bounded and Lipschitz on $\mathcal V\times\Theta_N$, then
\begin{equation*}
 \frac1n\sum_{i=1}^ND_i(\vartheta)c_i(\vartheta,t)
 -\frac1n\sum_{i=1}^Nq_i(\alpha;\theta)c_i(\vartheta,t)\to0
\end{equation*}
in probability uniformly on $\mathcal V\times\Theta_N$.
\end{lemma}

\begin{proof}
Write $f_{i,\vartheta}=\beta v_iD_i(\vartheta)/q_i(\alpha;\theta)$. For
$\|\vartheta-\vartheta'\|\le r$, a change of either threshold
in~\eqref{eq:indexed-design} occurs only on intervals of total
probability at most $C\beta r$, and Condition~\ref{A:prob} bounds the
change of $\beta/q_i$. Thus
$\E\|f_{i,\vartheta}-f_{i,\vartheta'}\|^2\le C\beta r$,
$\|f_{i,\vartheta}\|\le C$ and $\E f_{i,\vartheta}=\beta v_i$. Cover
$\mathcal V$ by grids of mesh $r_j=r2^{-j}$, whose cardinalities are at
most $Cr_j^{-(d+1)}$. A grid-cell envelope for the oscillation of $f$
consists of enlarged threshold intervals of width $C\beta r_j$ and a
coefficient variation of size $Cr_j$ on the union of the possible
retention events. Its mean and second moment are $O(\beta r_j)$ and it
is bounded. The Bernstein inequality for each edge of successive grids
and a union bound give, at resolution $r_j$, an increment of order
$\Op[\{r_j\log(C/r_j)\}^{1/2}+n^{-1/2}\log(C/r_j)]$, simultaneously over
$j$ with failure probability at most $C\exp(-x)$ when the tail parameter
$x+j$ is used at level $j$. Summing down to mesh $n^{-2}$ gives a bound
of order $\{r\log(C/r)\}^{1/2}+n^{-1/2}\log^2n$. At the final mesh the
cell envelopes have total mean $O(n^{-1})$, and a further Bernstein
bound over the polynomially many cells controls the remainder by
$\Op(n^{-1/2}\log n)$. Letting $N\to\infty$ and then $r\to0$ proves
stochastic equicontinuity, and consistency of $\widehat\vartheta$ gives
the first assertion without any independence requirement. For the second
assertion, the centred terms $D_i(\vartheta)c_i(\vartheta,t)-q_ic_i$
have bounded envelopes, variance $O(\beta)$ and the same increment
bounds on the enlarged index set, so the centred process divided by
$n^{1/2}$ is uniformly $\Op(1)$, and a further division by $n^{1/2}$
proves the uniform law of large numbers.
\end{proof}

\subsection{Proof of Theorem~1}

\begin{proof}
By Lemma~\ref{lem:process} with $v_i=z_i$, which are bounded by
Condition~\ref{A:loss},
\begin{equation}
 \frac{n^{1/2}}N\sum_{i=1}^N
 \left\{\frac{D_i(\widehat\vartheta)}{q_i(\widehat\vartheta)}
 -\frac{D_i(\vartheta_0)}{q_i(\vartheta_0)}\right\}z_i=\op(1).
 \label{eq:oracle-replacement}
\end{equation}
The uniform law in Lemma~\ref{lem:process}, applied to the weighted
Hessian, gives its convergence to $H_N(\theta)$ uniformly on
$\Theta_N$, and the weighted estimating function at $\theta_N$ is
$\Op(n^{-1/2})$ by~\eqref{eq:oracle-replacement}. Convexity and local
positive definiteness show that, with probability tending to one,
$\widehat\theta_P$ is the unique minimizer, lies in $\Theta_N$ and
solves the weighted estimating equation, and that it is consistent. A
Taylor expansion of the estimating equation gives
\begin{equation*}
 n^{1/2}(\widehat\theta_P-\theta_N)=\frac{n^{1/2}}N\sum_{i=1}^N
 \left\{\frac{D_i(\widehat\vartheta)}{q_i(\widehat\vartheta)}-1\right\}z_i+\op(1)
 =\frac{n^{1/2}}N\sum_{i=1}^N
 \left\{\frac{D_i(\vartheta_0)}{q_i(\vartheta_0)}-1\right\}z_i+\op(1).
\end{equation*}
At the fixed index the summands are independent and centred, each
bounded by $Cn^{-1/2}$ because $q_i(\vartheta_0)\ge c\beta$, and their
covariance is $\Sigma_N(\alpha_0;\theta_N)\to\Sigma(\alpha_0)$. The
Lindeberg--Feller theorem, applied to each fixed linear combination,
gives the normal limit \citep[cf.][]{hajek1964}. The number of
retained units also stays close to the budget: the centred process
$n^{-1/2}\sum_i\{D_i(\vartheta)-q_i(\vartheta)\}$ is
uniformly $\Op(1)$ by the same grid argument, and
$\sum_iq_i(\vartheta)=n$ for every index, so that
$\sum_iD_i(\widehat\vartheta)=n+\Op(n^{1/2})$.

For the variance estimator, the uniform law gives
$\widehat H-H_N=\op(1)$. Rewrite
\begin{equation*}
 \widehat\Omega=\frac1n\sum_{i=1}^ND_i(\widehat\vartheta)
 \frac{\beta^2\{1-q_i(\widehat\vartheta)\}}{q_i(\widehat\vartheta)^2}
 \psi_i(\widehat\theta_P)\psi_i(\widehat\theta_P)^\top .
\end{equation*}
The coefficient is bounded and Lipschitz in $(\vartheta,t)$ by
Conditions~\ref{A:loss} and~\ref{A:prob}, so the uniform law replaces
the average by $nN^{-2}\sum_i\{1/q_i(\vartheta)-1\}\psi_i(t)\psi_i(t)^\top$
evaluated at $(\widehat\vartheta,\widehat\theta_P)$, with error $\op(1)$.
This function is uniformly continuous, so it may be evaluated at
$(\vartheta_0,\theta_N)$. Multiplying by $H_N^{-1}$ on both sides gives
$\Sigma_N(\alpha_0;\theta_N)\to\Sigma(\alpha_0)$.
\end{proof}

\subsection{Estimators with a common coefficient and proof of Theorem~2}

Asymptotic normality of estimators of this kind is established in the
literature cited in Section~2.4, for a pilot of
smaller order than the targeted sample. The following proposition gives
the corresponding result for the estimators of the
form~\textup{(4)} under the conditions of this paper, for
Poisson sampling and for a pilot that may be a positive fraction of the
budget. The proof is a first-order argument of the same kind.

\begin{proposition}[First-order limit for a common coefficient]\label{prop:existing}
Suppose Conditions~\ref{A:loss}--\ref{A:limit} hold, the pilot size $m$
is prespecified, and $m/n\to\alpha_0\in[0,1)$. Let $\alpha=m/n$, and let
the coefficient $\omega\in[0,1]$ depend on $m$, $n$ and $N$ but not on
the data, with $\omega^2\le C\alpha$. Suppose further that
$\pi_i/\beta\ge c$ on $\mathcal V$, that the Hessian of the weighted
loss in~\textup{(4)}, divided by $N$, converges in probability to
$H_N(\theta)$ uniformly on $\Theta_N$, and that
$\Sigma_N^\omega(\alpha;\theta_N)\to\Sigma^\omega(\alpha_0)$. Then
$n^{1/2}(\widehat\theta_\omega-\theta_N)\Rightarrow\Nor\{0,\Sigma^\omega(\alpha_0)\}$.
\end{proposition}

The condition $\omega^2\le C\alpha$ states that the contribution
$(\omega^2/\alpha)N^{-1}\sum_iz_iz_i^\top$ of the pilot to
$\Sigma_N^\omega(\alpha;\theta_N)$ is bounded. It holds for every
$\omega\in[0,1]$ when $\alpha_0>0$. The lower bound on $\pi_i$ excludes
rules under which some units are selected in Step~2 with probability
zero or nearly zero. Under such a rule the estimators of the
form~\textup{(4)} with $\omega<1$ need not have this limit, and
they need not be consistent when the probability is zero, because these
units cannot enter the targeted sample. Theorem~1 does not
require this bound when $\alpha_0>0$, because $q_i\ge u$.

\begin{proof}
Let
$\mathcal A=\sigma(T_1,\ldots,T_N)$, $\widetilde\pi_i=\pi_i(\alpha;\widetilde\theta_m)$
and $\pi_i^0=\pi_i(\alpha;\theta_N)$, and couple the learned and oracle
targeted selections through the same $W_i$:
$B_i=\ind(W_i\le\widetilde\pi_i)$ and $B_i^0=\ind(W_i\le\pi_i^0)$. Given
$\mathcal A$, the learned probabilities are fixed and the $W_i$ are
independent, and a direct calculation gives
\begin{equation*}
 \E\left\{\left(\frac{B_i}{\widetilde\pi_i}-\frac{B_i^0}{\pi_i^0}\right)^2
 \,\middle|\,\mathcal A\right\}
 =\frac{|\widetilde\pi_i-\pi_i^0|}{\widetilde\pi_i\pi_i^0}.
\end{equation*}
Let $\varepsilon_N=\max_i|\widetilde\pi_i/\pi_i^0-1|$, which tends to zero
in probability by Condition~\ref{A:learner} and the lower bound on
$\pi_i$.

With the learned rule, the linear term of $\widehat\theta_\omega$ is
$\widetilde L_\omega=\omega L_U+(1-\omega)\widetilde L_T$, where
$L_U=N^{-1}\sum_i(A_i/u-1)z_i$ does not involve the rule and
$\widetilde L_T=N^{-1}\sum_i[(1-A_i)B_i/\{(1-u)\widetilde\pi_i\}-1]z_i$.
Let $L_T^0$ and $L_\omega^0$ be these terms with $B_i^0$ and $\pi_i^0$
in place of $B_i$ and $\widetilde\pi_i$. Given $\mathcal A$, the
summands of $\widetilde L_T-L_T^0$ are independent and centred. On
$\{\varepsilon_N\le1/2\}$, the display, $\pi_i^0\ge c\beta$ and
$1-u\ge1-\bar\beta$ give
$\E\{n\|\widetilde L_T-L_T^0\|^2\mid\mathcal A\}\le C\varepsilon_N$, and
the conditional Markov inequality gives
$\widetilde L_\omega-L_\omega^0=\op(n^{-1/2})$. A Taylor expansion of the
estimating equation of $\widehat\theta_\omega$, with the convergence of
the Hessian, gives
$\widehat\theta_\omega-\theta_N=\widetilde L_\omega+\op(n^{-1/2})$. The term
$n^{1/2}L_\omega^0$ is a sum of independent centred vectors with
covariance $\Sigma_N^\omega(\alpha;\theta_N)$. Their norms are bounded by
$Cn^{1/2}N^{-1}(\omega/u+1/\beta)\le C(m^{-1/2}+n^{-1/2})$, because
$\omega^2\le C\alpha$ gives $n^{1/2}\omega/(Nu)=n^{1/2}\omega/m\le
Cm^{-1/2}$. The Lindeberg--Feller theorem therefore applies, and
$\Sigma_N^\omega(\alpha;\theta_N)\to\Sigma^\omega(\alpha_0)$ by
assumption.
\end{proof}

\begin{proof}[Proof of Theorem~2]
For each $N$ and $\alpha=m/n$,
\begin{equation*}
 \Sigma_N^\omega(\alpha;\theta_N)-\Sigma_N(\alpha;\theta_N)
 =\frac n{N^2}\sum_{i=1}^N\left\{v_i^\omega-\frac{1-q_i}{q_i}\right\}z_iz_i^\top,
\end{equation*}
which is positive semidefinite by~\eqref{eq:diff-family}. The first
matrix tends to $\Sigma^\omega(\alpha_0)$, the asymptotic covariance
matrix of $\widehat\theta_\omega$ (Proposition~\ref{prop:existing}), and
only the existence of this limit is used here.
The second tends to $\Sigma(\alpha_0)$, because
$\Sigma_N(\alpha;\theta_N)-\Sigma_N(\alpha_0;\theta_N)\to0$ by the
Lipschitz property in Condition~\ref{A:prob} and
$\Sigma_N(\alpha_0;\theta_N)\to\Sigma(\alpha_0)$ by
Condition~\ref{A:limit}. Limits preserve positive semidefiniteness,
which gives $\Sigma(\alpha_0)\preceq\Sigma^\omega(\alpha_0)$.

Suppose now that $\alpha_0=0$. The targeted-only estimator,
proportional weighting and stagewise weighting have $\omega=0$,
$\omega=\alpha$ and $\omega=u$, so that $\omega\le\alpha$. Then
$\omega^2/u\le\alpha/\beta$, since $u=\alpha\beta$, and
$|(1-\omega)^2/(1-u)-1|\le C\alpha$. At $\alpha=0$ there is no pilot
and $q_i(0;\theta)=\pi_i(0;\theta)$, so that $\pi_i(0;\theta_N)\ge c\beta$
by Condition~\ref{A:prob}. Since $\pi_i/\beta$ is $C$-Lipschitz in
$\alpha$, also $\pi_i(\alpha;\theta_N)\ge c\beta/2$ for all large $N$, and
therefore
$|1/\pi_i(\alpha;\theta_N)-1/\pi_i(0;\theta_N)|\le C\alpha/\beta$ and
$1/\pi_i(\alpha;\theta_N)\le C/\beta$. Hence
$v_i^\omega-\{1-q_i(0;\theta_N)\}/q_i(0;\theta_N)=O(\alpha/\beta)$
uniformly in $i$, where $v_i^\omega$ is evaluated at
$(\alpha;\theta_N)$, so that
$\Sigma_N^\omega(\alpha;\theta_N)-\Sigma_N(0;\theta_N)=O(\alpha)$ and
$\Sigma^\omega(0)=\Sigma(0)$.
\end{proof}

\subsection{The Hessian aggregate}

In the Hessian aggregate~\textup{(5)}, $\widehat H_U$ is the
Hessian matrix of $\sum_iA_i\ell_i$ at $\widetilde\theta_m$ divided by
$\sum_iA_i$. With the weights
$w_i=(1-A_i)B_i/\{(1-u)\widetilde\pi_i\}$ of the targeted sample,
$\widehat H_T$ is the Hessian matrix of $\sum_iw_i\ell_i$ at
$\widehat\theta_T$ divided by $\sum_iw_i$.

\begin{proposition}[Hessian aggregate]\label{prop:aggregate}
Suppose the conditions of Proposition~\ref{prop:existing} hold for
$\omega=0$ and for $\omega=m/n$. Then
$n^{1/2}(\widehat\theta_H-\widehat\theta_{m/n})\to0$ in probability,
where $\widehat\theta_{m/n}$ is the estimator~\textup{(4)} with
$\omega=m/n$. In particular
$n^{1/2}(\widehat\theta_H-\theta_N)\Rightarrow\Nor\{0,\Sigma^\omega(\alpha_0)\}$
with $\omega=m/n$.
\end{proposition}

\begin{proof}
Let $\alpha=m/n$. The proof of Proposition~\ref{prop:existing} with
$\omega=0$ and with $\omega=\alpha$ gives
\begin{equation*}
 \widehat\theta_T-\theta_N=\widetilde L_T+\op(n^{-1/2}),\qquad
 \widehat\theta_\alpha-\theta_N=\alpha L_U+(1-\alpha)\widetilde L_T+\op(n^{-1/2}),
\end{equation*}
with $L_U$ and $\widetilde L_T$ as defined there, and
$n^{1/2}\widetilde L_T$ is bounded in probability.

For the pilot, Lemma~\ref{lem:pilot} gives the consistency of
$\widetilde\theta_m$, and the argument of its proof gives
$(\sum_iA_i)^{-1}\sum_iA_iK_i(\theta_N)\to H_N$ in probability. By the
Lipschitz property in Condition~\ref{A:loss}, the same limit holds at
every point between $\theta_N$ and $\widetilde\theta_m$, and in particular
$\widehat H_U\to H_N$. A Taylor expansion of the estimating equation
$\sum_iA_i\psi_i(\widetilde\theta_m)=0$, together with
$\sum_i\psi_i(\theta_N)=0$, therefore gives
$\widetilde\theta_m-\theta_N=\{I_d+\op(1)\}L_U$. The covariance matrix
of $L_U$ is $(1/u-1)N^{-2}\sum_iz_iz_i^\top$, which is $O(m^{-1})$, so
that $\widetilde\theta_m-\theta_N=L_U+\op(m^{-1/2})$.

For the targeted sample, the weights $w_i$ are independent given the
pilot, with conditional expectation $(1-A_i)/(1-u)$. On the event that
$\widetilde\pi_i\ge c\beta$ for every unit, which has probability tending
to one by Condition~\ref{A:learner} and the lower bound on $\pi_i$ in
Proposition~\ref{prop:existing}, their
conditional variances are $O(\beta^{-1})$ uniformly in $i$. Since
$N^{-1}\sum_i(1-A_i)/(1-u)$ has expectation one and variance
$u/\{N(1-u)\}$, it follows that $N^{-1}\sum_iw_i\to1$ in probability. The
convergence of the Hessian in Proposition~\ref{prop:existing} with
$\omega=0$ and the
consistency of $\widehat\theta_T$ then give $\widehat H_T\to H_N$ in
probability.

Let $\bar H=\alpha\widehat H_U+(1-\alpha)\widehat H_T$, which converges to
$H_N$ in probability and is therefore invertible with probability
tending to one, and let $\widehat C=\bar H^{-1}\alpha\widehat H_U$.
Dividing both factors in~\textup{(5)} by $n$ shows that
$\widehat\theta_H=\widehat C\widetilde\theta_m+(I_d-\widehat C)\widehat\theta_T$,
a combination of the two fits as in Section~\ref{app:fixed} but with a
random matrix, and
\begin{equation*}
 \widehat C-\alpha I_d=\alpha(1-\alpha)\bar H^{-1}(\widehat H_U-\widehat H_T),
\end{equation*}
whose norm is $\alpha\,\op(1)$. Therefore
\begin{equation*}
 \widehat\theta_H-\theta_N=\alpha(\widetilde\theta_m-\theta_N)
 +(1-\alpha)(\widehat\theta_T-\theta_N)
 +(\widehat C-\alpha I_d)\{(\widetilde\theta_m-\theta_N)-(\widehat\theta_T-\theta_N)\}.
\end{equation*}
Since $\alpha m^{-1/2}=m^{1/2}/n\le n^{-1/2}$, the first two terms on the
right-hand side are $\alpha L_U+(1-\alpha)\widetilde L_T+\op(n^{-1/2})$,
and the last term is $\alpha\,\op(1)\,\Op(m^{-1/2}+n^{-1/2})=\op(n^{-1/2})$.
Comparison with the expansion of $\widehat\theta_\alpha$ proves the first
assertion, and the second follows from Proposition~\ref{prop:existing}
with $\omega=\alpha$.
\end{proof}
\section{Proofs for Sections~4 and~5}\label{app:second-order}

Throughout this section Conditions~\ref{A:loss}, \ref{A:budget}
and~\ref{B:smooth}--\ref{B:conv} hold, $m_{\min}\le m\le(1-\epsilon)n$,
$\alpha=m/n$ and $u=m/N$. Bounds are uniform in such $m$. Results for
the estimator~\eqref{eq:weighted} with general weights also assume
Condition~\ref{G:weights}, which the pooled estimator satisfies.

\subsection{Detailed statements}\label{app:statements}

This subsection states the results of Section~4 in
detail.

\paragraph{Design variances and learning cost.} Let the weights $g_i$
and $h_i$ satisfy Condition~\ref{G:weights}. We write $R^g(m)$ for the
risk of the estimator~\eqref{eq:weighted} with a pilot of prespecified
size $m$, and
\begin{equation*}
 J_N^g(\alpha;\theta)=\frac n{N^2}\sum_{i=1}^N
 \{ug_i^2+(1-u)\pi_ih_i^2-1\}\,a_i^2
\end{equation*}
for its normalized design variance, where $g_i$, $h_i$ and $\pi_i$ are
evaluated at $(\alpha;\theta)$, and $J_N^g(\alpha)=J_N^g(\alpha;\theta_N)$.
For the pooled estimator we write $R(m)$,
$J_N(\alpha;\theta)$, which is the trace
in~\textup{(8)}, and $J_N(\alpha)=J_N(\alpha;\theta_N)$,
as in Theorem~3. For $\alpha=0$ we set
$J_N^g(0;\theta)=J_N(0;\theta)$.

For an estimator with a common coefficient $\omega$, the weights are
$g_i=\omega/u$ and $h_i=(1-\omega)/\{(1-u)\pi_i\}$, and we write
$R_\omega(m)$ for its risk with a pilot of prespecified size $m$ and
\begin{equation}
 J_N^\omega(\alpha;\theta)=\tr\Sigma_N^\omega(\alpha;\theta)
 =\frac n{N^2}\sum_{i=1}^Nv_i^\omega(\alpha;\theta)\,a_i^2
 \label{eq:JM}
\end{equation}
for its normalized design variance, where $v_i^\omega(\alpha;\theta)$ is
the variance factor of Section~\ref{app:fixed} evaluated at
$\pi_i(\alpha;\theta)$. These are $R^g(m)$ and $J_N^g(\alpha;\theta)$ for
these weights, and $J_N^\omega(\alpha)=J_N^\omega(\alpha;\theta_N)$. The
coefficient is taken to be $\omega=\kappa\alpha$ with $0\le\kappa\le C$
and $\kappa\alpha\le1$,
so that Condition~\ref{G:weights} holds. The targeted-only estimator,
stagewise weighting and proportional weighting are the cases
$\kappa=0$, $\kappa=\beta$ and $\kappa=1$.

The risk also depends on the error of the learner, and
$m^{1/2}(\widetilde\theta_m-\theta_N)$ is asymptotically normal with
covariance $(1-m/N)V_N$. Let
\begin{equation}
 \Lambda_N^g(\alpha)=\nabla_\theta J_N^g(\alpha;\theta_N)^\top\tau_N
 +\tfrac12\tr\{\nabla_\theta^2J_N^g(\alpha;\theta_N)V_N\},
 \label{eq:learning-cost}
\end{equation}
where $\tau_N$ is the second-order bias coefficient of the learner,
$\E(\widetilde\theta_m)=\theta_N+(1-m/N)\tau_N/m+O(m^{-2})$, given
explicitly in~\eqref{eq:tau}. The learning cost at pilot fraction
$\alpha$ is $\Lambda_N^g(\alpha)/m$. We write $\Lambda_N(\alpha)$ for the
pooled estimator, defined in
the same way with $J_N$ in place of $J_N^g$, and
$\Lambda_N=\Lambda_N(0)$. The constant $\Lambda_N$ is
the one in~\textup{(11)}.

\begin{proposition}[Second-order risk]\label{prop:risk}
The following hold uniformly in $m$ with
$m_{\min}\le m\le(1-\epsilon)n$ and $\alpha=m/n$.
\begin{enumerate}
\item\label{prop:risk-a}
$nR^g(m)=\E\{J_N^g(\alpha;\widetilde\theta_m)\}+O(n^{-1})$.
\item\label{prop:risk-b}
$\E\{J_N^g(\alpha;\widetilde\theta_m)\}=J_N^g(\alpha)+\Lambda_N^g(\alpha)/m
 +O(m^{-2}+n^{-1})$.
\item\label{prop:risk-c}
$|\Lambda_N^g(\alpha)-\Lambda_N|\le C\alpha$.
\end{enumerate}
\end{proposition}

Part~(\ref{prop:risk-a}) quantifies the effect of reusing the pilot. If
the rule were learned from an independent pilot of the same size, the
normalized risk would also equal
$\E\{J_N^g(\alpha;\widetilde\theta_m)\}+O(n^{-1})$.
Reusing the pilot in the final fit therefore changes the
normalized risk only at order $n^{-1}$, which is smaller than the
learning cost of order $m^{-1}$ in part~(\ref{prop:risk-b}). The proof
conditions on the pilot, given which the targeted selections
are independent. The remaining dependence is between the indicator $A_i$
of a unit and the learned rule, which a single unit changes only by
$O(m^{-1})$. Summed over the pilot, these dependencies
contribute terms of order $n^{-2}$ to the mean squared error.

Part~(\ref{prop:risk-b}) is a second-order bias--variance expansion of
the learned design variance: the curvature of $J_N^g$ in $\theta$
converts the sampling variance of the learner into excess design
variance, and its gradient converts the bias of the learner. By
part~(\ref{prop:risk-c}) and $\alpha/m=1/n$, the learning
cost can be evaluated at $\alpha=0$, where it does not depend on the
weights. This gives Theorem~3, and for the other weights
the same expansion with $J_N^g$ in place of $J_N$.

\paragraph{Costs of uniform sampling.} The cost of uniform sampling has
an explicit form when no probability in~\textup{(3)} is capped. As
in Section~\ref{app:conditions}, let
$\bar b=N^{-1}\sum_ib_i(\theta_N)$, let $r_i=b_i(\theta_N)/\bar b$ be
the normalized values, and let $s_i(\alpha)=\alpha+(1-\alpha)r_i$, so
that $q_i(\alpha;\theta_N)=\beta s_i(\alpha)$.

\begin{proposition}[Costs of uniform sampling]\label{prop:cost}
Suppose $\beta\max_ir_i<1$. Then the following hold for $0\le\alpha<1$.
\begin{enumerate}
\item\label{prop:cost-a}
$J_N(\alpha)=J_N(0)+\alpha J_N'(0)+\alpha^2\cC_N(\alpha)$, where
\begin{equation*}
 J_N'(0)=\frac1N\sum_{i=1}^N\frac{a_i^2(r_i-1)}{r_i^2}
 =\frac{\bar b}N\sum_{i=1}^N\frac{a_i^2}{b_i^2}\,(b_i-\bar b),
 \qquad
 \cC_N(\alpha)=\frac1N\sum_{i=1}^N\frac{a_i^2(1-r_i)^2}{r_i^2s_i(\alpha)},
\end{equation*}
and $b_i=b_i(\theta_N)$. The second expression for $J_N'(0)$ is $\bar b$
times the covariance over the full data between $a_i^2/b_i^2$ and $b_i$.
\item\label{prop:cost-b}
For a common coefficient $\omega$ and $\alpha>0$,
\begin{equation*}
 J_N^\omega(\alpha)-J_N(0)=\frac{\omega^2}\alpha\,\frac1N\sum_{i=1}^Na_i^2
 +\left\{\frac{(1-\omega)^2}{1-\alpha}-1\right\}\frac1N\sum_{i=1}^N\frac{a_i^2}{r_i}.
\end{equation*}
\end{enumerate}
Consequently, for $\omega=\kappa\alpha$ with a fixed $\kappa\ge0$, the
right derivative of $J_N^\omega(\alpha)$ at $\alpha=0$ is
$J_N'(0)+\delta_\kappa$, where
\begin{equation}
 \delta_\kappa=\frac1N\sum_{i=1}^Na_i^2\left(\frac1{r_i}-\kappa\right)^2 .
 \label{eq:delta}
\end{equation}
It is zero only if $r_i=1/\kappa$ for every unit with $a_i\ne0$, so that
these units have the same probability. In particular
$\delta_0=N^{-1}\sum_ia_i^2/r_i^2$ for the targeted-only estimator,
$\delta_\beta=N^{-1}\sum_ia_i^2(1/r_i-\beta)^2$ for stagewise weighting
and $\delta_1=N^{-1}\sum_ia_i^2(1/r_i-1)^2$ for proportional weighting.
The first two are strictly positive, and $\delta_1=0$ only if the rule
gives the same probability to all units with $a_i\ne0$. The best
coefficient $u/q_i$ of Section~\ref{app:fixed} is
$\alpha/s_i(\alpha)$, which corresponds to $\kappa=1/r_i$ at $\alpha=0$,
and no common $\kappa$ equals $1/r_i$ for all units unless the $r_i$
are equal.
\end{proposition}

The next proposition collects the consequences for the estimators with
a common coefficient that are used in Section~4.

\begin{proposition}[Estimators with a common coefficient]\label{prop:existing-cost}
Let $\omega=\kappa\alpha$, where $0\le\kappa\le C$, $\kappa$ may
depend on $N$, and the pilot fractions are restricted to
$\kappa\alpha\le1$.
\begin{enumerate}
\item\label{prop:ec-a} The quantities $\cC_N(\alpha)$ and
$\delta_\kappa$ are bounded, and uniformly in
$0\le\alpha\le1-\epsilon$,
$J_N^\omega(\alpha)-J_N(0)=\{J_N'(0)+\delta_\kappa\}\alpha+O(\alpha^2)$.
\item\label{prop:ec-b} Uniformly in $m$ with
$m_{\min}\le m\le(1-\epsilon)n$,
$n\{R_\omega(m)-R(m)\}=\delta_\kappa\alpha+O(\alpha^2+m^{-2}+n^{-1})$.
\item\label{prop:ec-c} Suppose the conditions of
Theorem~4 hold, $m_{\min}=o(n^{1/2})$ and
$\delta_\kappa\to\delta^\infty>0$. Then
\begin{equation*}
 \inf_mnR_\omega(m)-J_N(0)=2(\delta^\infty\Lambda)^{1/2}n^{-1/2}\{1+o(1)\},
\end{equation*}
where the infimum is over $m_{\min}\le m\le(1-\epsilon)n$, and it is
attained at $m=(\Lambda/\delta^\infty)^{1/2}n^{1/2}\{1+o(1)\}$.
\end{enumerate}
\end{proposition}

\paragraph{Efficient rules.} The rule
$\pi_i(\alpha;\theta_N)$ is efficient if $J_N'(0)=0$. The cost of
uniform sampling under pooling is then $\alpha^2\cC_N(\alpha)$, of
second order in $\alpha$, whereas for a common coefficient
$\omega=\kappa\alpha$ it is $\delta_\kappa\alpha+O(\alpha^2)$.

In the full-response setting the A-optimal rule is
$b_i(\theta)=a_i(\theta)$ with
$a_i(\theta)=\|H_N(\theta)^{-1}\psi_i(\theta)\|$, so that
$b_i(\theta_N)=a_i$. With
$r_i=a_i/\bar a$ and $\bar a=N^{-1}\sum_ia_i$,
Proposition~\ref{prop:cost} gives
\begin{equation}
 J_N'(0)=0,\qquad
 J_N(\alpha)-J_N(0)=\bar a^2\alpha^2\,\frac1N\sum_{i=1}^N\frac{(1-r_i)^2}{s_i(\alpha)},
 \qquad
 \delta_\kappa=\frac1N\sum_{i=1}^N(\bar a-\kappa a_i)^2 .
 \label{eq:full-cost}
\end{equation}
In particular $\delta_0=\bar a^2$ for the targeted-only estimator, and
for proportional weighting $\delta_1=N^{-1}\sum_i(a_i-\bar a)^2$ is the
variance of the influence norms over the full data.
Moreover,
$\nabla_\theta J_N(0;\theta_N)=0$, so that the gradient term
of~\eqref{eq:learning-cost} vanishes at $\alpha=0$ and
\begin{equation}
 \Lambda_N=\bar a^2\,\frac1N\sum_{i=1}^Nr_i^{-1}(\nabla r_i)^\top V_N\,\nabla r_i,
 \label{eq:full-lambda}
\end{equation}
where $\nabla r_i$ is the gradient of $Na_i(\theta)/\sum_ja_j(\theta)$ at
$\theta_N$. For small $\alpha$ both costs weight units by $r_i^{-1}$,
so that units with
small influence relative to the average determine how large the pilot
should be.

Under Condition~\ref{C:calib} the rule is
efficient in the sense that $n^{1/3}J_N'(0)\to0$, and it satisfies the
analogues of~\eqref{eq:full-cost} and~\eqref{eq:full-lambda},
\begin{equation}
 \cC_N(\alpha)=c_N\bar b^2\,\frac1N\sum_{i=1}^N\frac{(1-r_i)^2}{s_i(\alpha)}+o(1),
 \qquad
 \Lambda_N=c_N\bar b^2\,\frac1N\sum_{i=1}^Nr_i^{-1}(\nabla r_i)^\top V_N\,\nabla r_i+o(1),
 \label{eq:calibrated}
\end{equation}
uniformly in $\alpha$, where $\nabla r_i$ is now the gradient of the
normalized values $r_i(\theta)=Nb_i(\theta)/\sum_jb_j(\theta)$ at
$\theta_N$.

\subsection{Preliminaries}

Let the weights satisfy Condition~\ref{G:weights}, and write
$c_i(\alpha;\theta)=g_i(\alpha;\theta)-\pi_i(\alpha;\theta)h_i(\alpha;\theta)$ and
$v_i(\alpha;\theta)=\pi_i(\alpha;\theta)\{1-\pi_i(\alpha;\theta)\}h_i(\alpha;\theta)^2$.
For the pooled estimator, $c_i=(1-\pi_i)/q_i$ and
$v_i=\pi_i(1-\pi_i)/q_i^2$. By~\eqref{eq:explicit} and
Condition~\ref{G:weights}, $\beta c_i$ and $\beta v_i$ are bounded,
and on $\Theta_N$ so are $\beta$ times their
partial derivatives in $\theta$ up to order four, uniformly in
$0<\alpha\le1-\epsilon$. Since $ug_i+(1-u)\pi_ih_i=1$,
\begin{equation}
 \begin{gathered}
 ug_i^2+(1-u)\pi_ih_i^2-1=u(1-u)c_i^2+(1-u)v_i ,\\
 J_N^g(\alpha;\theta)=\frac n{N^2}\sum_{i=1}^Na_i^2
 \{u(1-u)c_i^2+(1-u)v_i\},
 \end{gathered}
 \label{eq:variance-split}
\end{equation}
with $c_i$ and $v_i$ evaluated at $(\alpha;\theta)$. The first
identity holds because the left-hand side is the variance of
$A_ig_i+(1-A_i)B_ih_i$ for independent indicators with probabilities
$u$ and $\pi_i$, whose conditional expectation given $A_i$ is
$1+(A_i-u)c_i$ and whose conditional variance is $(1-A_i)v_i$. For the
pooled estimator the left-hand side is $(1-q_i)/q_i$. By the
Cauchy--Schwarz inequality,
$1=\{ug_i+(1-u)\pi_ih_i\}^2\le q_i\{ug_i^2+(1-u)\pi_ih_i^2\}$, so that
the left-hand side is at least $(1-q_i)/q_i$ for any weights, with
equality only if $g_i=h_i=1/q_i$. Hence
$J_N^g(\alpha;\theta)\ge J_N(\alpha;\theta)$. In
Lemma~\ref{lem:conditional} and in the proof of
Theorem~5, which concern the pooled estimator,
$c_i$ and $v_i$ are those of the pooled estimator.

\paragraph{Good events.} Let $\mathcal G_m$ be the event on which the
normalized learner objective $m^{-1}\sum_jA_j(m)\ell_j$ and each of its
leave-one-out versions have Hessians with eigenvalues at least $c/2$ on
$\Theta_N$, $\widetilde\theta_m$ and each leave-one-out learner
lie within distance $r_0/2$ of $\theta_N$, and the final estimators
are unique zeros of their estimating equations within
distance $r_0/2$ of $\theta_N$ with weighted Hessians whose
eigenvalues are at least $c/2$ on $\Theta_N$. The Bernstein inequality
applied to bounded averages over the pilot, of expected size
$m$, and to weighted
averages with weights bounded by $C/\beta$ and expected sample size $n$,
together with convexity, gives
$\pr(\mathcal G_m^c)\le C\exp(-cm)\le Cn^{-4}$ for all large $N$, since
$m_{\min}/\log n\to\infty$. All estimators lie in compact sets and
$J_N^g$ is bounded, so $\mathcal G_m^c$ contributes $O(n^{-4})$ to every
mean squared error and expectation below. We therefore argue on
$\mathcal G_m$ and do not repeat this. The same argument, applied to
the gradient of the normalized learner objective at $\theta_N$, shows
that for every $\delta>0$ there is $c_\delta>0$ such that, for all large
$N$,
\begin{equation}
 \pr(\|\widetilde\theta_m-\theta_N\|>\delta)\le C\exp(-c_\delta m)\le Cn^{-4}.
 \label{eq:learner-tail}
\end{equation}

\paragraph{Averages over the pilot.} Let $A_i^0=\ind(T_i\le u_0)$ with
$u_0=m_0/N$ be the indicator of the pilot $\mathcal U_0$ of
Algorithm~1, and let $f_i$, $i=1,\ldots,N$, be functions on a compact
subset $\mathcal K$ of a Euclidean space, with values in a Euclidean
space, that are bounded by $C$ and $C$-Lipschitz and do not depend on
the sampling variables. The dimensions and the diameter of $\mathcal K$
are at most $C$. Then for every $\delta>0$ there is $c_\delta>0$ such
that, for all large $N$,
\begin{equation}
 \pr\left\{\sup_{\vartheta\in\mathcal K}\left\|\frac1{|\mathcal U_0|}
 \sum_{i\in\mathcal U_0}f_i(\vartheta)-\frac1N\sum_{i=1}^Nf_i(\vartheta)
 \right\|>\delta\right\}\le C\exp(-c_\delta m_0)\le Cn^{-4}.
 \label{eq:pilot-average}
\end{equation}
Indeed, since $|\mathcal U_0|=\sum_iA_i^0$ and $u_0N=m_0$, the
difference of the two averages equals
\begin{equation*}
 \frac{m_0}{|\mathcal U_0|}\,\frac1{m_0}\sum_{i=1}^N(A_i^0-u_0)f_i(\vartheta)
 +\left(\frac{m_0}{|\mathcal U_0|}-1\right)\frac1N\sum_{i=1}^Nf_i(\vartheta),
\end{equation*}
and $|\mathcal U_0|/m_0=1+m_0^{-1}\sum_i(A_i^0-u_0)$. The Bernstein
inequality bounds the two centred sums at the points of a finite net of
$\mathcal K$, whose size does not depend on $N$, and the Lipschitz
condition extends the bound to $\mathcal K$. The last inequality
in~\eqref{eq:pilot-average} holds because $m_0/\log n\to\infty$.

\paragraph{Moment bounds.} For fixed vectors $t_i$ bounded by $C$,
the Rosenthal inequality gives, for every $k\ge1$,
\begin{equation}
 \E\left\|\frac1m\sum_{i=1}^N(A_i-u)t_i\right\|^k\le C_km^{-k/2},
 \qquad
 \E\left\|\frac1N\sum_{i=1}^N\left(\frac{D_i^0}{q_i^0}-1\right)t_i\right\|^k
 \le C_kn^{-k/2},
 \label{eq:rosenthal}
\end{equation}
for any fixed design with $q_i^0\ge c\beta$. Since
$N^{-1}\sum_i(A_i-u)t_i=u\cdot m^{-1}\sum_i(A_i-u)t_i$ and
$u\beta^{-1}m^{-1/2}=m^{1/2}/n$, the sum $N^{-1}\sum_i(A_i-u)t_i$ has
$k$th moments bounded by $C_k(m^{1/2}/n)^k$ if the $t_i$ are bounded
by $C/\beta$ instead of $C$. Also
$N^{-1}\sum_i|A_i-u|\le2u+|N^{-1}\sum_i(A_i-u)|$ has $k$th moment at
most $C_ku^k$.

\subsection{The learner}

\begin{lemma}[Learner expansion]\label{lem:learner}
Let $\Delta=\widetilde\theta_m-\theta_N$. Then the following hold.
\begin{enumerate}
\item $\E\|\Delta\|^k\le C_km^{-k/2}$ for $k\le8$.
\item $\E\Delta=(1-u)\tau_N/m+O(m^{-2})$,
$\E(\Delta\Delta^\top)=(1-u)V_N/m+O(m^{-2})$ and
$\E(\Delta\otimes\Delta\otimes\Delta)=O(m^{-2})$, where
\begin{equation}
 \tau_N=H_N^{-1}\,\frac1N\sum_{i=1}^N\bigl\{\nabla\psi_i(\theta_N)\,z_i
 +\tfrac12\nabla^2\psi_i(\theta_N)[V_N]\bigr\},
 \label{eq:tau}
\end{equation}
$\nabla\psi_i$ is the Jacobian matrix of $\psi_i$ and
$\nabla^2\psi_i[V]$ is the vector with $k$th component
$\sum_{l,l'}V_{ll'}\,\partial^2\psi_{ik}/\partial\theta_l\partial\theta_{l'}$.
\item For each $i$, let $\widetilde\theta_m^{(i)}$ minimize
$\sum_{j\ne i}A_j(m)\ell_j$. Then $\widetilde\theta_m^{(i)}$ is independent
of $A_i$ and, on $\mathcal G_m$,
$\|\widetilde\theta_m-\widetilde\theta_m^{(i)}\|\le CA_i/m$.
\end{enumerate}
\end{lemma}

\begin{proof}
(c) Let $F(\theta)=m^{-1}\sum_jA_j\ell_j(\theta)$ and
$F^{(i)}=F-m^{-1}A_i\ell_i$. The learner $\widetilde\theta_m^{(i)}$ is a
function of $(T_j)_{j\ne i}$, hence independent of $A_i$. On
$\mathcal G_m$, $F^{(i)}$ is strongly convex on $\Theta_N$ with
modulus $c/2$, and $\nabla F^{(i)}(\widetilde\theta_m)=-m^{-1}A_i\nabla\ell_i(\widetilde\theta_m)$,
so that $\|\widetilde\theta_m-\widetilde\theta_m^{(i)}\|\le(2/c)
\|\nabla F^{(i)}(\widetilde\theta_m)\|\le CA_i/m$.

(a), (b) Put $\bar z=m^{-1}\sum_j(A_j-u)z_j$,
$F_1=m^{-1}\sum_j(A_j-u)\nabla\psi_j(\theta_N)$ and
$\Psi_N=N^{-1}\sum_j\nabla^2\psi_j(\theta_N)$. The learner solves
$\sum_jA_j\psi_j(\widetilde\theta_m)=0$. Since $\sum_j\psi_j(\theta_N)=0$
and $uN=m$, a Taylor expansion about $\theta_N$ gives
\begin{equation}
 \Delta=\bar z+H_N^{-1}F_1\bar z+\tfrac12H_N^{-1}\Psi_N[\bar z,\bar z]
 +\Delta_3+R_\Delta,
 \label{eq:learner-expansion}
\end{equation}
where $\Delta_3$ is a sum of cubic forms in the centred sums $\bar z$,
$F_1$ and $F_2=m^{-1}\sum_j(A_j-u)\nabla^2\psi_j(\theta_N)$, and
$\E\|R_\Delta\|^k\le C_km^{-2k}$. This uses four derivatives of $\ell_i$,
the Lipschitz condition on the fourth derivatives in
Condition~\ref{B:smooth} and~\eqref{eq:rosenthal}. The Lipschitz
condition is needed for the bound on $R_\Delta$: the expansion evaluates
the third derivatives of $\psi_j$ at a point between $\theta_N$ and
$\widetilde\theta_m$, and replacing this point by $\theta_N$ changes the
expansion by at most $C\|\Delta\|^4$. Part~(a) follows. Moreover $\E\bar z=0$,
$\E(\bar z\bar z^\top)=m^{-2}\sum_ju(1-u)z_jz_j^\top=(1-u)V_N/m$,
$\E(F_1\bar z)=(1-u)(mN)^{-1}\sum_j\nabla\psi_j(\theta_N)\,z_j$, and third moments of
centred sums are $O(m^{-2})$, so that $\E\Delta_3=O(m^{-2})$. Taking
expectations in~\eqref{eq:learner-expansion} gives the first assertion
of~(b). The second and third follow similarly, since all terms beyond
$\bar z\bar z^\top$ and $\bar z^{\otimes3}$ have expectations of
order $m^{-2}$. These are the classical second-order moment expansions of
M-estimators \citep{coxsnell1968,rilstone1996}, here for Poisson sampling
from the full data.
\end{proof}

\begin{lemma}[Covariance between an indicator and the learned rule]\label{lem:own}
If $f:\Theta\to\mathbb R$ is bounded by $C_f$ and is $L_f$-Lipschitz on
$\Theta_N$, then
$|\E\{(A_i-u)f(\widetilde\theta_m)\}|\le CL_f/N+CC_fn^{-4}$.
\end{lemma}

\begin{proof}
Since $\widetilde\theta_m^{(i)}$ is independent of $A_i$,
$\E\{(A_i-u)f(\widetilde\theta_m^{(i)})\}=0$. When $A_i=0$,
$\widetilde\theta_m=\widetilde\theta_m^{(i)}$. Hence, by
Lemma~\ref{lem:learner}(c),
$\E\{(A_i-u)f(\widetilde\theta_m)\}
=(1-u)\E[A_i\{f(\widetilde\theta_m)-f(\widetilde\theta_m^{(i)})\}]$,
which is bounded by $uCL_f/m=CL_f/N$ on $\mathcal G_m$, and by
$CC_f\pr(\mathcal G_m^c)$ elsewhere.
\end{proof}

Lemma~\ref{lem:own} is the source of the $O(n^{-1})$ bound in
Proposition~\ref{prop:risk}(\ref{prop:risk-a}): a unit can change the learned
rule only by $O(m^{-1})$, and only when it is in the pilot.

\subsection{The linear term}

\begin{lemma}[Second moment of the linear term]\label{lem:linear}
Let $\widetilde L=N^{-1}\sum_i(\widetilde w_i-1)z_i$ with
$\widetilde w_i=A_i\widetilde g_i+(1-A_i)B_i\widetilde h_i$, where
$\widetilde g_i=g_i(\alpha;\widetilde\theta_m)$ and
$\widetilde h_i=h_i(\alpha;\widetilde\theta_m)$. Then
$n\E\|\widetilde L\|^2=\E\{J_N^g(\alpha;\widetilde\theta_m)\}+O(n^{-1})$.
For the pooled estimator, $\widetilde w_i=D_i/\widetilde q_i$.
\end{lemma}

\begin{proof}
Let $\mathcal A=\sigma(T_1,\ldots,T_N)$. Given $\mathcal A$, the learner
is fixed and the $B_i$ with $A_i=0$ are independent Bernoulli variables
with probabilities $\widetilde\pi_i$. Write $\widetilde c_i=c_i(\alpha;\widetilde\theta_m)$
and $\widetilde v_i=v_i(\alpha;\widetilde\theta_m)$. Since
$u\widetilde g_i+(1-u)\widetilde\pi_i\widetilde h_i=1$, the difference
$\widetilde w_i-1$ equals $(1-u)\widetilde c_i$ if $A_i=1$ and
$(B_i-\widetilde\pi_i)\widetilde h_i-u\widetilde c_i$ if $A_i=0$, so that
\begin{equation}
 \widetilde w_i-1=(A_i-u)\widetilde c_i+\varepsilon_i,
 \qquad
 \varepsilon_i=(1-A_i)(B_i-\widetilde\pi_i)\widetilde h_i,
 \label{eq:weight-split}
\end{equation}
where, given $\mathcal A$, the $\varepsilon_i$ are independent with mean
zero and variance $(1-A_i)\widetilde v_i$. Hence $\widetilde L=\mu+\bar\varepsilon$
with $\mu=N^{-1}\sum_i(A_i-u)\widetilde c_iz_i$ and
$\bar\varepsilon=N^{-1}\sum_i\varepsilon_iz_i$, $\E(\mu^\top\bar\varepsilon)=0$, and
\begin{equation*}
 \E\|\bar\varepsilon\|^2=\frac1{N^2}\sum_{i=1}^Na_i^2
 \bigl[(1-u)\E\widetilde v_i-\E\{(A_i-u)\widetilde v_i\}\bigr].
\end{equation*}
By Lemma~\ref{lem:own} with $f=v_i(\alpha;\cdot)$ and $L_f\le C/\beta$,
the second term contributes at most $nN^{-2}\cdot NC/(\beta N)=C/N$ to
$n\E\|\bar\varepsilon\|^2$.

For $\mu$, expand
$\widetilde c_i=c_i+\nabla c_i^\top\Delta+\frac12\Delta^\top\nabla^2c_i\Delta+\varrho_i$,
with $c_i=c_i(\alpha;\theta_N)$ and $|\varrho_i|\le C\beta^{-1}\|\Delta\|^3$,
and write $\mu=\mu_0+\mu_1+\mu_2+\mu_3$ accordingly:
$\mu_0=N^{-1}\sum_i(A_i-u)c_iz_i$, $\mu_1=M_1\Delta$ with
$M_1=N^{-1}\sum_i(A_i-u)z_i\nabla c_i^\top$,
$\mu_2=N^{-1}\sum_i(A_i-u)z_i\frac12\Delta^\top\nabla^2c_i\Delta$ and
$\mu_3=N^{-1}\sum_i(A_i-u)\varrho_iz_i$. By the moment bounds and
Lemma~\ref{lem:learner}(a), $\E\|\mu_0\|^2$ and $\E\|M_1\|^4$ are of
orders $m/n^2$ and $(m/n^2)^2$, and
\begin{align*}
 \E\|\mu_1\|^2&\le(\E\|M_1\|^4\,\E\|\Delta\|^4)^{1/2}\le Cn^{-2},\\
 \E\|\mu_2\|^2&\le C\beta^{-2}\E\Bigl\{\|\Delta\|^4\Bigl(\frac1N\sum_i|A_i-u|\Bigr)^2\Bigr\}
 \le C\beta^{-2}u^2m^{-2}=Cn^{-2},\\
 \E\|\mu_3\|^2&\le C\beta^{-2}u^2m^{-3}=C(n^2m)^{-1}.
\end{align*}
Consequently $|\E(\mu_0^\top\mu_3)|\le C(m^{1/2}/n)(n^{-1}m^{-1/2})=Cn^{-2}$,
and all cross products among $\mu_1$, $\mu_2$ and $\mu_3$ are
$O(n^{-2})$.

Two cross terms require the structure of the expectations. In
$\E(\mu_0^\top M_1\Delta)$, replacing $\Delta$ by $\bar z$
using~\eqref{eq:learner-expansion} costs at most
$(\E\|\mu_0\|^2)^{1/2}(\E\|M_1\|^4)^{1/4}(\E\|\Delta-\bar z\|^4)^{1/4}
\le C(m/n^2)m^{-1}=Cn^{-2}$. The leading term is a third moment of
independent centred variables, which vanishes unless all three indices
coincide:
\begin{equation*}
 \E(\mu_0^\top M_1\bar z)=\frac1{N^2m}\sum_{i=1}^N
 u(1-u)(1-2u)\,c_ia_i^2\,\nabla c_i^\top z_i ,
\end{equation*}
which is bounded by $C(N^2m)^{-1}Nu\beta^{-2}=Cn^{-2}$. In
$\E(\mu_0^\top\mu_2)$, replacing $\Delta$ by $\bar z$ again costs
$O(n^{-2})$, and the leading term involves fourth moments
$\E\{(A_i-u)(A_j-u)(A_k-u)(A_l-u)\}$ with $i,j$ from $\mu_0$ and
$\mu_2$ and $k,l$ from $\bar z$. These vanish unless the indices pair
up. The pairing $i=j$, $k=l$ contributes at most
$C(N^2m^2)^{-1}N^2u^2\beta^{-2}=Cn^{-2}$, the two pairings $\{i,k\},\{j,l\}$
and $\{i,l\},\{j,k\}$ contribute at most the same amount, and the case
$i=j=k=l$ contributes $O\{(N^2m\beta^2)^{-1}\}$. Hence
\begin{equation*}
 n\E\|\mu\|^2=n\E\|\mu_0\|^2+O(n^{-1})
 =\frac n{N^2}\sum_{i=1}^Nu(1-u)c_i^2a_i^2+O(n^{-1}).
\end{equation*}
Finally, Lemma~\ref{lem:learner} gives $\E\widetilde c_i^2-c_i^2=O(\beta^{-2}m^{-1})$,
so that $nN^{-2}\sum_ia_i^2u(1-u)|\E\widetilde c_i^2-c_i^2|\le
Cnu\beta^{-2}/(Nm)=Cn^{-1}$. Combining these bounds
with~\eqref{eq:variance-split},
\begin{equation*}
 n\E\|\widetilde L\|^2=\frac n{N^2}\sum_{i=1}^Na_i^2
 \{u(1-u)\E\widetilde c_i^2+(1-u)\E\widetilde v_i\}+O(n^{-1})
 =\E\{J_N^g(\alpha;\widetilde\theta_m)\}+O(n^{-1}).\qedhere
\end{equation*}
\end{proof}

\subsection{Proof of Proposition~\ref{prop:risk} and Theorem~3}

\begin{proof}
(a) On $\mathcal G_m$, the estimator~\eqref{eq:weighted}, which we
write as $\widehat\theta$, solves
$N^{-1}\sum_i\widetilde w_i\psi_i(\theta)=0$ with the weights
$\widetilde w_i$ of Lemma~\ref{lem:linear}. Since $\sum_i\psi_i(\theta_N)=0$, a
Taylor expansion about $\theta_N$ gives
\begin{equation}
 \widehat\theta-\theta_N=\widetilde L+\widetilde Q+\widetilde R,
 \qquad
 \widetilde Q=-H_N^{-1}\bigl\{\widehat E\widetilde L
 +\tfrac12\mathcal T_N[\widetilde L,\widetilde L]\bigr\},
 \label{eq:final-expansion}
\end{equation}
where $\widehat E=N^{-1}\sum_i(\widetilde w_i-1)K_i(\theta_N)$ and
$\mathcal T_N=N^{-1}\sum_i\nabla K_i(\theta_N)$ is the average
third-derivative tensor. The remainder satisfies
$\|\widetilde R\|\le C(\|\widetilde L\|+\|\widehat E\|
+\|\widehat T-\mathcal T_N\|)^3$ with
$\widehat T=N^{-1}\sum_i\widetilde w_i\nabla K_i(\theta_N)$. Each of
$\widetilde L$, $\widehat E$ and $\widehat T-\mathcal T_N$ is a weighted sum
$S_t=N^{-1}\sum_i(\widetilde w_i-1)t_i$ with bounded $t_i$. By
\eqref{eq:weight-split}, $S_t=\mu_t+\bar\varepsilon_t$, where $\mu_t$ is
$\mathcal A$-measurable with $k$th moments $O\{(m^{1/2}/n)^k\}$ and
$\bar\varepsilon_t$ is conditionally centred with conditional $k$th moments
$O(n^{-k/2})$. Hence $\E\|S_t\|^k\le C_kn^{-k/2}$. It follows that
$\E\|\widetilde Q\|^2=O(n^{-2})$, $\E\|\widetilde R\|^2=O(n^{-3})$ and
$|\E(\widetilde L^\top\widetilde R)|=O(n^{-2})$.

It remains to show $\E(\widetilde L^\top\widetilde Q)=O(n^{-2})$. Each term
is the expectation of a trilinear form in three sums $S_t,S_{t'},S_{t''}$.
Expanding each as $\mu+\bar\varepsilon$, a product with exactly one
conditionally centred factor has expectation zero. With three such
factors, $\E(\bar\varepsilon_t\bar\varepsilon_{t'}\bar\varepsilon_{t''}\mid\mathcal A)
=N^{-3}\sum_i\E(\varepsilon_i^3\mid\mathcal A)t_it_i't_i''$, which is bounded by
$CN^{-3}N\beta^{-2}=Cn^{-2}$. With two, the expectation is
$\E\{\mu_t\,\varsigma_{t't''}(\mathcal A)\}$, where
$\varsigma_{t't''}(\mathcal A)=N^{-2}\sum_i(1-A_i)\widetilde v_it_i't_i''$. By
Lemma~\ref{lem:own}, $\E\mu_t=O(n^{-1})$ while
$\E\varsigma_{t't''}(\mathcal A)=O(n^{-1})$. Moreover, the standard deviations
of $\mu_t$ and $\varsigma_{t't''}(\mathcal A)$ are $O(m^{1/2}/n)$ and
$O(n^{-1}m^{-1/2})$, the latter by Lemma~\ref{lem:learner}(a), so their
covariance is $O(n^{-2})$. With no conditionally centred factor,
replacing $\widetilde c_i$ by $c_i$ in the three factors gives a third
moment of independent centred variables, bounded by
$CN^{-3}Nu\beta^{-3}\le Cn^{-2}$, and the corrections involving $\Delta$ are
smaller, as in the proof of Lemma~\ref{lem:linear}. Hence
$nR^g(m)=n\E\|\widetilde L\|^2+O(n^{-1})$, and part~(a) follows from
Lemma~\ref{lem:linear}.

(b) By~\eqref{eq:variance-split},
$J_N^g(\alpha;\theta)=N^{-1}\sum_ia_i^2\beta\{u(1-u)c_i^2+(1-u)v_i\}$,
and $\beta u(1-u)c_i^2=\alpha(1-u)(\beta c_i)^2$. By the bounds on
$\beta c_i$ and $\beta v_i$, $J_N^g(\alpha;\theta)$ is therefore
four times continuously differentiable in $\theta$ on $\Theta_N$
with derivatives bounded uniformly in $\alpha$. For the pooled
estimator,
$J_N(\alpha;\theta)=N^{-1}\sum_ia_i^2\{1/s_i(\alpha;\theta)-\beta\}$
with $s_i(\alpha;\theta)=\alpha+(1-\alpha)r_i(\theta)$. A third-order Taylor
expansion with fourth-order remainder and Lemma~\ref{lem:learner} give
\begin{align*}
 \E\{J_N^g(\alpha;\widetilde\theta_m)\}
 &=J_N^g(\alpha)+\nabla_\theta J_N^g(\alpha;\theta_N)^\top\E\Delta
 +\tfrac12\tr\{\nabla_\theta^2J_N^g(\alpha;\theta_N)\E(\Delta\Delta^\top)\}\\
 &\quad+O(m^{-2})
 =J_N^g(\alpha)+\frac{(1-u)\Lambda_N^g(\alpha)}m+O(m^{-2}).
\end{align*}
Since $u\Lambda_N^g(\alpha)/m=\beta\Lambda_N^g(\alpha)/n=O(n^{-1})$, part~(b)
follows.

(c) By Condition~\ref{G:weights} and~\eqref{eq:explicit},
$h_i=(1-ug_i)/\{(1-u)\pi_i\}$, $(1-u)\pi_i=\beta(1-\alpha)r_i(\theta)$ and
$ug_i=\alpha\beta g_i$, so that
\begin{equation*}
 \beta\{ug_i^2+(1-u)\pi_ih_i^2-1\}
 =\alpha(\beta g_i)^2+\frac{(1-\alpha\beta g_i)^2}{(1-\alpha)r_i(\theta)}-\beta .
\end{equation*}
Since $J_N(0;\theta)=N^{-1}\sum_ia_i^2\{1/r_i(\theta)-\beta\}$ and
$(1-\alpha\beta g_i)^2-(1-\alpha)=\alpha\{1-2\beta g_i+\alpha(\beta g_i)^2\}$,
\begin{equation*}
 J_N^g(\alpha;\theta)-J_N(0;\theta)=\frac\alpha N\sum_{i=1}^Na_i^2
 \left\{(\beta g_i)^2+\frac{1-2\beta g_i+\alpha(\beta g_i)^2}{(1-\alpha)r_i(\theta)}\right\}.
\end{equation*}
On $\Theta_N$, $\beta g_i$ and $1/r_i(\theta)$ and their derivatives in
$\theta$ up to order two are bounded, uniformly in
$0<\alpha\le1-\epsilon$. Hence the first two derivatives of
$J_N^g(\alpha;\theta)-J_N(0;\theta)$ in $\theta$ at $\theta_N$ are
$O(\alpha)$, and part~(c) follows because $\tau_N$ and $V_N$ are
bounded.

\emph{Theorem~3.} By parts~(a)--(c),
$nR^g(m)=J_N^g(\alpha)+\Lambda_N/m+O(m^{-2}+n^{-1})$, because
$|\Lambda_N^g(\alpha)-\Lambda_N|/m\le C\alpha/m=C/n$. This
is~\textup{(10)} for the pooled estimator, and the same
expansion with $J_N^g$ in place of $J_N$ for the other weights.
\end{proof}

\subsection{Costs of uniform sampling}

\begin{proof}[Proof of Proposition~\ref{prop:cost}]
Under $\beta\max_ir_i<1$ the representation~\eqref{eq:explicit} holds at
$\theta=\theta_N$ for every $\alpha\in[0,1)$.

(a) We have $J_N(\alpha)=N^{-1}\sum_ia_i^2\{1/s_i(\alpha)-\beta\}$. Since
$s_i(\alpha)-r_i=\alpha(1-r_i)$,
\begin{equation*}
 \frac1{s_i(\alpha)}-\frac1{r_i}=-\frac{\alpha(1-r_i)}{r_is_i(\alpha)}
 =-\frac{\alpha(1-r_i)}{r_i^2}+\frac{\alpha^2(1-r_i)^2}{r_i^2s_i(\alpha)},
\end{equation*}
where the second equality uses $s_i(\alpha)-r_i=\alpha(1-r_i)$ once more.
Multiplying by $a_i^2$ and averaging over $i$ gives the decomposition,
with $J_N'(0)=N^{-1}\sum_ia_i^2(r_i-1)/r_i^2$. Since $r_i=b_i/\bar b$, we
have $(r_i-1)/r_i^2=\bar b(b_i-\bar b)/b_i^2$, which gives the second
expression for $J_N'(0)$. Since $\sum_i(b_i-\bar b)=0$, that expression
is $\bar b$ times the covariance over the full data between
$a_i^2/b_i^2$ and $b_i$.

(b) By~\eqref{eq:explicit}, $u=\alpha\beta$ and
$(1-u)\pi_i=\beta(1-\alpha)r_i$, so that
\begin{equation*}
 J_N^\omega(\alpha)=\frac n{N^2}\sum_{i=1}^Na_i^2
 \left\{\frac{\omega^2}u+\frac{(1-\omega)^2}{(1-u)\pi_i}-1\right\}
 =\frac1N\sum_{i=1}^Na_i^2\left\{\frac{\omega^2}\alpha
 +\frac{(1-\omega)^2}{(1-\alpha)r_i}-\beta\right\},
\end{equation*}
while $J_N(0)=N^{-1}\sum_ia_i^2(r_i^{-1}-\beta)$. Subtracting gives the
assertion.

For $\omega=\kappa\alpha$, part~(b) reads
$J_N^\omega(\alpha)-J_N(0)=\kappa^2\alpha N^{-1}\sum_ia_i^2
+(1-\alpha)^{-1}\{\alpha(1-2\kappa)+\kappa^2\alpha^2\}N^{-1}\sum_ia_i^2/r_i$,
because $(1-\kappa\alpha)^2-(1-\alpha)=\alpha(1-2\kappa)+\kappa^2\alpha^2$.
Its right derivative at $\alpha=0$ is
$N^{-1}\sum_ia_i^2\{\kappa^2+(1-2\kappa)/r_i\}$. Subtracting
$J_N'(0)=N^{-1}\sum_ia_i^2(1/r_i-1/r_i^2)$ gives
$N^{-1}\sum_ia_i^2(\kappa^2-2\kappa/r_i+1/r_i^2)=\delta_\kappa$. A sum of
nonnegative terms vanishes only if every term vanishes, which gives the
condition for $\delta_\kappa=0$. Positivity is clear for $\delta_0$, and
it holds for $\delta_\beta$ because
$r_i^{-1}-\beta\ge(\max_ir_i)^{-1}-\beta>0$. The expression for the best
coefficient follows from~\eqref{eq:explicit}, since
$u/q_i=\alpha\beta/\{\beta s_i(\alpha)\}$.

For the A-optimal rule, $r_i=a_i/\bar a$ gives $a_i^2/r_i^2=\bar a^2$,
hence $J_N'(0)=\bar a^2N^{-1}\sum_i(r_i-1)=0$,
$\cC_N(\alpha)=\bar a^2N^{-1}\sum_i(1-r_i)^2/s_i(\alpha)$
and $a_i^2(1/r_i-\kappa)^2=(\bar a-\kappa a_i)^2$, which gives the
expression for $\delta_\kappa$. Moreover,
$J_N(0;\theta)=N^{-1}\sum_ia_i^2\{1/r_i(\theta)-\beta\}$, where
$r_i(\theta)=Na_i(\theta)/\sum_ja_j(\theta)$ satisfies
$\sum_ir_i(\theta)=N$ for every $\theta$, so that $\sum_i\nabla r_i=0$
and $\sum_i\nabla^2r_i=0$. Therefore
$\nabla_\theta J_N(0;\theta_N)=-N^{-1}\sum_ia_i^2\nabla r_i/r_i^2
=-\bar a^2N^{-1}\sum_i\nabla r_i=0$ and
\begin{align*}
 \nabla_\theta^2J_N(0;\theta_N)&=\frac1N\sum_{i=1}^Na_i^2\left(
 \frac{2\nabla r_i\nabla r_i^\top}{r_i^3}-\frac{\nabla^2r_i}{r_i^2}\right)\\
 &=\frac{2\bar a^2}N\sum_{i=1}^N\frac{\nabla r_i\nabla r_i^\top}{r_i}
 -\frac{\bar a^2}N\sum_{i=1}^N\nabla^2r_i
 =\frac{2\bar a^2}N\sum_{i=1}^N\frac{\nabla r_i\nabla r_i^\top}{r_i},
\end{align*}
which gives~\eqref{eq:full-lambda}.
\end{proof}

\begin{lemma}[Self-consistency of the criterion]\label{lem:self-consistent}
Suppose that, for the units of $\mathcal U_0$ and for $\theta$ in a
neighbourhood of $\widetilde\theta_0$, the functions $\widehat b_i$ are
positive and differentiable and no probability
$\min\{1,\lambda\widehat b_i(\theta)\}$ in
$\widehat q_i(\alpha;\theta)$ is capped, and that the working influence
norms satisfy~\textup{(13)}. Let $\widehat r_i$ be
$\widetilde a_i$ divided by the average of the $\widetilde a_j$ over
$\mathcal U_0$, and let
$\widehat s_i(\alpha)=\alpha+(1-\alpha)\widehat r_i$. Then the
criterion~\textup{(14)} satisfies, for $0\le\alpha\le1$,
\begin{gather*}
 \widehat J(\alpha;\widetilde\theta_0)-\widehat J(0;\widetilde\theta_0)
 =\alpha^2\left(\frac1{|\mathcal U_0|}\sum_{i\in\mathcal U_0}\widetilde a_i\right)^2
 \frac1{|\mathcal U_0|}\sum_{i\in\mathcal U_0}\frac{(1-\widehat r_i)^2}{\widehat s_i(\alpha)},\\
 \nabla_\theta\widehat J(0;\theta)\big|_{\theta=\widetilde\theta_0}=0 .
\end{gather*}
\end{lemma}

\begin{proof}
Let $\widehat r_i(\theta)$ be $\widehat b_i(\theta)$ divided by the
average of the $\widehat b_j(\theta)$ over $\mathcal U_0$. When no
probability is capped,
$\widehat q_i(\alpha;\theta)=\beta\{\alpha+(1-\alpha)\widehat r_i(\theta)\}$
for the units of $\mathcal U_0$, as in~\eqref{eq:explicit}, because the
$\widehat q_i(\alpha;\theta)$ have average $\beta$ over $\mathcal U_0$
and $u=\alpha\beta$. The criterion~\textup{(14)} is therefore
$J_N(\alpha;\theta)$ with the full data replaced by $\mathcal U_0$,
$r_i(\theta)$ by $\widehat r_i(\theta)$ and $a_i$ by $\widetilde a_i$,
and by~\textup{(13)}
$\widehat r_i(\widetilde\theta_0)=\widehat r_i$. The argument given for
the A-optimal rule in the proof of Proposition~\ref{prop:cost}, with
these replacements, gives both assertions.
\end{proof}

\subsection{Proofs of Theorem~4 and Proposition~\ref{prop:existing-cost}}

\begin{proof}[Proof of Theorem~4]
Since $\min_ir_i\ge c$ and $\max_ir_i\le C$,
$\cC_N$ is Lipschitz on $[0,1]$ and
$\cC_N(\alpha)\ge(\min_ir_i)\cC_N(0)/\max_is_i(\alpha)\ge c$. By
Theorem~3 and
Proposition~\ref{prop:cost}(\ref{prop:cost-a}),
$nR(m)-J_N(0)=e_N(m)+\alpha J_N'(0)+O(m^{-2}+n^{-1})$ with
$e_N(m)=\alpha^2\cC_N(\alpha)+\Lambda_N/m$. Since $m_{\min}=o(n^{2/3})$,
the sizes $m=xn^{2/3}$ with $x$ in a compact subset of $(0,\infty)$ lie
in $[m_{\min},(1-\epsilon)n]$ for all large $N$. For these sizes,
$n^{2/3}e_N(m)\to\cC x^2+\Lambda/x$ uniformly, $\alpha J_N'(0)=xn^{-1/3}J_N'(0)=o(n^{-2/3})$, and
$m^{-2}+n^{-1}=o(n^{-2/3})$. The limit has the unique minimizer
$x^*=(\Lambda/2\cC)^{1/3}$ and minimum $\frac32(2\cC)^{1/3}\Lambda^{2/3}$. For
$m\le\delta n^{2/3}$, $e_N(m)\ge\Lambda_N/m\ge\Lambda n^{-2/3}/(2\delta)$,
while $\alpha|J_N'(0)|\le\delta n^{-1/3}|J_N'(0)|=o(n^{-2/3})$ and
$m^{-2}\le m^{-1}/m_{\min}=o(m^{-1})$ uniformly in these $m$. For
$m\ge Kn^{2/3}$, $e_N(m)+\alpha J_N'(0)\ge\alpha^2c-\alpha|J_N'(0)|\ge
cK^2n^{-2/3}/2$, and $m^{-2}+n^{-1}=o(n^{-2/3})$. Choosing $\delta$
small and $K$ large proves the assertion.
\end{proof}

\begin{proof}[Proof of Proposition~\ref{prop:existing-cost}]
(a) The quantities $\cC_N(\alpha)$ and $\delta_\kappa$ are bounded because
$a_i$ and $\kappa$ are bounded and $c/C\le r_i\le C/c$. By the proof of
Proposition~\ref{prop:cost},
\begin{equation*}
 J_N^\omega(\alpha)-J_N(0)-\{J_N'(0)+\delta_\kappa\}\alpha
 =\frac{\alpha^2(1-\kappa)^2}{1-\alpha}\,\frac1N\sum_{i=1}^N\frac{a_i^2}{r_i},
\end{equation*}
because $\alpha(1-2\kappa)+\kappa^2\alpha^2-(1-\alpha)\alpha(1-2\kappa)
=\alpha^2(1-\kappa)^2$. The right-hand side is $O(\alpha^2)$ uniformly
in $0\le\alpha\le1-\epsilon$.

(b) An estimator with the common coefficient $\omega=\kappa\alpha$
satisfies Condition~\ref{G:weights}. By the proof of
Theorem~3, the expansion~\textup{(10)}
therefore holds for it, with $R_\omega$ and $J_N^\omega$ in place of
$R$ and $J_N$, and by Theorem~3 it holds for the pooled
estimator. Subtracting the second from the first gives
$n\{R_\omega(m)-R(m)\}=J_N^\omega(\alpha)-J_N(\alpha)+O(m^{-2}+n^{-1})$,
and the assertion follows from part~(a) and
Proposition~\ref{prop:cost}(\ref{prop:cost-a}).

(c) By the expansion~\textup{(10)} for this estimator and
part~(a),
$nR_\omega(m)-J_N(0)=\{J_N'(0)+\delta_\kappa\}\alpha+\Lambda_N/m
+O(\alpha^2+m^{-2}+n^{-1})$ with
$J_N'(0)+\delta_\kappa\to\delta^\infty$. Since $m_{\min}=o(n^{1/2})$,
the sizes $m=xn^{1/2}$ with $x$ in a compact subset of $(0,\infty)$ lie
in $[m_{\min},(1-\epsilon)n]$ for all large $N$. For these sizes the
normalized excess $n^{1/2}\{nR_\omega(m)-J_N(0)\}$ converges uniformly
to $\delta^\infty x+\Lambda/x$, with minimizer
$(\Lambda/\delta^\infty)^{1/2}$ and minimum $2(\delta^\infty\Lambda)^{1/2}$.
For $m\le n^{1/2}/K$ with $K$ large, the learning cost dominates. For
$Kn^{1/2}\le m\le\epsilon_0n$ with $\epsilon_0$ small, the linear term dominates.
For $m\ge\epsilon_0n$, $nR_\omega(m)-J_N(0)\ge J_N(\alpha)-J_N(0)-o(1)
\ge c\epsilon_0^2/2$, since $J_N^\omega\ge J_N$,
$J_N(\alpha)-J_N(0)=\alpha J_N'(0)+\alpha^2\cC_N(\alpha)$ and
$\cC_N(\alpha)\ge c$ by the proof of Theorem~4.
\end{proof}

\subsection{Correctly specified working model}

\begin{lemma}[Working model]\label{lem:working}
Suppose Condition~\ref{W:model} holds and consider the rule of
Example~1(b). Then, with $c_N=\varphi$,
\begin{equation*}
 \sup_{0\le\alpha\le1}\max_{t\in\mathcal H_\alpha}\left|\frac1N\sum_{i=1}^Ne_it_i\right|=\Op(N^{-1/2}),
 \qquad
 \|V_N-\varphi H_N^{-1}\|=\Op(N^{-1/2}),
\end{equation*}
where the probability refers to the distribution of the full data. In
particular, Condition~\ref{C:calib} holds in probability, and so does
Condition~\ref{B:initial} for
$\widehat V=\widehat\varphi\widetilde H_0(\widetilde\theta_0)^{-1}$ when
$\widehat\varphi=\varphi$ is known or $\widehat\varphi$ is the Pearson
estimator.
\end{lemma}

\begin{proof}
By Condition~\ref{W:model}, the full-data estimating function at
$\theta^0$ is an average of independent terms with mean zero, and
convexity of the loss gives $\theta_N-\theta^0=\Op(N^{-1/2})$. For
$\theta\in\Theta_N$ let
\begin{equation*}
 e_i(\theta)=\bigl[\{y_i-\mu_i(\theta)\}^2-\varphi\cB''(x_i^\top\theta)\bigr]
 \|H_N(\theta)^{-1}x_i\|^2,
\end{equation*}
so that $e_i=e_i(\theta_N)$, and let $t_{\alpha,i}(\theta)$ denote the
$i$th term of a sequence in $\mathcal H_\alpha$ with $r_i$ and its
derivatives evaluated at $\theta$. Since
$H_N(\theta)=N^{-1}\sum_j\cB''(x_j^\top\theta)x_jx_j^\top$ and the
$b_i(\theta)$ depend on the covariates only, $t_{\alpha,i}(\theta^0)$ is a
function of $x_1,\ldots,x_N$. Given the covariates, the $e_i(\theta^0)$
are independent with mean zero and bounded variances, so that
$\bar e(\alpha)=N^{-1}\sum_ie_i(\theta^0)t_{\alpha,i}(\theta^0)$ has
conditional mean zero and conditional variance at most $C/N$. The terms
$t_{\alpha,i}$ are
differentiable in $\alpha$ with bounded derivatives, so the same holds
for $\bar e'(\alpha)$, and
$\sup_\alpha|\bar e(\alpha)|\le|\bar e(0)|+\int_0^1|\bar e'(\alpha)|\,d\alpha=\Op(N^{-1/2})$.
Finally, $e_i(\theta)$ and $t_{\alpha,i}(\theta)$ are Lipschitz in
$\theta$ on $\Theta_N$, uniformly in $i$ and $\alpha$, so that
replacing $\theta^0$ by $\theta_N$ changes
$N^{-1}\sum_ie_it_{\alpha,i}$ by
$\Op(N^{-1/2})$ uniformly in $\alpha$. The same argument applied to
$N^{-1}\sum_i[\{y_i-\mu_i(\theta_N)\}^2-\varphi\cB''(x_i^\top\theta_N)]x_ix_i^\top$
gives the assertion on
$V_N=H_N^{-1}\{N^{-1}\sum_i\psi_i(\theta_N)\psi_i(\theta_N)^\top\}H_N^{-1}$.
Since
$n^{1/3}N^{-1/2}\le N^{-1/6}$, Condition~\ref{C:calib} holds in
probability. The matrix $\varphi H_N(\theta)^{-1}$ is Lipschitz in
$\theta$, the matrix $\widetilde H_0(\theta)$ is an average over the
pilot of bounded Lipschitz functions of $\theta$, and the Pearson
estimator is an average over the pilot of bounded terms that are
Lipschitz in $\widetilde\theta_0$. The part of
Condition~\ref{B:initial} on $\widehat V$ therefore follows
from~\eqref{eq:learner-tail} and~\eqref{eq:pilot-average}, and the
part on $\widehat b_i$ is verified in Section~\ref{app:conditions}.
\end{proof}

\subsection{Risk given the pilot}

\begin{lemma}[Risk given the pilot]\label{lem:conditional}
Let $A_i^0=\ind(T_i\le u_0)$ with $u_0=m_0/N$, and let $\mathcal F_0$ be
the $\sigma$-field generated by $A_1^0,\ldots,A_N^0$. For
$m_0\le m\le(1-\epsilon)n$ let
$Q(m)=n\|\widehat\theta_P(m)-\theta_N\|^2$, where $\widehat\theta_P(m)$
is the pooled estimator with the pilot extended to
$\{i:T_i\le m/N\}$, and let
\begin{equation}
 \lambda_m=\frac{1-v_m}N\sum_{i=1}^N(A_i^0-u_0)c_i(\alpha;\theta_N)z_i,
 \qquad
 \xi_m=n\|\lambda_m\|^2-n\E\|\lambda_m\|^2,
 \label{eq:lambda}
\end{equation}
where $v_m=(u-u_0)/(1-u_0)$.
Then $\E\{Q(m)\mid\mathcal F_0\}=\E Q(m)+\xi_m+\varrho_m$, with the
following bounds.
\begin{enumerate}
\item\label{lem:conditional-a}
$\E\sup_{\alpha\in I}|\xi_{\alpha n}-\xi_{\alpha'n}|\le C|I|m_0/n$ for
every interval $I\subseteq[m_0/n,1-\epsilon]$ of length $|I|$ and every
$\alpha'\in I$, with $\xi$ extended to noninteger arguments
by~\eqref{eq:lambda}, and $\E\xi_m^2\le C(m_0/n)^2$.
\item\label{lem:conditional-b} For every $k\ge1$,
$\E|\varrho_m|^k\le C_k\bigl[m_0^{1/2}\{n^{-1}
+\|\nabla_\theta J_N(\alpha;\theta_N)\|m^{-1}\}+m_0m^{-2}\bigr]^k$.
\end{enumerate}
\end{lemma}

\begin{proof}
Given $\mathcal F_0$, the units of the pilot belong to
$\{i:T_i\le m/N\}$ for every $m\ge m_0$, and the remaining units enter it
independently with probability $v=v_m$. Hence
\begin{equation}
 A_i-u=(1-v)(A_i^0-u_0)+\chi_i,\qquad\chi_i=(1-A_i^0)(A_i-v),
 \label{eq:pilot-split}
\end{equation}
where, given $\mathcal F_0$, the $\chi_i$ are independent with mean zero
and variances $(1-A_i^0)v(1-v)$. Every sum $N^{-1}\sum_i(A_i-u)t_i$
over the pilot extended to size $m$, with fixed vectors $t_i$,
is thereby split into an $\mathcal F_0$-measurable component
$(1-v)N^{-1}\sum_i(A_i^0-u_0)t_i$ and a fresh component
$N^{-1}\sum_i\chi_it_i$ that is conditionally centred. For
$\|t_i\|\le C/\beta$ their $k$th moments are $O\{(m_0^{1/2}/n)^k\}$ and
$O\{(m^{1/2}/n)^k\}$, by~\eqref{eq:rosenthal}. For the learner,
\eqref{eq:learner-expansion} and~\eqref{eq:pilot-split} give
\begin{equation}
 \Delta=(1-v)\frac{m_0}m\,\bar z_0+\bar z_\chi+r_\Delta,
 \qquad
 \bar z_0=\frac1{m_0}\sum_{i=1}^N(A_i^0-u_0)z_i,\quad
 \bar z_\chi=\frac1m\sum_{i=1}^N\chi_iz_i,
 \label{eq:learner-split}
\end{equation}
with $\E\|r_\Delta\|^k\le C_km^{-k}$ and
$\E\|\bar z_0\|^k\le C_km_0^{-k/2}$.

\emph{Fixed rule.} If $\theta_N$ were used instead of
$\widetilde\theta_m$, the linear term would be
$L=N^{-1}\sum_i(D_i/q_i-1)z_i$ with $q_i=q_i(\alpha;\theta_N)$. Given
$\mathcal F_0$, a unit outside the pilot is retained with
probability $q_i^c=(q_i-u_0)/(1-u_0)$, independently across units, so
that $\E(L\mid\mathcal F_0)=\lambda_m$ and
\begin{equation*}
 n\E(\|L\|^2\mid\mathcal F_0)=n\|\lambda_m\|^2
 +\frac n{N^2}\sum_{i=1}^N(1-A_i^0)\frac{q_i^c(1-q_i^c)}{q_i^2}\,a_i^2 .
\end{equation*}
Subtracting the expectation leaves $\xi_m$ and a centred sum over the
pilot with coefficients bounded by $Cn/(N^2\beta)$, whose $k$th
moment is $O\{(m_0^{1/2}/N)^k\}$.

\emph{Learned rule.} With $\widetilde\theta_m$, the decomposition in the
proof of Lemma~\ref{lem:linear} is applied conditionally on
$\mathcal F_0$, with each sum over the pilot extended to size $m$ split
as in~\eqref{eq:pilot-split}
and $\Delta$ as in~\eqref{eq:learner-split}. It gives
\begin{equation*}
 n\E(\|\widetilde L\|^2\mid\mathcal F_0)
 =\E\{J_N(\alpha;\widetilde\theta_m)\mid\mathcal F_0\}+\xi_m+\varrho_m',
\end{equation*}
where $\varrho_m'$ collects three kinds of terms. The first is the
centred sum of the previous paragraph. The second consists of products
of $\lambda_m$, or of
$(1-v)N^{-1}\sum_i(A_i^0-u_0)z_i\nabla c_i^\top$, with conditional means
of fresh components, which are $O(n^{-1})$ by the argument of
Lemma~\ref{lem:own}. The third consists of products of two or three
$\mathcal F_0$-measurable components, one of which is the learner
component $(m_0/m)\bar z_0$. After multiplication by $n$, the terms of
the second kind have $k$th moments $O\{(m_0^{1/2}/n)^k\}$ and those of
the third kind $O[\{m_0^{3/2}/(nm)\}^k]$, and
$m_0^{3/2}/(nm)\le m_0^{1/2}/n$.

\emph{Learning cost.} By a Taylor expansion of $J_N(\alpha;\cdot)$
and~\eqref{eq:learner-split},
\begin{align*}
 \E\{J_N(\alpha;\widetilde\theta_m)\mid\mathcal F_0\}
 -\E J_N(\alpha;\widetilde\theta_m)
 &=(1-v)\frac{m_0}m\,\nabla_\theta J_N(\alpha;\theta_N)^\top\bar z_0\\
 &\quad+\frac{(1-v)^2m_0^2}{2m^2}
 \bigl\{\bar z_0^\top\nabla_\theta^2J_N\,\bar z_0
 -\E(\bar z_0^\top\nabla_\theta^2J_N\,\bar z_0)\bigr\}\\
 &\quad+\varrho_m'',
\end{align*}
where $\nabla_\theta^2J_N=\nabla_\theta^2J_N(\alpha;\theta_N)$, and
$\varrho_m''$ contains the fluctuation of the conditional covariance of
$\bar z_\chi$, the second-order terms of the learner and the terms of
third order. Its $k$th moment is $O\{(m_0m^{-2})^k\}$. The two displayed
terms have $k$th moments of orders $\{\|\nabla_\theta J_N(\alpha;\theta_N)\|m_0^{1/2}/m\}^k$ and
$(m_0/m^2)^k$.

\emph{Nonlinear terms.} By~\eqref{eq:final-expansion}, the remaining part
of $Q(m)$ is $n$ times a sum of cubic and higher-order forms in the sums
$S_t$ of the proof of Proposition~\ref{prop:risk}. Splitting each sum into
its $\mathcal F_0$-measurable and fresh components, the terms of the
conditional expectation that depend on $\mathcal F_0$ contain at least
one $\mathcal F_0$-measurable component, of order $m_0^{1/2}/n$. The
largest of them is such a component multiplied by the conditional second
moment of two fresh components, of order
$n\cdot m_0^{1/2}n^{-1}\cdot n^{-1}=m_0^{1/2}/n$. Collecting the terms
proves~(\ref{lem:conditional-b}).

For~(\ref{lem:conditional-a}), note that
$(1-v_m)c_i(\alpha;\theta_N)=\{1-q_i(\alpha;\theta_N)\}/
[(1-u_0)q_i(\alpha;\theta_N)]$ is differentiable in $\alpha=m/n$ with
derivative bounded by $C/\beta$, by~\eqref{eq:explicit}. Hence
$\lambda_{\alpha n}$ is differentiable in $\alpha$ and its derivative
$\lambda'_\alpha$ satisfies $\E\|\lambda'_\alpha\|^4\le C(m_0^{1/2}/n)^4$
uniformly in $\alpha$. Since
$\sup_{\alpha\in I}\|\lambda_{\alpha n}-\lambda_{\alpha'n}\|
\le\int_I\|\lambda'_a\|\,da$, the Minkowski inequality gives
$\{\E\sup_{\alpha\in I}\|\lambda_{\alpha n}-\lambda_{\alpha'n}\|^4\}^{1/4}
\le C|I|m_0^{1/2}/n$, and the first assertion follows from
$|\|x\|^2-\|y\|^2|\le\|x-y\|(\|x\|+\|y\|)$ and the Cauchy--Schwarz
inequality. The same bounds apply to the centring constants. The second
assertion follows from $\E\|\lambda_m\|^4\le C(m_0^{1/2}/n)^4$.
\end{proof}

\subsection{Proof of Theorem~5}

\begin{lemma}[Selection by relative approximation]\label{lem:argmin}
Let $f>0$ and $\widehat f$ be functions on a finite set $\mathcal M$, let
$m^*$ minimize $f$ and let $\widehat m$ minimize $\widehat f$. If
$\xi=\max_{m\in\mathcal M}|\widehat f(m)-f(m)|/f(m)<1$, then
$f(\widehat m)\le f(m^*)(1+\xi)/(1-\xi)$.
\end{lemma}

\begin{proof}
$(1-\xi)f(\widehat m)\le\widehat f(\widehat m)\le\widehat f(m^*)
\le(1+\xi)f(m^*)$.
\end{proof}

\begin{proof}[Proof of Theorem~5]
Write $\alpha=m/n$ and $f_N(m)=\cR_N(m)-J_N(0)$, and let
$\varepsilon_N$ denote the supremum over $\alpha\in[0,1]$ and
$t\in\mathcal H_\alpha$ of $|N^{-1}\sum_ie_it_i|$, so that $n^{1/3}\varepsilon_N\to0$
by Condition~\ref{C:calib}.

\emph{The risk function.} By Proposition~\ref{prop:cost},
$f_N(m)=\alpha J_N'(0)+\alpha^2\cC_N(\alpha)+\Lambda_N(\alpha)/m$. Let
$J_N^w(\alpha;\theta)=c_N\,N^{-1}\sum_ib_i(\theta_N)^2/s_i(\alpha;\theta)$,
where $s_i(\alpha;\theta)=\alpha+(1-\alpha)r_i(\theta)$, and
\begin{gather*}
 f_N^w(m)=\alpha^2\cC_N^w(\alpha)+\frac{\Lambda_N^w(\alpha)}m,\\
 \cC_N^w(\alpha)=c_N\bar b^2\,\frac1N\sum_{i=1}^N\frac{(1-r_i)^2}{s_i(\alpha)},\qquad
 \Lambda_N^w(\alpha)=\tfrac12\tr\{\nabla_\theta^2J_N^w(\alpha;\theta_N)V_N\}.
\end{gather*}
Since $a_i^2=c_N\bar b^2r_i^2+e_i$, $\sum_i\nabla r_i=0$ and
$\sum_i\nabla^2r_i=0$,
the proof of Proposition~\ref{prop:cost} gives
$J_N'(0)=N^{-1}\sum_ie_i(r_i-1)/r_i^2$,
$\cC_N(\alpha)-\cC_N^w(\alpha)=N^{-1}\sum_ie_i(1-r_i)^2/\{r_i^2s_i(\alpha)\}$,
\begin{align*}
 \nabla_\theta J_N(\alpha;\theta_N)
 &=-\frac{1-\alpha}N\sum_{i=1}^N
 \frac{\{c_N\bar b^2(r_i^2-s_i(\alpha)^2)+e_i\}\nabla r_i}{s_i(\alpha)^2},\\
 \nabla_\theta^2(J_N-J_N^w)(\alpha;\theta_N)
 &=\frac{2(1-\alpha)^2}N\sum_{i=1}^N\frac{e_i\nabla r_i\nabla r_i^\top}{s_i(\alpha)^3}
 -\frac{1-\alpha}N\sum_{i=1}^N\frac{e_i\nabla^2r_i}{s_i(\alpha)^2},
\end{align*}
and $r_i^2-s_i(\alpha)^2=-\alpha(1-r_i)\{r_i+s_i(\alpha)\}$. Hence
$\|\nabla_\theta J_N(\alpha;\theta_N)\|\le C(\alpha+\varepsilon_N)$ and
\begin{equation*}
 |f_N(m)-f_N^w(m)|\le C\{\alpha\varepsilon_N+\alpha^2\varepsilon_N
 +(\alpha+\varepsilon_N)/m\}.
\end{equation*}
Moreover $\cC_N^w(0)\ge\cC_N(0)-\varepsilon_N\ge c$ for large $N$, and
since $s_i(0)=r_i$, $\cC_N^w(\alpha)\ge(\min_ir_i)\cC_N^w(0)/\max_js_j(\alpha)\ge c$, as in the proof
of Theorem~4. Further,
$\Lambda_N^w(0)=\Lambda_N+O(\varepsilon_N)\ge c$ for large $N$, and
$\Lambda_N^w$ is Lipschitz in $\alpha$, so there is $\alpha_1>0$ with
$f_N^w(m)\ge c\{\alpha^2+(\alpha n)^{-1}\}$ for $\alpha\le\alpha_1$ and
$f_N^w(m)\ge c$ for $\alpha>\alpha_1$. In particular,
$f_N^w(m)\ge cn^{-2/3}$. Since
$\alpha\varepsilon_N\le n^{1/3}\varepsilon_N\max\{\alpha^2,(\alpha n)^{-1}\}$
and $\alpha/m=n^{-1}$, it follows that
$\sup_m|f_N(m)-f_N^w(m)|/f_N^w(m)\to0$. For $m=xn^{2/3}$,
$n^{2/3}f_N^w(m)=x^2\cC_N^w(0)+\Lambda_N^w(0)/x+o(1)$ uniformly for $x$ in
compact subsets of $(0,\infty)$, whereas $n^{2/3}f_N^w(m)\ge c/x$ for
small $x$ and $n^{2/3}f_N^w(m)\ge cx^2$ for large $x$. Hence the
minimizers of $f_N$ over $[m_0,n]$ satisfy $m_N^*\asymp n^{2/3}$,
$f_N(m_N^*)\asymp n^{-2/3}$, and
\begin{equation}
 \frac{f_N(xm_N^*)}{f_N(m_N^*)}\to\frac{x^2+2/x}3
 \label{eq:shape}
\end{equation}
uniformly for $x$ in compact subsets of $(0,\infty)$, while the ratio is
bounded below by a constant larger than one outside every neighbourhood
of $x=1$. Here and below, $\asymp$ means that the ratio of the two sides
is bounded away from zero and infinity.

\emph{The criterion.} Let
$\widehat f_N(m)=\{\widehat{\cR}(m)-\widehat J(0;\widetilde\theta_0)\}/\widehat c$,
which has the same minimizer as $\widehat{\cR}$. Fix
$\delta\in(0,r_0/2)$ and let $\mathcal E_\delta$ be the event on which
$\|\widetilde\theta_0-\theta_N\|\le\delta$, the bounds of
Condition~\ref{B:initial} hold with this $\delta$, and the averages
over $\mathcal U_0$ of $b_i$, $\nabla b_i$ and $\nabla^2b_i$ at
$\theta_N$ and of the sequences $(1-r_i)^2/s_i(\alpha)$,
$b_i(\theta_N)^2\nabla r_i\nabla r_i^\top/s_i(\alpha)^3$ and
$b_i(\theta_N)^2\nabla^2r_i/s_i(\alpha)^2$, $0\le\alpha\le1$, differ
from the averages over the full data by at most $\delta$. By
Conditions~\ref{B:scores} and~\ref{B:initial}, on $\mathcal E_\delta$,
$c-\delta\le\widehat b_i(\theta)\le C+\delta$ for the units of
$\mathcal U_0$ and $\theta\in\Theta_N$. Since $\beta C/c\le1-\epsilon$,
also $\beta(C+\delta)/(c-\delta)<1$ for small $\delta$, so that no
probability in $\widehat q_i(\alpha;\theta)$ is capped. On
$\mathcal E_\delta$,
Lemma~\ref{lem:self-consistent} then gives
$\widehat f_N(m)=\alpha^2\widehat\cC(\alpha)+\widehat\Lambda(\alpha)/(\widehat cm)$
with
\begin{equation*}
 \widehat\cC(\alpha)=\left\{\frac1{|\mathcal U_0|}\sum_{i\in\mathcal U_0}
 \widehat b_i(\widetilde\theta_0)\right\}^2
 \frac1{|\mathcal U_0|}\sum_{i\in\mathcal U_0}\frac{(1-\widehat r_i)^2}{\widehat s_i(\alpha)} .
\end{equation*}
For the units of $\mathcal U_0$, $\widehat b_i$ and its first two
derivatives at $\widetilde\theta_0$ differ from those of $b_i$ at
$\theta_N$ by at most $C\delta$, by Conditions~\ref{B:scores}
and~\ref{B:initial}. Together with the averages of $b_i$, $\nabla b_i$
and $\nabla^2b_i$, this shows that $\widehat r_i(\theta)$, which is
$\widehat b_i(\theta)$ divided by the average of the
$\widehat b_j(\theta)$ over $\mathcal U_0$, and its first two
derivatives at $\widetilde\theta_0$ differ from $r_i$, $\nabla r_i$ and
$\nabla^2r_i$ by at most $C\delta$. Hence $\widehat\cC(\alpha)$ differs
by at most $C\delta$ from $\bar b^2$ times the average of
$(1-r_i)^2/s_i(\alpha)$ over $\mathcal U_0$, and therefore
$\sup_\alpha|\widehat\cC(\alpha)-\cC_N^w(\alpha)/c_N|\le C\delta$.
The function $\widehat J(\alpha;\cdot)/\widehat c$ has derivatives up to
order four bounded on $\Theta_N$ uniformly in $\alpha$. Its second
derivative at $\widetilde\theta_0$ is the average over $\mathcal U_0$ of
$\widehat b_i(\widetilde\theta_0)^2\{2(1-\alpha)^2\nabla\widehat r_i
\nabla\widehat r_i^\top/\widehat s_i(\alpha)^3
-(1-\alpha)\nabla^2\widehat r_i/\widehat s_i(\alpha)^2\}$, with the
derivatives of $\widehat r_i(\theta)$ taken at $\widetilde\theta_0$, and
that of $J_N^w(\alpha;\cdot)/c_N$ at $\theta_N$ is the average over the
full data of
$b_i(\theta_N)^2\{2(1-\alpha)^2\nabla r_i\nabla r_i^\top/s_i(\alpha)^3
-(1-\alpha)\nabla^2r_i/s_i(\alpha)^2\}$. The two therefore differ by at
most $C\delta$. By a Taylor expansion, the symmetric
differences in~\textup{(15)} equal
$\frac12\tr\{\nabla_\theta^2\widehat J(\alpha;\widetilde\theta_0)\widehat V\}
+O(\widehat c/m_0)$, so that
$\sup_\alpha|\widehat\Lambda(\alpha)/\widehat c-\Lambda_N^w(\alpha)/c_N|
\le C(\delta+m_0^{-1})$. With the lower bounds on $f_N^w$, on
$\mathcal E_\delta$,
\begin{equation*}
 \sup_{m_0\le m\le n}\frac{|c_N\widehat f_N(m)-f_N^w(m)|}{f_N^w(m)}
 \le C(\delta+m_0^{-1}).
\end{equation*}

\emph{Part~(a).} Fix $\epsilon>0$ and let
$\mathcal M_\epsilon$ be the set of grid points in
$[(1-\epsilon)m_N^*,(1+\epsilon)m_N^*]$. Here $m_N^*\ge m_0$ for large
$N$ because $m_0=o(n^{2/3})$. By the condition on the grid
and~\eqref{eq:shape}, the smallest value of $f_N$ on the grid is
$f_N(m_N^*)\{1+o(1)\}$. By the two preceding steps and
Lemma~\ref{lem:argmin}, applied to $f_N$ and $c_N\widehat f_N$ on the
grid points $m\ge m_0$, on $\mathcal E_\delta$ the selected size
satisfies $f_N(\widehat m)\le f_N(m_N^*)\{1+C(\delta+m_0^{-1})+o(1)\}$.
By the separation in~\eqref{eq:shape}, there are therefore $\delta>0$
and $N_0$ such that
$\mathcal E_\delta\subseteq\{\widehat m\in\mathcal M_\epsilon\}$ for
$N\ge N_0$. By~\eqref{eq:learner-tail}, \eqref{eq:pilot-average} and
Condition~\ref{B:initial}, $\pr(\mathcal E_\delta^c)=O(n^{-3})$, which
proves~(a).

\emph{Part~(b).} By~(a),
$\widehat m/n\to0$ in probability, and $\widehat m$ is a function of the
data of the pilot $\mathcal U_0$, so that
Condition~\ref{A:select} holds with $\alpha_0=0$. Condition~\ref{A:learner}
holds by Lemma~\ref{lem:pilot} and Condition~\ref{A:prob}
by~\eqref{eq:explicit}. The proof of Theorem~1, which allows
a selected size under Condition~\ref{A:select}, therefore applies with
$\alpha_0=0$.

\emph{Part~(c).} Let
$\mathcal E=\{\widehat m\in\mathcal M_\epsilon\}$, so that
$\pr(\mathcal E^c)=O(n^{-3})$. The loss
$Q(\widehat m)=n\|\widehat\theta_P(\widehat m)-\theta_N\|^2$ is at most
$Cn$ because $\Theta$ is compact, so
$\E\{Q(\widehat m)\ind_{\mathcal E^c}\}=O(n^{-2})$. Since $\widehat m$
is $\mathcal F_0$-measurable, Lemma~\ref{lem:conditional} gives
\begin{align*}
 \E\{Q(\widehat m)\ind_{\mathcal E}\}
 &=\sum_{m\in\mathcal M_\epsilon}
 \E\bigl[\E\{Q(m)\mid\mathcal F_0\}\ind(\widehat m=m)\bigr]\\
 &=\sum_{m\in\mathcal M_\epsilon}\E Q(m)\pr(\widehat m=m)
 +\E(\xi_{\widehat m}\ind_{\mathcal E})
 +\E(\varrho_{\widehat m}\ind_{\mathcal E}).
\end{align*}
By Proposition~\ref{prop:risk},
$\E Q(m)=J_N(0)+f_N(m)+O(m^{-2}+n^{-1})$ uniformly in
$m\in\mathcal M_\epsilon$, and the remainder is $o(n^{-2/3})$. Let
$\alpha_N^*=m_N^*/n\asymp n^{-1/3}$. Since $\E\xi_{m_N^*}=0$,
Lemma~\ref{lem:conditional}(\ref{lem:conditional-a}) gives
\begin{equation*}
 |\E(\xi_{\widehat m}\ind_{\mathcal E})|
 \le\E\sup_{|\alpha-\alpha_N^*|\le\epsilon\alpha_N^*}
 |\xi_{\alpha n}-\xi_{m_N^*}|+\E(|\xi_{m_N^*}|\ind_{\mathcal E^c})
 \le C\epsilon\alpha_N^*\frac{m_0}n+C\frac{m_0}n\pr(\mathcal E^c)^{1/2},
\end{equation*}
which is $o(n^{-2/3})$ because $m_0=o(n^{2/3})$. For
$m\in\mathcal M_\epsilon$,
$\|\nabla_\theta J_N(\alpha;\theta_N)\|\le C(\alpha+\varepsilon_N)
\le Cn^{-1/3}$, so that
Lemma~\ref{lem:conditional}(\ref{lem:conditional-b}) gives
$\E|\varrho_m|^k\le C_k(m_0^{1/2}n^{-1}+m_0n^{-4/3})^k$. Since
$\mathcal M_\epsilon$ has at most $n$ elements,
\begin{equation*}
 \E\max_{m\in\mathcal M_\epsilon}|\varrho_m|
 \le\Bigl(\sum_{m\in\mathcal M_\epsilon}\E|\varrho_m|^k\Bigr)^{1/k}
 \le C_kn^{1/k}(m_0^{1/2}n^{-1}+m_0n^{-4/3}),
\end{equation*}
which is $o(n^{-2/3})$ for $k>2/\iota$ because $m_0=O(n^{2/3-\iota})$.
Therefore
\begin{equation*}
 n\,\E\|\widehat\theta_P(\widehat m)-\theta_N\|^2
 =J_N(0)+\E\{f_N(\widehat m)\ind_{\mathcal E}\}+o(n^{-2/3}).
\end{equation*}
On $\mathcal E$, $f_N(m_N^*)\le f_N(\widehat m)\le(1+2\epsilon^2)f_N(m_N^*)$
for small $\epsilon$ and large $N$, by~\eqref{eq:shape}. Since
$\pr(\mathcal E)\to1$, $f_N(m_N^*)\asymp n^{-2/3}$ and $\epsilon$ is
arbitrary, \textup{(17)} follows.

Under Condition~\ref{W:model}, Lemma~\ref{lem:working} shows that every
subsequence of full data sets has a further subsequence along which
Conditions~\ref{B:initial} and~\ref{C:calib} hold almost surely, and the
conclusions follow in probability.
\end{proof}

\numberwithin{figure}{section}
\numberwithin{table}{section}
\section{Additional numerical results}\label{app:simulations}

This section reports the simulations of
Section~6 and the applications of
Section~7 with defensive mixing, simulations for
Poisson regression, and computing times. As in
Section~6, a replication in which the working model
cannot be fitted to the pilot is excluded for all procedures.

\subsection{Defensive mixing}\label{app:sim-mixing}

\begin{figure}[t]
\centering
\includegraphics[width=\textwidth]{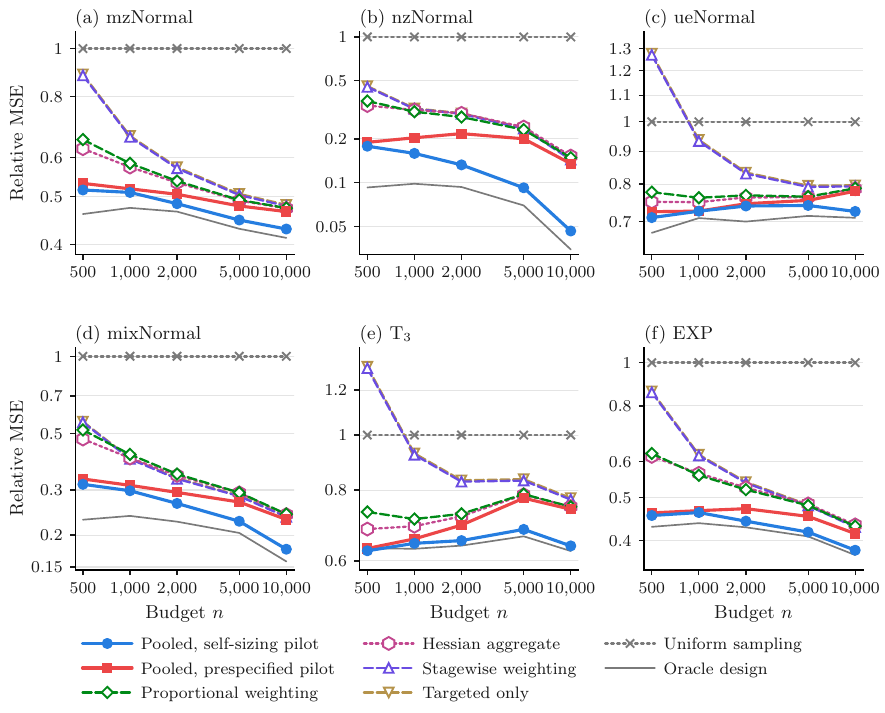}
\caption{Computational subsampling with defensive mixing: as
Figure~1, with $\varrho=0.1$ for the benchmarks and for the
pooled estimator with the pilot of 200 units. Algorithm~1 uses no
mixing.}
\label{fig:comp-mixing}
\end{figure}

\begin{figure}[t]
\centering
\includegraphics[width=\textwidth]{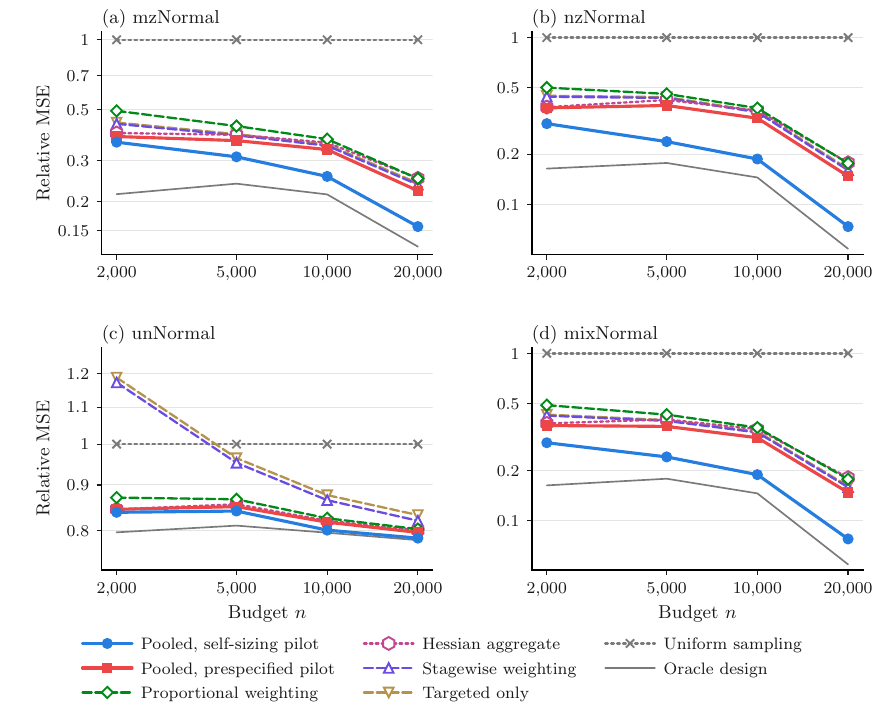}
\caption{Label acquisition with defensive mixing: as
Figure~3, with $\varrho=0.1$ for the benchmarks and for
the pooled estimator with the pilot of 600 units. Algorithm~1 uses no
mixing.}
\label{fig:label-mixing}
\end{figure}

With defensive mixing, the targeted probabilities $\pi_i$ are replaced
by $\pi_i^{(\varrho)}=(1-\varrho)\pi_i+\varrho N^{-1}\sum_j\pi_j$,
which preserves the budget. Figures~\ref{fig:comp-mixing}
and~\ref{fig:label-mixing} repeat Figures~1
and~3 with $\varrho=0.1$ for the benchmarks and for the
pooled estimator with a pilot of prespecified size. Uniform sampling, the oracle design
and Algorithm~1 are unchanged, and the two-step algorithm with
replacement is not shown.

In computational subsampling, mixing changes the MSEs of the
benchmarks by less than 7\% in mzNormal, ueNormal and T$_3$. It
reduces the MSEs of stagewise weighting and of the
targeted-only estimator by 8--12\% in EXP and by 14--18\% in mixNormal,
and it changes those
of proportional weighting and of the Hessian aggregate by at most 8\%
in EXP and by at most 17\% in mixNormal. In nzNormal it
reduces the MSEs of stagewise weighting, of the targeted-only
estimator and of the Hessian aggregate by 62--96\% at every budget and
that of
proportional weighting by 23--88\%
for $n\ge1000$, and the four MSEs are then below that of uniform
sampling at every budget.
 The MSE of the pooled estimator
with the pilot of 200 units changes by at most 6\% outside nzNormal. In
nzNormal it decreases by 12\%, 30\% and 41\% at $n=2000$, $5000$ and
$10{,}000$. When both use the same mixing, the pooled estimator has a
smaller MSE than every benchmark at each budget in all six data sets,
and the reduction relative to the best benchmark is between 1\% and
44\%.

The comparison of the pooled estimator without mixing and the
benchmarks with mixing depends on the pilot fraction. The pooled weights
are at most $N/m$. With mixing, the weights $1/\pi_i^{(\varrho)}$ of
stagewise weighting are at most $(1-u)N/\{\varrho(n-m)\}$, which is the
smaller bound if $\varrho(n-m)>(1-u)m$. With $m=200$ and $\varrho=0.1$
this is the case for $n\ge5000$. The ratio of the MSE of the pooled
estimator without mixing to that of the best benchmark with mixing is
between 0.54 and 0.97 for $n\le2000$. For $n\ge5000$ it is between 0.97
and 1.03 outside nzNormal, and in nzNormal it is 1.23 at $n=5000$ and
1.60 at $n=10{,}000$. Algorithm~1 uses no mixing, and its MSE is
below that of every benchmark with mixing at each budget in all six
data sets, by 3--68\% relative to the best one.

In label acquisition with the pilot of 600 units, mixing reduces the
MSEs of the benchmarks in mzNormal, nzNormal and mixNormal for
$n\ge5000$, by 5--27\%. At $n=2000$ it increases those of stagewise
weighting, of the targeted-only estimator and of the Hessian aggregate
by 1--10\% and reduces
that of proportional weighting by 1--4\%. The
MSE of the pooled estimator changes by at most 4\% in mzNormal. In
nzNormal and mixNormal mixing reduces it by 13--20\% at $n=5000$ and
$10{,}000$ and changes it by at most 5\% at the other two budgets. In
unNormal all changes are at most 1.2\%. When both use the same mixing,
the MSE of the pooled estimator is 1--8\% below that of the best
benchmark in mzNormal, nzNormal and mixNormal, and in unNormal the two
differ by less than 1\%. Algorithm~1
uses no mixing, and its MSE is
below that of every benchmark with mixing at each budget in all four
data sets, by 9--54\% in mzNormal, nzNormal and mixNormal and by
1--2\% in unNormal.

\begin{figure}[t]
\centering
\includegraphics{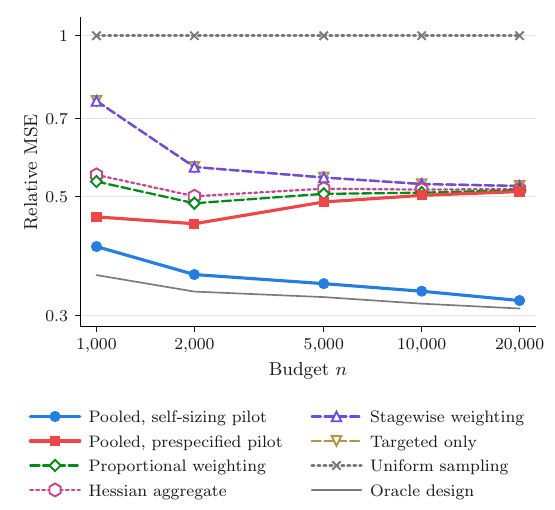}
\caption{Computational subsampling with the SUSY data and defensive
mixing: as Figure~5, with $\varrho=0.1$ for the benchmarks
and for the pooled estimator with the pilot of 200 units. Algorithm~1
uses no mixing.}
\label{fig:susy-mixing}
\end{figure}

Figure~\ref{fig:susy-mixing} repeats Figure~5 for the SUSY
data of Section~7.1, with $\varrho=0.1$ for the
benchmarks and for the pooled estimator with the pilot of 200 units.
Mixing reduces the MSEs of the benchmarks by 7--25\% at $n=1000$ and
by 19--43\% for $n\ge2000$. It reduces the MSE of the pooled
estimator by 2\% at $n=1000$ and by 7--27\% for $n\ge2000$. When both
use the same mixing, the pooled estimator has a smaller MSE than
every benchmark at each budget, and the reduction relative to the best
benchmark decreases from 14\% at $n=1000$ to 1\% at $n=20{,}000$. At
$n=20{,}000$ the relative MSE of the five procedures with mixing is
between 0.51 and~0.52, whereas that of the oracle design is 0.31. With
the pilot fixed at 200 units, mixing therefore does not bring the
MSEs close to that of the oracle design. The comparison of the pooled
estimator without mixing and the best benchmark with mixing again
depends on the pilot fraction: the ratio of the two MSEs is 0.87
and~0.98 for $n\le2000$, and it is 1.11, 1.21 and 1.37 for
$n\ge5000$. Algorithm~1 uses no mixing, and its MSE is 24--38\% below
that of the best benchmark with mixing at each budget.

For the NHANES data of Section~7.2, mixing changes the
MSE of each of the five procedures by at most 2\% at the budgets
shown in Figure~6.

\subsection{Poisson regression}\label{app:sim-poisson}

The simulations of Section~6 use the logistic
regression model. This section repeats the comparisons of
Sections~6.1 and~6.2 for Poisson
regression. We follow \citet{yu2022s} to generate the full data. The
covariate vector $x_i$ has seven components, and the response is
generated from the Poisson distribution with mean
$\exp(x_i^\top\theta^0)$ given $x_i$, where all entries of $\theta^0$
are 0.5. The four data sets differ in the distribution of $x_i$, and we
keep the names used there.
\begin{enumerate}
\item Case 1: the components of $x_i$ are independent and uniform on
$(0,1)$.
\item Case 2: as Case 1, except that the second component is
$x_{i1}+e_i$, where $e_i$ is uniform on $(0,1)$ and independent of the
other components.
\item Case 3: as Case 2, with $e_i$ uniform on $(0,0.1)$.
\item Case 4: as Case 2, except that the last two components are
uniform on $(-1,1)$.
\end{enumerate}
As in Section~6, the full data have $N=100{,}000$
units and are generated once. The pilot has 200 units, the budgets are
$n=500$, $1000$, $2000$, $5000$ and $10{,}000$, and the results are
based on 1000 replications. The Poisson model is the generalized linear
model of Example~1 with $\cB(\eta)=\exp(\eta)$. Therefore
$b_i(\theta)=a_i(\theta)=|y_i-\mu_i(\theta)|\,\|H_N(\theta)^{-1}x_i\|$
in computational subsampling and
$b_i(\theta)=\mu_i(\theta)^{1/2}\|H_N(\theta)^{-1}x_i\|$ in label
acquisition, with $\mu_i(\theta)=\exp(x_i^\top\theta)$. The model can be
fitted to every pilot, so that no replication is excluded.

\begin{figure}[t]
\centering
\includegraphics[width=\textwidth]{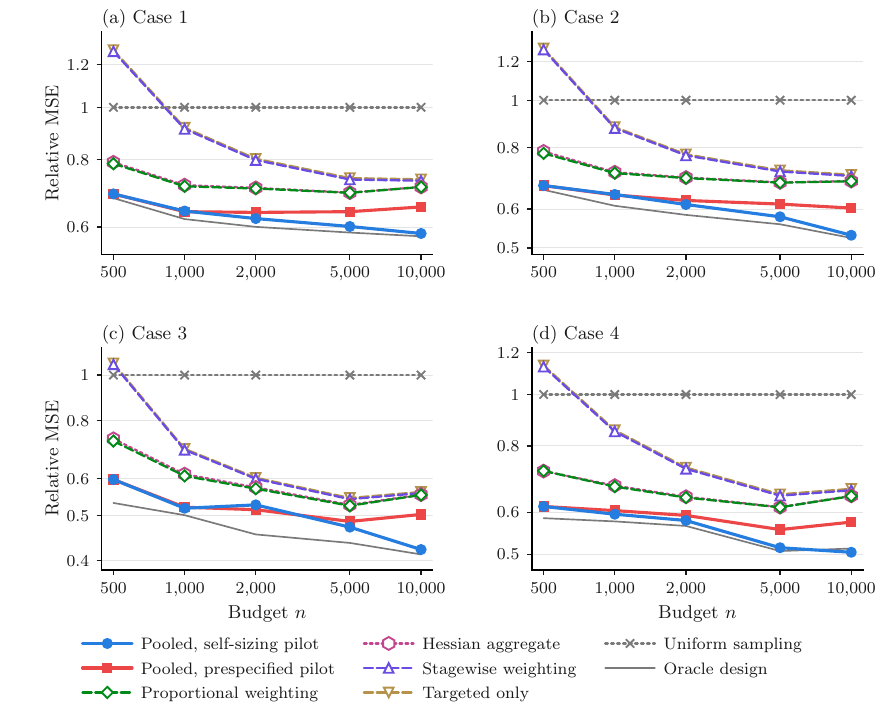}
\caption{Poisson regression, computational subsampling: the relative
MSE as a function of the budget $n$, on logarithmic scales, in the four
data sets of this section. The pilot has 200 units, and the self-sizing
pilot starts from this pilot.}
\label{fig:pois-comp}
\end{figure}

\begin{figure}[t]
\centering
\includegraphics[width=\textwidth]{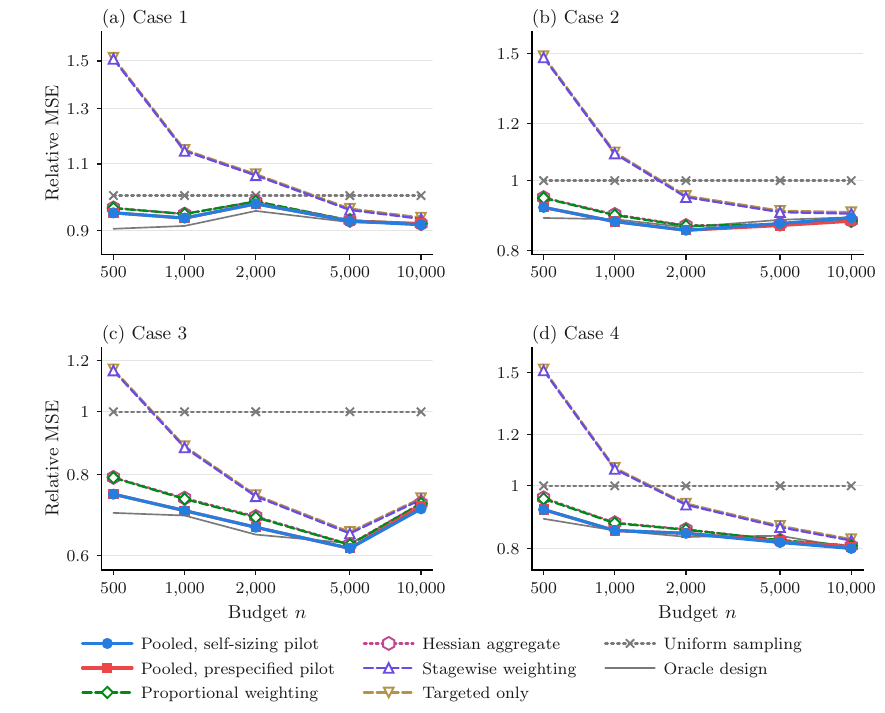}
\caption{Poisson regression, label acquisition: as
Figure~\ref{fig:pois-comp}.}
\label{fig:pois-label}
\end{figure}

Figure~\ref{fig:pois-comp} shows the results for computational
subsampling. The MSE of the oracle design is 32--59\% below that of
uniform sampling. The pooled estimator has a smaller MSE than every
benchmark at each budget in all four data sets, by \mbox{7--17\%}
relative to the best one. Stagewise
weighting and
the targeted-only estimator are worse than uniform sampling at
$n=500$. The self-sizing pilot keeps the 200 units at $n=500$, and its
mean size is between 627 and 679 at $n=5000$ and between 994 and 1067
at $n=10{,}000$. Its MSE differs from that of the pooled estimator with
the pilot of 200 units by at most 3\% for $n\le2000$. It is 3--8\%
smaller at $n=5000$ and 11--16\% smaller at $n=10{,}000$, where it is
within 3\% of that of the oracle design.

Figure~\ref{fig:pois-label} shows the results for label acquisition.
The optimal sampling rule gains less in this setting: the MSE of the
oracle design is 5--20\% below that of uniform sampling in Cases 1, 2
and 4 and 29--37\% below it in Case 3. The MSE of the pooled estimator
is 1--6\% below that of the best benchmark at $n=500$, and the two
differ by less than 1\% at $n=10{,}000$. Stagewise
weighting and the
targeted-only estimator are worse than uniform sampling at $n=500$ in
all four data sets, up to $n=1000$ in Cases 2 and 4 and up to $n=2000$
in Case 1. The self-sizing pilot
keeps the 200 units for $n\le2000$ and has between 291 and 416 units on
average at $n=10{,}000$. The MSEs of the two pooled estimators differ
by at most 1.1\%. Both are within 7\% of that of the oracle design, so
that a larger pilot has little to gain in these data sets.
In both settings the 95\% Wald intervals of
the two pooled estimators
have coverage between 0.943 and 0.957.

\subsection{Computing time}\label{app:sim-time}

Table~\ref{tab:time} gives the computing time of one run of each
procedure, from the full data to the estimate, in the settings of
Figures~1, 3 and~5, for the
smallest and the largest budget of each figure. The procedures are
implemented in Python with NumPy and run on one core of an Intel Xeon
processor at 2.1~GHz. For each data set the time of a procedure is the
median over 20 runs, or over 10 runs for the SUSY data, and each entry
is the average of these medians over the data sets of the figure.

\begin{table}[t]
\centering
\caption{Computing time of one run of each procedure, in milliseconds.
The pilot has 200 units in the setting of Section~6.1
and for the SUSY data, and 600 units in the setting of
Section~6.2.}
\label{tab:time}
\small
\setlength{\tabcolsep}{4.5pt}
\begin{tabular}{@{}lrrrrrr@{}}
\toprule
 & \multicolumn{2}{c}{Section~6.1}
 & \multicolumn{2}{c}{Section~6.2}
 & \multicolumn{2}{c}{SUSY data}\\
 & \multicolumn{2}{c}{$N=10^5$, $d=7$}
 & \multicolumn{2}{c}{$N=10^5$, $d=20$}
 & \multicolumn{2}{c}{$N=5\times10^6$, $d=19$}\\
\cmidrule(lr){2-3}\cmidrule(lr){4-5}\cmidrule(l){6-7}
Budget $n$ & $500$ & $10{,}000$ & $2000$ & $20{,}000$ & $1000$ & $20{,}000$\\
\midrule
Uniform sampling & $1$ & $6$ & $4$ & $30$ & $26$ & $56$\\
Two-step, with replacement & $14$ & $21$ & -- & -- & -- & --\\
Targeted only & $19$ & $24$ & $50$ & $78$ & $1227$ & $1242$\\
Stagewise weighting & $19$ & $24$ & $51$ & $79$ & $1226$ & $1250$\\
Proportional weighting & $19$ & $24$ & $51$ & $79$ & $1204$ & $1263$\\
Hessian aggregate & $19$ & $25$ & $51$ & $81$ & $1225$ & $1247$\\
Pooled, prespecified pilot & $19$ & $24$ & $51$ & $81$ & $1227$ & $1292$\\
Pooled, self-sizing pilot & $24$ & $29$ & $71$ & $106$ & $1254$ & $1316$\\
Full-data estimator & $62$ & $62$ & $171$ & $171$ & $10{,}299$ & $10{,}299$\\
\bottomrule
\end{tabular}
\end{table}

The benchmarks and the pooled estimator with a prespecified pilot take
the same time up to the variation between runs, because they differ
only in the weights of the final fit. Algorithm~1 takes slightly
longer, and the additional time is mainly that of Step~3. This time
depends on $m_0$ and $d$ and does not increase with $N$, in agreement
with the operation count in Section~5.1. Its share of
the computing time therefore decreases as $N$ grows, and for the SUSY
data Algorithm~1 and the benchmarks take nearly the same time. In label
acquisition the full-data estimator requires all responses, and its
time is given for comparison only.

\clearpage
\begingroup
\raggedright
\singlespacing

\endgroup